\pdfoutput=1
\documentclass[10pt,twocolumn,letterpaper]{article}
\usepackage[top=0.8in,bottom=0.85in,left=0.7in,right=0.7in,columnsep=0.3in]{geometry}
\usepackage[T1]{fontenc}
\usepackage{amsmath}
\usepackage{stix2}
\usepackage{PTSans}
\usepackage[scaled=0.92]{PTMono}
\usepackage{amsthm}
\usepackage{graphicx}
\usepackage{booktabs}
\usepackage{xcolor}
\usepackage{tabularx,array,colortbl}
\usepackage{algorithmic}
\usepackage{algorithm}
\usepackage[numbers,sort&compress]{natbib}
\usepackage{microtype}
\usepackage{dblfloatfix}
\usepackage{placeins}
\usepackage{caption}
\DeclareCaptionFont{ptcap}{\sffamily\fontsize{8}{10}\selectfont}
\usepackage{titlesec}
\usepackage[hidelinks]{hyperref}
\usepackage{orcidlink}
\hypersetup{pdftitle={Programmable Geometry using Kirigami Derived from Auxetic Mechanisms},pdfauthor={Niraj Kamal Karunanidhi},
  pdfkeywords={Kirigami, Auxetic mechanisms, Origami tessellations, Kaleidocycles, Programmable matter}}
\graphicspath{{figures/}}

\newcolumntype{Y}{>{\raggedright\arraybackslash}X}
\newcolumntype{L}[1]{>{\raggedright\arraybackslash}p{#1}}

\titleformat{\section}{\fontsize{11}{13}\selectfont\sffamily\bfseries}{\thesection}{0.6em}{}
\titleformat{\subsection}{\normalsize\sffamily\bfseries}{\thesubsection}{0.6em}{}
\titleformat{\paragraph}[runin]{\normalsize\sffamily\bfseries}{}{}{}
\titlespacing*{\section}{0pt}{9pt plus 2pt}{4pt}
\titlespacing*{\subsection}{0pt}{7pt plus 2pt}{3pt}
\titlespacing*{\paragraph}{0pt}{4pt plus 1pt}{0.6em}

\newtheorem{prop}{Proposition}
\newcommand{\acknowledgments}[1]{\section*{Acknowledgments}#1}
\newcommand{\Ledge}{L}
\newcommand{\fa}{a}
\newcommand{\pa}{b}
\newcommand{\eps}{\varepsilon}

\makeatletter
\renewcommand{\@maketitle}{%
  \begin{flushleft}
  {\fontsize{18}{21}\selectfont\sffamily\bfseries \@title\par}\vskip 8pt
  {\large\sffamily Niraj Kamal Karunanidhi\,\orcidlink{0000-0003-0568-3253}\par}\vskip 2pt
  {\small\sffamily Georgia Institute of Technology\quad\texttt{niraj.kamal@gatech.edu}\par}
  \end{flushleft}}
\makeatother
\newcommand{\propfig}[3]{\begin{figure}[H]\centering\includegraphics[width=\columnwidth]{#1}\caption{#2}\label{#3}\end{figure}}
\title{Programmable Geometry using Kirigami\\ Derived from Auxetic Mechanisms}
\date{}
\begin{document}
\twocolumn[{\maketitle\vspace{-6pt}
\centering\includegraphics[width=\textwidth]{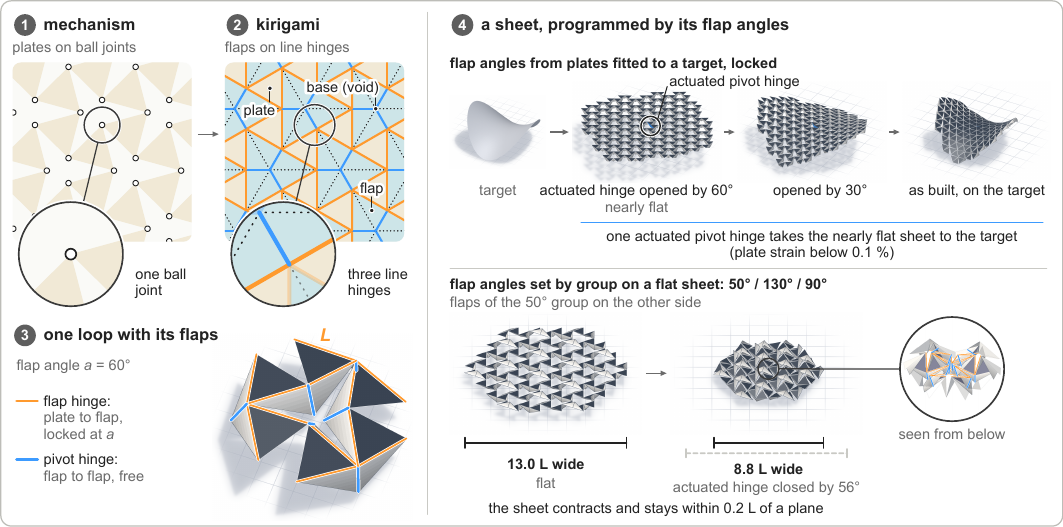}\par\vspace{4pt}
\captionof{figure}{The kirigami of this work. (1) An auxetic mechanism of rigid plates on ball joints. (2) Its kirigami, with flaps in the bases between the plates. At every joint, two flap hinges (orange) join the plates to the flaps, and a pivot hinge (blue) joins the two flaps. (3) One loop at the flap angle $\fa=60^\circ$, with inner and outer pivot angles of $-23^\circ$ and $-21^\circ$. (4) Top: plates fitted to a saddle (206 plates), moved by one actuated pivot hinge (ring, blue flaps) between the target and a nearly flat state (Sec.~\ref{sec:drive}). Bottom: a flat sheet with base groups (Sec.~\ref{sec:basegroups}) that contracts. $\Ledge$: plate edge. Undersides of the plates are violet-grey. All states drawn are free of intersections.}\label{fig:hero}
\vspace{8pt}{\color{black}\hrule height 0.6pt}\vspace{6pt}
{\leftskip0pt\rightskip0pt\parfillskip=0pt plus 1fil\fontsize{10.5}{13}\selectfont\noindent {\sffamily\bfseries Abstract.}\ An auxetic mechanism is a structure with a negative Poisson's ratio. This means that when it is stretched in one direction, it also expands in the others. Such mechanisms have a wide range of applications, from meta-biomaterials to architecture, across different scales. Mechanisms with rotating elements, plates turning at shared corners, can open unevenly, so a flat sheet can become doubly curved. However, they are limited by the need for many parts joined by ball joints or compliant hinges, and by the shape, which needs a guide or is fixed by the cut. Many of these mechanisms have an equivalent folded origami tessellation, with tucks filling the voids between plates. Kirigami with folded hinges at the tips of line cuts exists, but its creases join two plates over a small width of material. We instead derive a family of kirigami from the mechanism's open state. Cutting specific folds of the tucks into flaps keeps the material of the tucks, and three full-length hinges replace each ball joint. Further, locking the flap-to-plate hinges at a chosen angle, the flap angle, sets each joint axis. This controls the trajectory of the sheet from flat to its target shape and reduces the number of free hinges needed. We explore different methods to program this trajectory. In elastic simulations, one actuated hinge moves flat sheets into a cap, a cylinder, a saddle, a ridge and a bell, without intersections and below $0.1\,\%$ plate strain. We further study the individual loops of these kirigami, the six plates around a void, which form a Bricard linkage, a mobile loop of six hinges, when their joints alternate between two flap angles. We also show, with a three-layer paper prototype with free flap hinges, that this kirigami can serve as the individual layers of a programmable multilayered auxetic mechanism.\par}\vspace{4pt}
{\leftskip0pt\rightskip0pt\parfillskip=0pt plus 1fil\noindent {\sffamily\fontsize{8}{10}\selectfont{\bfseries Keywords:} Kirigami, Auxetic mechanisms, Origami tessellations, Kaleidocycles, Programmable matter}\par}
\vspace{6pt}{\color{black}\hrule height 0.6pt}\vspace{10pt}}]

\begin{figure}[!tp]
\centering
\includegraphics[width=\columnwidth]{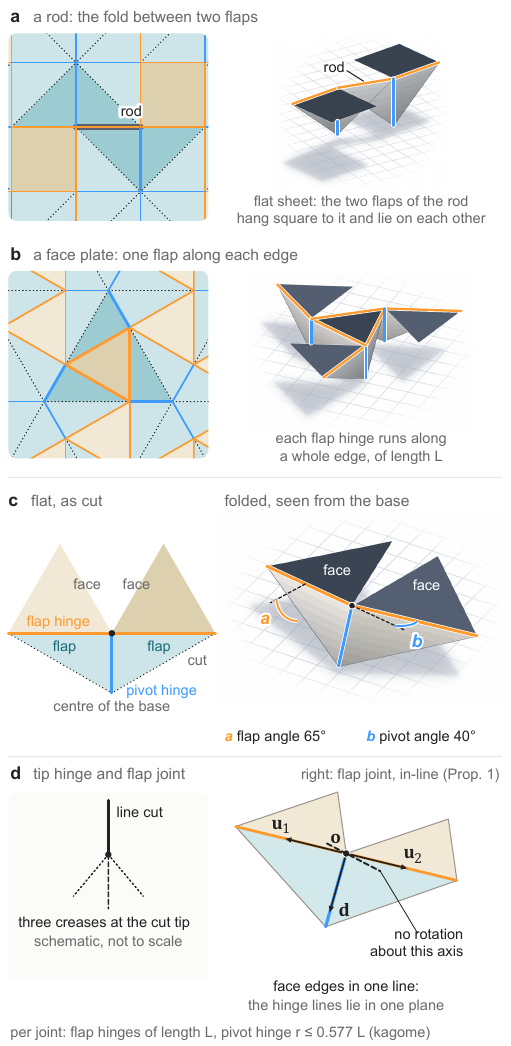}
\caption{The flap joint. (a) A rod of the squares and rods, as cut and with the plates turned by $10^\circ$ in the plane. The rod becomes the fold between its two flaps. (b) A kagome face plate with one flap on each edge. (c) One kagome joint as cut and folded, with the flap angle $\fa$ and the pivot angle $\pa$. (d) A folded hinge at the tip of a line cut~\citep{tang2019programmable,li2021geometric} (left) and the flap joint of Prop.~\ref{prop:joint} (right), drawn in its in-line state, where the three hinge lines lie in one plane and the rotation about the normal of the flap plane is lost.}
\label{fig:joints}\label{fig:zooms}
\end{figure}

\section{Introduction}
\label{sec:intro}

\begin{figure*}[!tp]
\centering
\includegraphics[width=\textwidth]{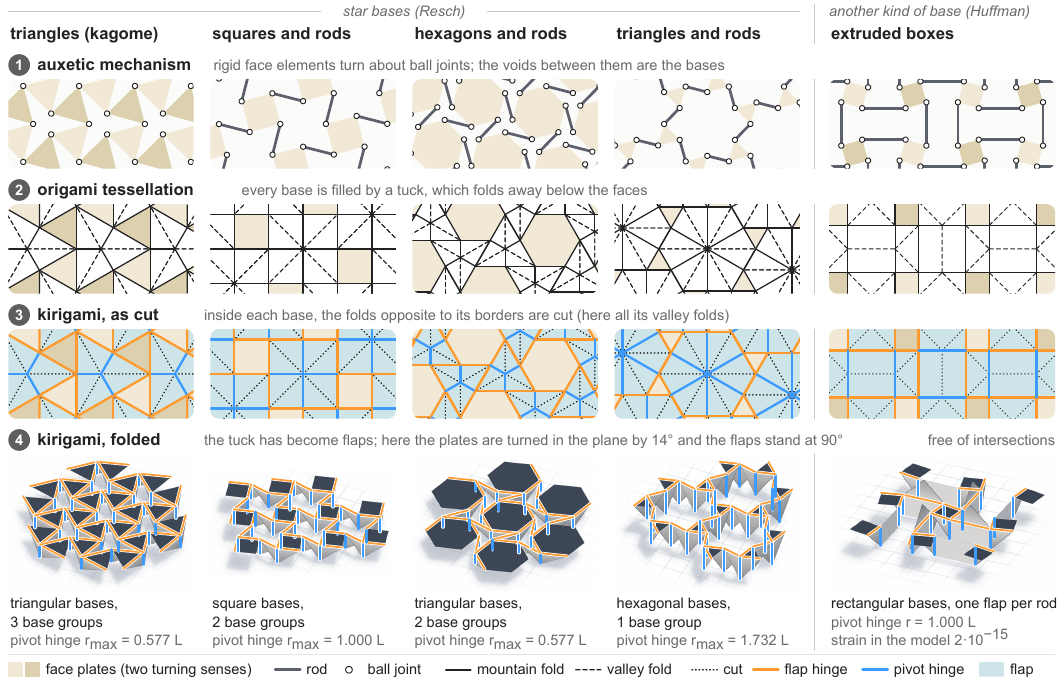}
\caption{Conversion of an auxetic mechanism into a kirigami, on the four regular patterns of Resch with star bases and on Huffman's extruded boxes, whose rectangular bases are of another kind. (1) The mechanism, in which rigid face elements turn about ball joints. The voids between them are the bases. (2) The origami tessellation, whose tucks fill the bases. (3) The kirigami as cut. Inside each base, the folds opposite to its borders are cut. (4) The folded kirigami, with its plates turned in the plane by up to $14^\circ$ and its flaps at $90^\circ$, free of intersections. Under each column: the bases and the pivot hinge (Table~\ref{tab:patterns}). On the extruded boxes, one flap per rod serves both of its joints.}
\label{fig:convert}\label{fig:family}
\end{figure*}

An auxetic surface is a flat structure with a negative Poisson's ratio~\citep{lakes1987foam,saxena2016three}, that is, it expands in both in-plane directions when it is stretched in one of them. A common way to make such a surface is to cut a sheet into rigid plates, such as squares or the triangles of the kagome pattern, which stay connected at their corners and turn against each other~\citep{grima2000squares,grima2006triangles}. Since the amount of expansion can differ from point to point, such a sheet can take doubly curved shapes, which an uncut sheet cannot take without stretching~\citep{konakovic2016beyond,konakovic2018rapid,choi2019programming}. Auxetic structures have a wide range of applications, from meta-biomaterials~\citep{yarali2023auxeticity} to larger scales such as architecture~\citep{naboni2015metamaterial}.

Building such a mechanism, especially with rigid elements, involves fabricating several joints. In the geometric model, two plates meet at a single point, which acts as a ball joint. In a physical model, this point is a small bridge of material or a compliant hinge~\citep{jin2024engineering}, or a hinge folded from three creases at the tip of each cut, whose fold angles are coupled to the opening of the cut~\citep{tang2019programmable,li2021geometric}. However, these hinges are formed from very little material, which makes them prone to tearing and infeasible for many applications.

Such tessellated auxetic mechanisms can take a whole family of shapes and need a guide surface~\citep{konakovic2016beyond}, whereas a graded tessellation reaches a single shape, which is fixed when the sheet is cut~\citep{konakovic2018rapid,choi2019programming}. The shape can be selected after the sheet is made if tiles are connected by folds whose angles are set for each shape~\citep{dorn2022kirigami}, or if several layers are stacked and connected by actuators~\citep{karunanidhi2023programmable}. In the latter approaches, however, the plates again meet at single points, and the joints could be realized by ball joints or elastic hinges.

In this work, we decompose the ball joint into three pin joints formed by the folds of a kirigami, as depicted in Figs.~\ref{fig:hero} and~\ref{fig:joints}. Many auxetic mechanisms have an origami counterpart, in which the voids between the plates, which we call bases, are filled with folded tucks~\citep{resch1968patent}. To release the plates, we propose to cut the internal creases of the tuck of each base, along either its mountain or its valley folds. In the variant used in this work, the cuts start at the corners of the base and continue inside it. By this, the tuck separates into flaps, which stay hinged to the edges of the plates and to each other (Fig.~\ref{fig:convert}). We call the hinge between a flap and a plate a flap hinge, its fold angle the flap angle, and the hinge between two flaps a pivot hinge. Unlike a ball joint, each hinge is an ordinary fold, which the design allows to be locked or actuated separately. The kirigami is cut and folded from one sheet, whereas a mechanism of plates on ball joints needs a joint designed, made and assembled at every corner, which increases the number of parts and the complexity.

With two kinds of hinges, the sheet can be programmed by locking one of them. Locking the flap hinges sets the axis of every joint, since the flap angle sets the inclination of the pivot hinge against the plates, and these axes set the curvature that the sheet takes when its pivot hinges turn. The pivot hinges are left free, and one of them is actuated to move the sheet.

\paragraph{Contributions.}
\begin{itemize}\setlength{\itemsep}{1pt}\setlength{\parskip}{0pt}
\item We propose a conversion rule that derives a kirigami from an auxetic mechanism through its origami counterpart. It gives a family of kirigami mechanisms whose folded joints take the place of ball joints (Sec.~\ref{sec:conversion}).
\item We describe three procedures that set the locked flap angles of a sheet for a target shape. In simulations with an elastic model, one actuated pivot hinge moves the sheets into five kinds of curved shapes free of intersections (Secs.~\ref{sec:program} and~\ref{sec:results}).
\item We analyse the mobility of a sheet with locked flap hinges. A loop, the six plates around a base, forms a Bricard linkage for suitable flap angles, which gives the groups of flap angles used in the programming (Sec.~\ref{sec:loop}).
\item We derive, to first order, the curvature of the sheet from its locked flap angles, for flap hinges that share their angles in groups (Sec.~\ref{sec:curvature}).
\end{itemize}

In the present paper, the motion of a single sheet is studied in simulation only, and the Discussion shows a three-layer stack of the kirigami, cut and folded from paper, as a first physical use. Proofs and extended results are given in the appendices.

\section{Related Work}
\label{sec:related}
\paragraph{Curved auxetic sheets.} A cut pattern lets a flat sheet stretch and thereby take a doubly curved shape. A regular pattern can take a family of shapes and needs a guide surface~\citep{konakovic2016beyond,segall2025reconfigurable}, whereas a pattern designed for one shape deploys to it~\citep{konakovic2018rapid,choi2019programming}. A regular pattern is laid out with a conformal map of bounded scale factor or with conditions under which all faces turn by one common angle. For a single shape, the size of the triangles is graded or the cuts are computed. In both cases, the sheet does not select a shape by itself once it is cut, and the plates meet at points, which are built as thin bridges or compliant hinges and limit the scale of the sheet~\citep{segall2025reconfigurable,mesa2017nonlinear}.

\paragraph{Folded joints.} Folds of the sheet can take the place of the point hinge, as three creases at the tip of each cut~\citep{tang2019programmable,li2021geometric} or as folded prisms~\citep{dang2024folding}. However, these methods are limited to auxetic mechanisms of rotating shapes with non-zero area, since the hinges are formed from the face plates at the points where they meet in the original mechanism, which also limits the range of the hinge. In addition, the hinges use little material at each edge, and the kirigami pattern has many voids. Their fold angles follow the opening of the cut or keep the motion in the plane (Sec.~\ref{sec:jointgeom}, Fig.~\ref{fig:joints}d).

\paragraph{Shapes selected after fabrication.} A sheet can take several shapes if its folds are set for each of them, fold by fold between tiles~\citep{dorn2022kirigami} or through the neutral angles and the stiffness of the creases of an uncut origami~\citep{yu2023programming}. In the former work, one flat pattern takes six surfaces, and each shape is held by a support or by springs and stops on the fold angles~\citep{dorn2021structures}. These designs do not have a fold whose angle is independent of the opening and sets the axis of the joint out of the plane (Sec.~\ref{sec:program}).

\paragraph{Origami tessellations and loops of hinges.} Origami tessellations keep the sheet uncut and hide the surplus material in tucks~\citep{resch1968patent,tachi2013resch}, and a folded tessellation leads to the one shape of its crease pattern~\citep{callens2018flat}. Some closed chains of six hinges, such as kaleidocycles and the linkages of Bricard~\citep{schattschneider1977kaleidocycles,bricard1897memoire,chen2005threefold}, move with one degree of freedom although a count of their freedoms predicts none. They are made of bars, solids or thick panels and not from one flat sheet (Sec.~\ref{sec:loop}, Appendix~\ref{app:loopspace}).

\paragraph{Present work.} The present paper focuses on deriving a mechanism from the corresponding origami tessellation, which uses the entire flat material for its hinges and thereby helps to spread the force, and on programming its trajectory from flat to a target shape by locking the flap angles in such a way that the degrees of freedom of the overall mechanism are reduced. This allows the entire mechanism to be actuated with one hinge or at most a few hinges.

\begin{figure*}[!tp]
\centering
\includegraphics[width=\textwidth]{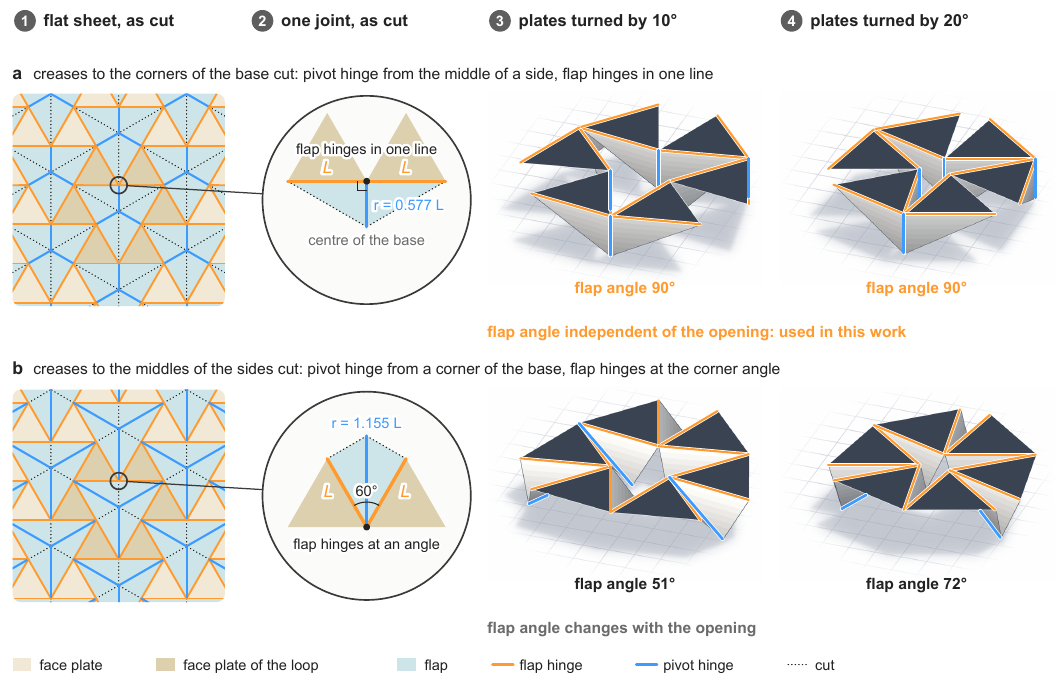}
\caption{The two variants of the conversion rule on the kagome pattern. (a) The creases from the centre of a base to its corners are cut, and the pivot hinge runs from the middle of a side towards the centre. (b) The creases to the middles of the sides are cut, and the pivot hinge runs from a corner of the base to its centre. (1) The sheet as cut, with the six face plates around one base in a darker colour. (2) The joint in the circle of panel 1, as cut. In (a), its two flap hinges of length $\Ledge$ lie in one line, and the pivot hinge of length $r=0.577\,\Ledge$ is perpendicular to both. In (b), the flap hinges meet at the corner angle of the base, $60^\circ$, and the pivot hinge of length $1.155\,\Ledge$ bisects this angle. (3, 4) These six plates in 3-D, with the face plates of the flat sheet turned in its plane by $10^\circ$ and $20^\circ$, neighbouring plates in opposite senses. In (a), the flaps stand square to the plates in both states. In (b), the flaps lie in the sheet as cut and turn to $51^\circ$ and $72^\circ$. All states drawn are free of intersections.}
\label{fig:variants}
\end{figure*}

\section{Kirigami from an Auxetic Mechanism}
\label{sec:conversion}
Our goal is a kirigami that replaces the ball joints of an auxetic mechanism by folds. Such a kirigami needs a rule for the cut, a flap geometry, and bases on which the flap hinges can stay locked.

\subsection{Conversion Rule}
To derive a kirigami that has the motions of an auxetic mechanism without its ball joints, we start from the mechanism, which consists of rigid elements that are connected to each other at single points. With \emph{face element} we mean a rigid element of the mechanism. A \emph{face plate} is a face element with area, such as a triangle of the kagome pattern, and a \emph{rod} is a face element without area, that is, a rigid edge between two joints. Rods occur in three of the four regular patterns of Sec.~\ref{sec:star} and in Huffman's extruded boxes. A \emph{joint} is a point at which two face elements meet, and a \emph{base} is a void between the face elements of the flat sheet, that is, the repeating element of the tessellation that shrinks or expands when the sheet contracts or expands.

An auxetic mechanism contracts when neighbouring face elements turn in opposite directions, as depicted in row 1 of Fig.~\ref{fig:convert}. During this motion, the bases shrink. An origami tessellation with the same faces keeps the material of each base in a tuck, which folds away below the faces (row 2). We use such a tessellation if its faces and rods have the sizes of the face elements and turn in the same senses as in the mechanism while it contracts from its open state. To obtain the kirigami, we propose to cut, inside each base, the creases whose kind of fold, mountain or valley, is opposite to that of the borders of the base, which are the face edges and the rods, and to keep all others (row 3). By this, the tuck becomes flaps, which are hinged to the face edges and to each other. The reason for this cut is that a joint lies on a side of one base, between two edges that are in one line in the crease pattern, and at the same time at a corner of a neighbouring base. In the uncut tessellation, the two face elements of a joint are connected twice, through the tucks of both bases. By the cut, the second connection is removed, and the slit between the two face elements can open as in the mechanism. On a star base (Sec.~\ref{sec:star}), whose tuck has creases from its centre to the joints in the middle of its sides and to its corners, the cut creases are those to the corners, as summarized in Algorithm~\ref{alg:convert}.

In the regular fold of Resch's triangular pattern, the face edges, which are the borders of the bases, are all mountain folds, and the cut creases are the valley folds from the centre of each base to its corners~\citep{tachi2013resch}. Cutting the creases of the other kind inside the bases, the mountain folds, gives a second variant of the rule (Appendix~\ref{app:closing}). Since the rule is stated by the kind of fold and not by the shape of the base, it can also be applied to bases of other kinds, which we tested on Huffman's extruded boxes~\citep{davis2013huffman} (Sec.~\ref{sec:boxes}). Row 4 of Fig.~\ref{fig:convert} shows the folded kirigami of the four regular patterns of Sec.~\ref{sec:star} and of the extruded boxes.

\citet{resch1968patent} introduced patterns in which polygonal faces meet while star-like tucks fold away beneath them, and \citet{tachi2013resch} generalized these patterns to freeform surfaces, as other works do with generalized Miura cells or variations of known tessellations~\citep{tachi2010freeform,dudte2016programming,evans2015gadgets}. \citet{yu2023programming} note that the Resch pattern with cut tucks becomes a kagome lattice. However, this lattice does not keep the tucks, which here stay hinged to the plates as flaps. Here, the joint is taken from the tucks of the tessellation and added to every base by one rule, as in shape grammars for origami patterns~\citep{yu2021rethinking} and auxetic patterns~\citep{nasiri2024grammars}.

\begin{algorithm}[!t]
\caption{Conversion of an auxetic mechanism into a kirigami on star bases}
\label{alg:convert}
\begin{algorithmic}[1]
\REQUIRE Face elements and joints of the mechanism in the flat in-line state, in which the two face edges of every joint lie in one line (Eq.~\ref{eq:flat}), with a joint in the middle of every side of every base, and the length $r\le r_{\max}$ of the pivot hinges (Eq.~\ref{eq:rmax})
\ENSURE Flaps, flap hinges and pivot hinges
\FOR{each base with centre $\mathbf{c}$}
  \FOR{each joint $\mathbf{o}$ in the middle of a side of the base}
    \STATE Add the crease from $\mathbf{o}$ towards $\mathbf{c}$ with length $r$ \COMMENT{pivot hinge}
    \STATE Add the two triangles between this crease and the two face edges that meet at $\mathbf{o}$ \COMMENT{flaps}
    \STATE Mark the two face edges as folds \COMMENT{flap hinges}
  \ENDFOR
  \STATE Cut along the lines from $\mathbf{c}$ to the corners of the base \COMMENT{the creases inside the base that fold opposite to its borders}
\ENDFOR
\end{algorithmic}
\end{algorithm}

By these cuts, each tuck is divided into pieces, which we call \emph{flaps}, and on star bases these are pairs of triangles, one pair per joint. The fold between a face element and its flap is referred to as a \emph{flap hinge}, and the fold between the two flaps of a joint as a \emph{pivot hinge}. The \emph{flap angle} $\fa$ is the fold angle of a flap hinge, with $\fa=90^\circ$ when the flap stands square to its face plate. Likewise, the \emph{pivot angle} $\pa$ is the fold angle of a pivot hinge, with $\pa=0^\circ$ when the two flaps lie in one plane and $\pa<0^\circ$ when the slit at the joint closes. A hinge is \emph{locked} when its angle is held, and \emph{free} otherwise. Since every flap is hinged to a whole face edge, each edge of a face plate carries one flap (Fig.~\ref{fig:joints}b). On star bases, the pivot hinge has a length $r\le r_{\max}$, where $r_{\max}$ is the distance from the joint to the centre of its base (Eq.~\ref{eq:rmax}).

On star bases, the three folds that remain after the cut at a joint, its two flap hinges and its pivot hinge, pass through the joint. Three hinge lines through one point form a spherical joint, which allows the same three rotations as a ball joint (Prop.~\ref{prop:joint}), as the three creases of the folded hinge at the tip of a cut do (Fig.~\ref{fig:joints}d, left). In addition, the flap joint of a star base keeps the count of freedoms of the mechanism. A kirigami with $P$ face elements and $J$ joints, each with two flaps of its own, has $P+2J$ rigid bodies and $3J$ hinges, each of which removes five freedoms, so that
\begin{equation}
6\,(P+2J)-5\cdot 3J \;=\; 6P-3J ,
\label{eq:count}
\end{equation}
which is the count of $P$ bodies on $J$ ball joints. As long as the two face edges of a joint are not in one line, the kirigami on star bases with all hinges free has, to first order, the motions of the mechanism (Prop.~\ref{prop:conversion}). Where one flap serves two joints, as on the extruded boxes of Sec.~\ref{sec:boxes}, this count does not apply.

In earlier auxetic sheets, the joint limits the scale at which the surface can be built. Thin joints of felt models break during the rotation, while thick joints limit it~\citep{segall2025reconfigurable}. At architectural scale, compliant hinges for the motion in the plane~\citep{mesa2017nonlinear} and kerf-bending joints with two overlaid layers~\citep{hayashi2024bilayer,hayashi2025multilayer} have been used. \citet{dang2024folding} folded a sheet with creases and slits into kagome and square lattices of prisms, whose hinges are perpendicular to the lattice and can be locked by attaching flaps. Their work focuses rather on making solid three-dimensional models of auxetic patterns from paper patterns, which actuate along a plane. \citet{tang2019programmable} added one mountain and two valley creases at the tips of the line cuts of square and triangular patterns, which form a tetrahedron hinge, and obtained shapes such as a dome from fold angles that are programmed into the layers of the sheet during fabrication. In the analysis of this hinge by \citet{li2021geometric}, the fold angles depend on the opening of the cuts.

The flap joint differs from the folded hinge at the tip of a cut~\citep{tang2019programmable,li2021geometric} in three respects (Fig.~\ref{fig:joints}d). (i) Its folds run along whole face edges, on star bases with hinge lines of a total length $2\Ledge+r$ per joint, while the three creases of that hinge meet at the tip of the cut. (ii) Its two flap hinges lie in one line in the in-line state, in which the pattern is cut, and on star bases the flap angle does not depend on the opening (Sec.~\ref{sec:star}). (iii) Our kirigami is cut with open slits and contracts, whereas those patterns are line cuts in a closed sheet that opens. Since our pattern is derived from the open state of the mechanism, the material of the tucks remains for the three hinges that act as each ball joint, whereas a bridge or the creases at the tip of a line cut connect two plates over a small width. The hinges of these works join plates of square and triangular patterns but provide no joint for a rod, which by the conversion rule becomes the fold between two flaps (Fig.~\ref{fig:joints}a).

In the second variant of the rule, the creases to the middles of the sides are cut instead (Fig.~\ref{fig:variants}b, Appendix~\ref{app:closing}). Its two flap hinges meet at a corner of the base, and the flap angle grows to $72^\circ$ when all plates have turned by $20^\circ$, whereas in the first variant the flaps stay square to the plates (Fig.~\ref{fig:variants}a). Since the sheet is programmed by locking the flap hinges, which in the second variant have to turn with the opening of the sheet (Appendix~\ref{app:closing}), the following sections use the first variant.

\subsection{Geometry of the Flap Joint}
\label{sec:jointgeom}
To lock and actuate the hinges, their angles have to be known for a given position of the face elements. We consider a joint of a star base at point $\mathbf{o}$ between two face elements, with unit vectors $\mathbf{u}_1$ and $\mathbf{u}_2$ along the two face edges that carry the flaps (Fig.~\ref{fig:joints}c). Each flap is chosen as a right triangle with the right angle at the joint. One leg of this triangle is the face edge, of length $\Ledge$, and the other leg is the pivot hinge, of length $r$, which the two flaps share. With this choice, the pivot hinge is perpendicular to both face edges,
\begin{equation}
\mathbf{d} = \pm\,\frac{\mathbf{u}_1\times\mathbf{u}_2}{\lVert\mathbf{u}_1\times\mathbf{u}_2\rVert},
\label{eq:d}
\end{equation}
and the common corner of the two flaps is $\mathbf{o}+r\,\mathbf{d}$. The sign selects the side of the sheet on which the flaps lie, and apart from this sign the flaps and the three hinge angles of a joint are set by its two face edges. With $\mathbf{n}_k$ the normal of face element $k$ and $\mathbf{m}_k$ the unit vector in its plane that is perpendicular to its edge and points away from the element, the angles are
\begin{equation}
\begin{aligned}
\fa_k &= \operatorname{atan2}\!\left(-\mathbf{d}\cdot\mathbf{n}_k,\ \mathbf{d}\cdot\mathbf{m}_k\right),\\
\pa &= 180^\circ-\angle(\mathbf{u}_1,\mathbf{u}_2),
\end{aligned}
\label{eq:ab}
\end{equation}
where the angle between the edges is measured about $\mathbf{d}$ on the side of the base.

\begin{figure}[!tp]
\centering
\includegraphics[width=\columnwidth]{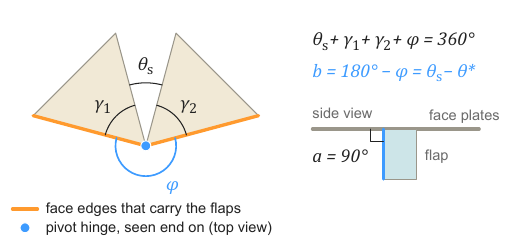}
\caption{Prop.~\ref{prop:flat}: a joint of a flat sheet, seen along its pivot hinge. The slit $\theta_{\mathrm{s}}$, the corner angles $\gamma_1$ and $\gamma_2$, and the angle $\varphi$ between the two face edges that carry the flaps add up to $360^\circ$. Right: the flaps stand square to the face plates.}
\label{fig:pflat}
\end{figure}

For a flat sheet, both face edges lie in the plane of the sheet, and $\mathbf{d}$ is the normal of the sheet. In this case, the flaps stand square to the face plates at every opening of the mechanism other than the in-line state, and only the pivot angle changes (Prop.~\ref{prop:flat}, Fig.~\ref{fig:pflat}). If the two face elements have corner angles $\gamma_1$ and $\gamma_2$ at the joint and the slit between them is open by the angle $\theta_{\mathrm{s}}$, then
\begin{equation}
\fa = 90^\circ,\qquad \pa=\theta_{\mathrm{s}}-\theta^{*},\qquad \theta^{*}=180^\circ-\gamma_1-\gamma_2 .
\label{eq:flat}
\end{equation}
For the kagome pattern, $\theta^{*}=60^\circ$, and $\pa=-60^\circ$ then corresponds to the closed slit of the flat sheet.

We call the state $\theta_{\mathrm{s}}=\theta^{*}$, in which $\pa=0^\circ$, the \emph{in-line state}. In this state, the two face edges of the joint are in one line, the two flaps lie in one plane, and the sheet is the flat crease pattern of Fig.~\ref{fig:convert}. The cross product of Eq.~\ref{eq:d} then vanishes, and the direction of the pivot hinge is given by the flap angle (Eq.~\ref{eq:axis}). Since the two flap hinges lie in one line as well, the two flaps can turn about this line as one body, and the flap angle can be set to any value while the face plates stay flat. The sheet as cut is therefore given its flap angles in this state, before the flap hinges are locked. The three hinge lines of a joint then lie in one plane, and a joint with free hinges has two rotations instead of three (Prop.~\ref{prop:joint}, Fig.~\ref{fig:joints}d, right), which has no effect once the flap hinges are locked. The flat sheets of Secs.~\ref{sec:program} to~\ref{sec:results} are built in this state.

The pivot angle also sets the size of the sheet. For the kagome triangle, with corner angles of $60^\circ$, and both flap hinges locked at $\fa$, the turn by $\pa$ about the pivot hinge gives exactly the distance $D$ between the centroids of the two plates of the joint,
\begin{equation}
\frac{D^{2}}{\Ledge^{2}}=\frac{2}{3}+\frac{\cos\pa}{3}+\frac{\sin\fa\,\sin\pa}{\sqrt{3}}-\frac{\cos^{2}\fa}{6}\,\bigl(1-\cos\pa\bigr),
\label{eq:scale}
\end{equation}
where a negative pivot angle closes the slit. For $\fa=90^\circ$, $D/\Ledge=\tfrac{2}{\sqrt{3}}\sin(60^\circ+\pa/2)$ grows from $1/\sqrt{3}$ for closed slits through 1 in the in-line state to $2/\sqrt{3}$ at $\pa=60^\circ$, which we call the \emph{widest opening}. This relation holds for one joint, and it is a scale factor of the whole sheet only when all joints share $\pa$ and $\fa$. With the three base groups of Sec.~\ref{sec:basegroups}, the in-plane motion contains no flap angle to first order (Prop.~\ref{prop:cot}), and the Poisson's ratio of the sheet is $-1$, as for rotating triangles~\citep{grima2006triangles}.

\begin{figure*}[!tp]
\centering
\includegraphics[width=\textwidth]{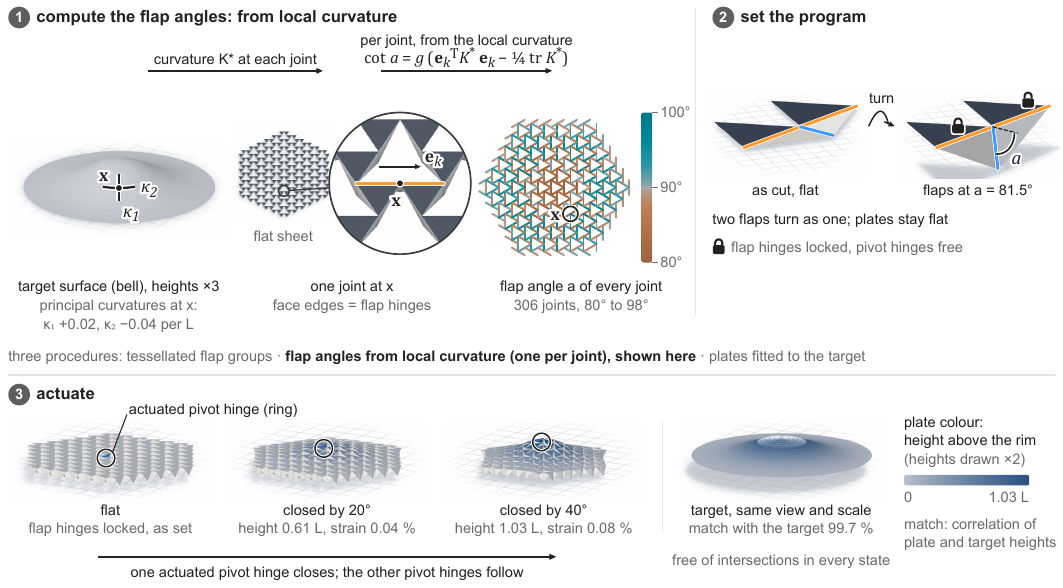}
\caption{Programming a sheet in three steps, on a flat kagome sheet of 216 plates programmed for a bell by the local-curvature rule. (1) Compute the flap angles. From the curvature $\mathbf{K}^{*}$ of the target at a joint with face edges along $\mathbf{e}_k$ to the flap angle of every joint (Eq.~\ref{eq:local}), on the hinge map, in which every face edge is one flap hinge. (2) Set the program. Both flaps of a joint turn about the line of its flap hinges while the plates stay flat, and are locked. (3) Actuate. One pivot hinge (ring) closes the sheet by $20^\circ$ and $40^\circ$, with the target at the same scale.}
\label{fig:program}
\end{figure*}

\subsection{Star Bases}
\label{sec:star}
To program the sheet, the flap hinges have to stay locked while the sheet moves, which the second variant of the rule (Fig.~\ref{fig:variants}b) does not allow. For this, the two flap hinges of a joint have to lie in one line in the in-line state, with the pivot hinge between them and perpendicular to both. This is the case when a base has two face edges per side, so that a joint sits in the middle of every side and the flaps fold like a star. We call such a base a \emph{star base}, as found in the patterns of \citet{resch1968patent}. The rectangular bases of the extruded boxes, whose long sides carry a face edge, a rod and a face edge in one line, also have this property. On this pattern, we only locked all flap hinges at one common angle, and groups of angles were not tried (Sec.~\ref{sec:boxes}). Following the construction of \citet{tachi2013resch}, the regular patterns of this kind are (i) triangles with triangular bases, which is the kagome pattern, (ii) squares with rods and square bases, (iii) hexagons with rods and triangular bases, and (iv) triangles with rods and hexagonal bases, as depicted in Fig.~\ref{fig:family} (Table~\ref{tab:patterns}). On all four patterns, the flap angle of the flat sheet stays at $90^\circ$ while the sheet opens in its plane away from the in-line state (Prop.~\ref{prop:flat}, Appendix~\ref{app:closing}).

\begin{figure}[!htbp]
\centering
\includegraphics[width=\columnwidth]{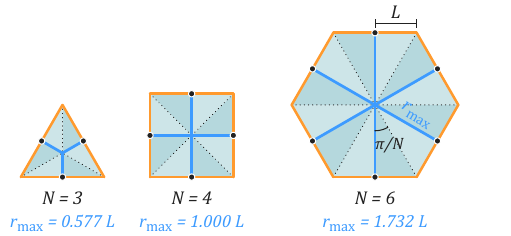}
\caption{Prop.~\ref{prop:rmax}: flaps with the longest pivot hinge in bases with $N=3$, $4$ and $6$ sides of length $2\Ledge$. Each flap is the right triangle between a half side (orange), the apothem (blue) and the line from a corner to the centre (dotted), and the $2N$ flaps tile the base.}
\label{fig:prmax}
\end{figure}

The star base also limits the length of the pivot hinge. For a base that is a regular polygon with $N$ sides of length $2\Ledge$, the flaps fill the base when the pivot hinge reaches its centre, which gives the longest pivot hinge
\begin{equation}
r_{\max}=\Ledge\cot\frac{\pi}{N}
\label{eq:rmax}
\end{equation}
(Fig.~\ref{fig:prmax}, Prop.~\ref{prop:rmax}, Table~\ref{tab:patterns}). A shorter pivot hinge leaves an opening in the middle of the base without changing the hinge lines (the lengths used are given in Appendix~\ref{app:params}). In the flat sheet, a flap reaches $r\sin\fa\le r_{\max}$ below its plate.

\subsection{A Base of Another Kind: Extruded Boxes}
\label{sec:boxes}
As an example of a base of another kind, we applied the rule to Huffman's extruded boxes~\citep{davis2013huffman} (Fig.~\ref{fig:convert}, fifth column), with the crease pattern as distributed with Origami Simulator~\citep{ghassaei2018fast}. Its mechanism also consists of squares and rods, but its bases are rectangles of $2\Ledge$ by $4\Ledge$, whose long sides carry the edge of a square, a rod and the edge of a square in one line. Inside each base, two mountain folds run across the base from joint to joint, a valley fold joins their middles, and four valley folds run from these middles to the corners of the base. The borders of the bases are all mountain folds, so the rule cuts the five valley folds. The two lines across the base are kept as pivot hinges. At every joint, a flap hinge on the edge of the square, in one line with the rod, and a pivot hinge perpendicular to it pass through the joint. Unlike on star bases, the flap on a rod is one rectangle that serves both joints of the rod, and a small triangle on each short side of the base hangs on the rod alone.

To test this kirigami, we used a bar-and-hinge model of the kind of Sec.~\ref{sec:model} (Table~\ref{tab:solver}). On patches of 9, 16 and 25 bases, the flaps of this kirigami were raised from $5^\circ$ to $90^\circ$, and its squares were then turned by $14^\circ$ along the uniform contraction. The largest strain was $2\times10^{-15}$ on 9 bases and below $10^{-11}$ on the larger patches, and the state reached on 9 bases is free of intersections. With the flap hinges locked at $90^\circ$ in the flat state, the sheet kept, to first order, all in-plane motions of its squares and rods, among them the uniform contraction with a Poisson's ratio of $-1$, and no motion out of its plane. These results suggest that the rule can give a kirigami with the in-plane motions of the mechanism on a base that is not a star base. However, since the shared rod flap ties the rotations of the two ends of a rod about the line of the rod, the squares have one freedom per rod fewer out of the plane than on ball joints, so that Eq.~\ref{eq:count} and part (iii) of Prop.~\ref{prop:conversion} do not apply. With all flap hinges locked at one common angle of $60^\circ$, $30^\circ$ or $10^\circ$ in the flat state, the flat sheet was nearly rigid, with 18 \emph{free modes} on every patch, that is, motions with an eigenvalue of the stiffness below $10^{-12}$ of the bar stiffness, most of them out of its plane. One common flap angle away from $90^\circ$ also leaves the flat kagome sheet strained or jammed when it is actuated (Sec.~\ref{sec:resgroups}). Other settings of the flap angles, such as groups, and the programming of a curved shape were not tried on this pattern.

\begin{table}[!tp]
\centering\small
\setlength{\tabcolsep}{4pt}
\begin{tabular}{@{}lcccl@{}}
\toprule
Pattern & $N$ & $r_{\max}/\Ledge$ & \begin{tabular}[b]{@{}c@{}}Base\\ groups\end{tabular} & \begin{tabular}[b]{@{}l@{}}One actuated\\ hinge: groups /\\ fitted dome\end{tabular} \\
\midrule
Triangles (kagome) & 3 & 0.577 & 3 & deploys \\
Squares and rods & 4 & 1.000 & 2 & deploys / strained \\
Hexagons and rods & 3 & 0.577 & 2 & jams \\
Triangles and rods & 6 & 1.732 & 1 & underconstrained \\
\bottomrule
\end{tabular}
\caption{The regular patterns with star bases. $N$: sides of the base. $r_{\max}$: longest pivot hinge. Base groups: number of groups of flap hinges in the layout of Sec.~\ref{sec:basegroups}. One actuated hinge: class of Eq.~\ref{eq:classes} (deploys: plate strain below $0.1\,\%$) of a flat sheet with base groups and of plates fitted to a dome, given once where the two classes agree, as run in Appendix~\ref{app:extended}.}
\label{tab:patterns}
\end{table}

\begin{figure*}[!tp]
\centering
\includegraphics[width=\textwidth]{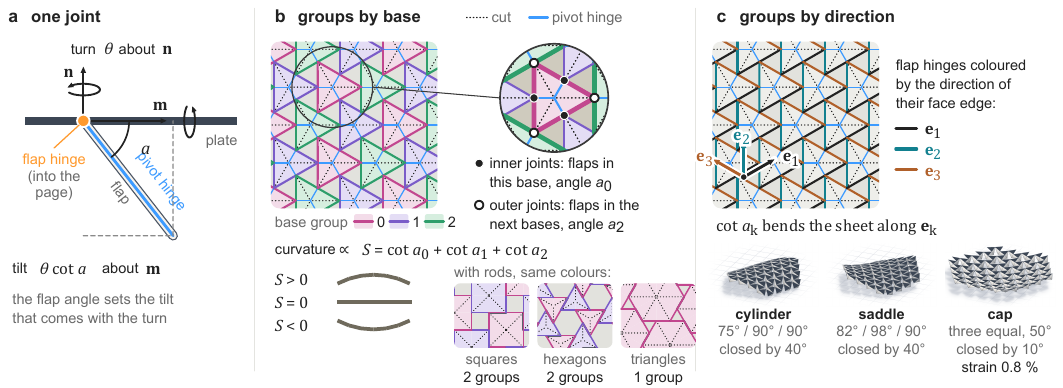}
\caption{Groups of flap hinges and the shapes they give. (a) One joint, whose turn $\theta$ about $\mathbf{n}$ comes with a tilt $\theta\cot\fa$ about $\mathbf{m}$ (Eq.~\ref{eq:tilt}). (b) Grouped by base, on a flat kagome patch with the bases tinted 0, 1 and 2 in cyclic order and every flap hinge in the colour of the base of its flaps. Side views for a sum $S$ of the three cotangents above, at and below zero (Eq.~\ref{eq:kappa}), and the three patterns with rods. (c) Grouped by the direction $\mathbf{e}_k$ of the face edges (Eq.~\ref{eq:kdir}): a cylinder and a saddle closed by $40^\circ$, and a cap closed by $10^\circ$ with a plate strain of $0.8\,\%$.}
\label{fig:groups}
\end{figure*}

\section{Programming a Sheet}
\label{sec:program}

To program a sheet for a target surface, its flap hinges are folded to chosen angles and locked, while its pivot hinges stay free. A locked flap angle inclines the pivot hinge of its joint against the plate (Eq.~\ref{eq:axis}). A turn of two neighbouring plates against each other in the plane of the sheet, by an angle $\theta$ that is measured from the in-line state and is negative when the slit closes, then comes with a tilt out of this plane, which is proportional to the cotangent of the flap angle (Eq.~\ref{eq:tilt}, Fig.~\ref{fig:groups}a). Over the sheet, these tilts add up to a curvature. If the flap hinges share three angles by the base of their flaps, the sheet bends into a cap whose curvature is proportional to the sum of the three cotangents. If they share them by the direction of their face edges, each cotangent bends the sheet along its direction (Eqs.~\ref{eq:kappa} and~\ref{eq:kdir}). The procedures below use these relations from the target to the flap angles, which Sec.~\ref{sec:curvature} derives, and Sec.~\ref{sec:loop} gives the conditions under which a sheet with locked flap hinges can move.

The three procedures below set three shared angles, one angle per joint, or one angle per flap hinge. Groups and the local-curvature rule set the flap angles of a flat kagome sheet in the state in which it is cut (in-line state, Sec.~\ref{sec:jointgeom}), whereas plates fitted to the target, in short fitted plates, place the plates of the same pattern on the target and take the flap angles from their positions.
Programming a sheet takes three steps, as depicted in Fig.~\ref{fig:program} and summarized in Algorithm~\ref{alg:program}. In the first step, the flap angles are computed for the target by one of the three procedures. In the second step, the program is set on the sheet, that is, every flap hinge is folded to its angle and locked. In the third step, the sheet is actuated at its pivot hinges by one or a few actuators, which move it between the flat state, or for fitted plates a nearly flat state with the plate centres within $0.1\,\Ledge$ of a plane (Sec.~\ref{sec:drive}), and the target.

The procedures relate to earlier ways of giving an auxetic sheet a curved shape. \citet{konakovic2016beyond} modelled a sheet with a regular pattern of slits as a linkage of triangles and designed curved surfaces with a conformal map of bounded scale factor. \citet{segall2025reconfigurable} derived the conditions under which a planar tiling can be cut into a kirigami whose faces turn by one common angle. Related work treats arbitrary planar graphs~\citep{segall2026uniformly}, single tiles of the 17 wallpaper groups~\citep{cheng2026monotile} and hierarchical rotating squares~\citep{gatt2015hierarchical}. For one prescribed shape, the pattern itself is designed, by grading the size of the triangles~\citep{konakovic2018rapid} or by computing cut patterns that deploy from a compact state~\citep{choi2019programming,dudte2023additive}. Variants cover quad patterns, cuts that are not periodic, bistable cells and curved boundaries~\citep{jiang2020quad,celli2018shape,chen2021bistable,rafsanjani2016bistable,hong2022boundary}. Among the designs whose shape is selected after fabrication, the directions of the folds select the target in the pluripotent lattice of \citet{sussman2015algorithmic}, and a property of the parts is changed in the thermally reprogrammable lattice of \citet{ziervogel2025thermally} and in the metamaterial robot of \citet{zhou2026reprogrammable}. Here, the pattern stays regular, and only the locked flap angles change with the target.

\begin{algorithm}[!t]
\caption{Programming and actuating a sheet}
\label{alg:program}
\begin{algorithmic}[1]
\REQUIRE Target surface, pattern with star bases (kagome for Algorithms~\ref{alg:groups} and~\ref{alg:local}), procedure, range of the flap angles
\ENSURE Flap angle $\fa$ of every flap hinge, side of the flaps of every loop, actuated pivot hinge and direction of its command
\STATE Compute the flap angles by groups (Algorithm~\ref{alg:groups}), the local-curvature rule (Algorithm~\ref{alg:local}) or plates fitted to the target (Algorithm~\ref{alg:fitted}) \COMMENT{step 1}
\STATE Move the flaps of a loop to the other side of the sheet where flaps intersect (Sec.~\ref{sec:flip}) \COMMENT{step 1}
\STATE Fold every flap hinge to its angle and lock it, in the flat in-line sheet for groups, the local-curvature rule and fitted plates with one angle per joint, or on the target for fitted plates with both angles \COMMENT{step 2}
\STATE Actuate the pivot hinge nearest the centre of the sheet, which moves the sheet between the flat or nearly flat state and the target \COMMENT{step 3}
\end{algorithmic}
\end{algorithm}

\subsection{Tessellated Flap Groups}

\label{sec:groups}
In the first procedure, the flap hinges of a flat sheet are sorted into three groups, each group shares one angle, and the grouping repeats over the sheet as a tessellation (Fig.~\ref{fig:groups}b and c, Algorithm~\ref{alg:groups}). We call these \emph{tessellated flap groups}, in short groups, and use two layouts of them.

\paragraph{Groups by base.} For \emph{base groups}, the bases are coloured in a cyclic order (Sec.~\ref{sec:basegroups}), and a flap hinge takes the angle of the colour of the base in which its flap lies. With this layout, every loop of the sheet, the six plates around one base with their flaps, can move on its own with its flap hinges locked (Sec.~\ref{sec:settings}).

\paragraph{Groups by direction.} For \emph{direction groups}, a flap hinge takes the angle of the direction of its face edge.

In both layouts, the three angles are chosen for the curvature that the sheet is to take, with the curvature of a cap of Eq.~\ref{eq:kappa} for base groups (Sec.~\ref{sec:basegroups}) and the curvature tensor of Eq.~\ref{eq:kdir} for direction groups (Sec.~\ref{sec:direction}). Groups give shapes with one curvature tensor over the whole sheet, such as a cap, a cylinder or a saddle, and a profile curved in one direction only when the angle of one direction group changes from region to region along this direction.

\begin{algorithm}[!t]
\caption{Tessellated flap groups}
\label{alg:groups}
\begin{algorithmic}[1]
\REQUIRE Flat kagome sheet in the in-line state, curvature tensor $\mathbf{K}^{*}$ of the target, the same over the whole sheet, or a profile curved along one direction of the pattern, turn $\theta$ at which the target is to be reached, range of the flap angles
\ENSURE Group of every flap hinge and its flap angle
\IF{the two principal curvatures of $\mathbf{K}^{*}$ are equal to $\kappa$ (a cap, or $\kappa=0$)}
  \STATE Colour the bases in cyclic order and group the flap hinges by the base of their flaps (Sec.~\ref{sec:basegroups})
  \STATE Choose $\fa_0$, $\fa_1$, $\fa_2$ with $\cot\fa_0+\cot\fa_1+\cot\fa_2=3\Ledge\kappa/\theta$ \COMMENT{Eq.~\ref{eq:kappa}}
\ELSE
  \STATE Group the flap hinges by the direction $\mathbf{e}_k$ of their face edges (Sec.~\ref{sec:direction})
  \STATE $\cot\fa_k\leftarrow\frac{2\Ledge}{\theta}\left(\mathbf{e}_k^{\mathsf{T}}\mathbf{K}^{*}\mathbf{e}_k-\tfrac{1}{4}\operatorname{tr}\mathbf{K}^{*}\right)$ for $k=1,2,3$ \COMMENT{Eq.~\ref{eq:kdir} solved}
  \STATE For a profile curved along $\mathbf{e}_k$, apply the last line region by region along $\mathbf{e}_k$, which leaves the other two angles at $90^\circ$
\ENDIF
\STATE Check that every angle lies in the range of the flap angles
\end{algorithmic}
\end{algorithm}

\subsection{Flap Angles from Local Curvature}

\begin{figure*}[!tp]
\centering
\includegraphics[width=\textwidth]{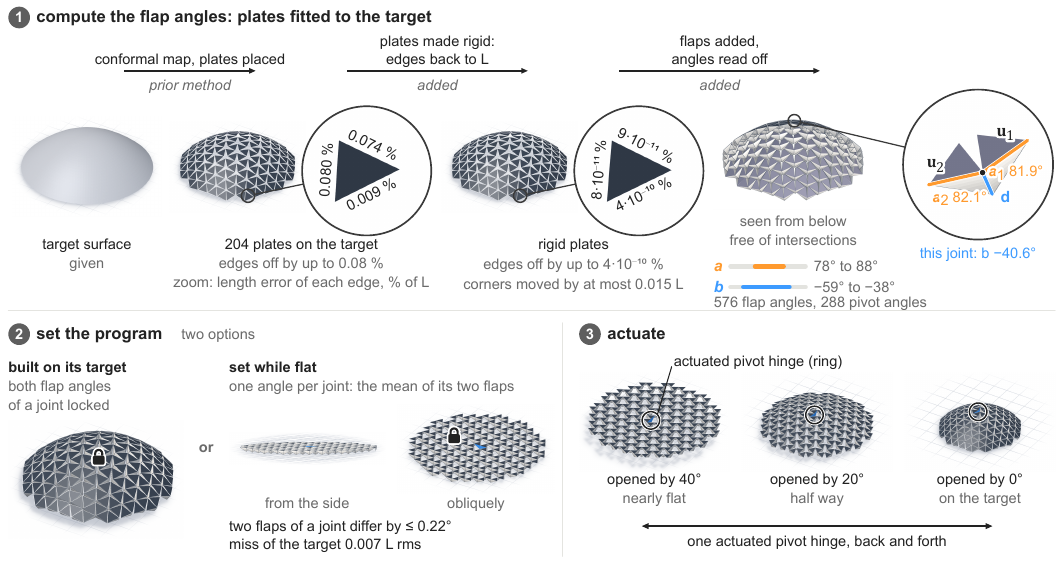}
\caption{Programming by plates fitted to the target, on a dome of 204 plates. (1) Compute the flap angles. The plates are placed on the target by an existing design method, made rigid (Eq.~\ref{eq:rigid}), and given flaps at every joint (Eqs.~\ref{eq:d} and~\ref{eq:ab}). The circles give the length error of each edge of one plate, in percent of $\Ledge$, before and after the plates are made rigid, and the bars the ranges of the flap and pivot angles. (2) Set the program, on the target with both angles of a joint, or flat with their mean. (3) Actuate. One actuated pivot hinge (ring) moves the sheet between nearly flat and the target (Fig.~\ref{fig:procedures}a).}
\label{fig:fitted}
\end{figure*}

\label{sec:local}
To reach shapes whose curvature changes over the sheet, we apply Eq.~\ref{eq:kdir}, the curvature tensor of a periodic sheet with direction groups (Sec.~\ref{sec:direction}), point by point (Fig.~\ref{fig:program}, Algorithm~\ref{alg:local}), which we call the \emph{local-curvature rule}. At every point, the three directions of the pattern provide three cotangents, and the curvature tensor $\mathbf{K}^{*}$ of the target has three independent components. Solved for the cotangents, Eq.~\ref{eq:kdir} gives, for a joint at position $\mathbf{x}$ of the flat sheet whose face edges have the direction $\mathbf{e}_k$,
\begin{equation}
\cot \fa(\mathbf{x})=g\left(\mathbf{e}_k^{\mathsf{T}}\,\mathbf{K}^{*}(\mathbf{x})\,\mathbf{e}_k-\tfrac{1}{4}\operatorname{tr}\mathbf{K}^{*}(\mathbf{x})\right).
\label{eq:local}
\end{equation}
A joint thus takes its flap angle from the curvature of the target along its own face edges, reduced by half of the mean curvature, since each of the other two directions, which lie at $60^\circ$ to $\mathbf{e}_k$, adds a quarter of its cotangent to the curvature along $\mathbf{e}_k$. Here, $g$ is a gain, which by Eq.~\ref{eq:kdir} is $g=2\Ledge/\theta$, where $\theta$ is the turn at which the target curvature is reached. Since $\theta$ is signed, the gain is negative for a sheet that is to reach its target while the actuated hinge closes, in which case every flap angle $\fa$ is replaced by $180^\circ-\fa$. In our experiments, we set the size of $g$ such that the flap angles span a chosen range around $90^\circ$, so that the turn $\theta=2\Ledge/g$ at which the target curvature is reached follows from this range. Its sign is set such that the direction of the actuation with the lower plate strain (Sec.~\ref{sec:model}) gives the target the right way up (Sec.~\ref{sec:reslocal}). For a target given as a height over the flat sheet, $\mathbf{K}^{*}$ is the matrix of its second derivatives, which is its curvature tensor for small slopes, and every flap hinge is set from local quantities without a solver. A uniform cap gives the same angle at every joint, and with this setting our sheets are strained or jam (Eq.~\ref{eq:classes}, Appendix~\ref{app:extended}), so that a cap is programmed with base groups.

\begin{algorithm}[!t]
\caption{Flap angles from local curvature}
\label{alg:local}
\begin{algorithmic}[1]
\REQUIRE Flat kagome sheet in the in-line state, curvature tensor $\mathbf{K}^{*}(\mathbf{x})$ of the target over the flat sheet (for a height over the sheet, its second derivatives), range of the flap angles, direction of the actuation
\ENSURE Flap angle $\fa$ of every joint, for both of its flap hinges, and the sign of the gain $g$
\STATE $\lvert g\rvert\leftarrow$ gain for which the flap angles of all joints span the range
\STATE $g<0$ if the target is to be reached while the actuated hinge closes, else $g>0$ \COMMENT{in our experiments, the direction with the lower plate strain}
\FOR{each joint of the flat sheet, at position $\mathbf{x}$ and with face edges along $\mathbf{e}_k$}
  \STATE $\mathbf{K}^{*}\leftarrow$ curvature tensor of the target at $\mathbf{x}$
  \STATE $\cot \fa\leftarrow g\left(\mathbf{e}_k^{\mathsf{T}}\mathbf{K}^{*}\mathbf{e}_k-\tfrac{1}{4}\operatorname{tr}\mathbf{K}^{*}\right)$ \COMMENT{Eq.~\ref{eq:local}}
\ENDFOR
\end{algorithmic}
\end{algorithm}

For the test of mobile loops in Sec.~\ref{sec:linktypes}, we also consider a design with one angle per loop. The three joints whose flaps lie in the base of a loop, its inner joints (Sec.~\ref{sec:kaleido}), share one angle, with a cotangent proportional to the mean curvature $H^{*}$ of the target at the centre of the loop. Since every joint is an inner joint of exactly one loop, every loop is then mobile by Eq.~\ref{eq:rule} of Sec.~\ref{sec:settings}.

\subsection{Plates Fitted to the Target}

\label{sec:fit}
In the third procedure, the face plates are placed on the target surface, and the flap angles are computed from the flaps, in four steps (Algorithm~\ref{alg:fitted}), shown from left to right in band 1 of Fig.~\ref{fig:fitted}. The target surface is defined, the face plates are placed on it, the plates are corrected to make them rigid, and the flaps are added and the flap and pivot angles determined at every joint. The first two steps follow an existing design method for auxetic surfaces~\citep{konakovic2016beyond}, with a conformal map and a projection-based solver (Appendix~\ref{app:params}), and are not part of this investigation. Unlike the first two procedures, this one uses no curvature relation, only the geometry of the flap joint of Sec.~\ref{sec:jointgeom}.

As in the work of \citet{dorn2022kirigami}, the parts are placed on the target first and connected afterwards, and the last two steps are added in the present work. \citet{dorn2022kirigami} placed tiles on six target surfaces by optimization and connected them by folded faces, so that one flat pattern takes all six shapes when the angles of its folds are changed. Their prototype was held in each shape by a printed support and glue, and \citet{dorn2021structures} made two states of such a surface rigid by springs and stops on the fold angles. Since the flaps are computed from the edges of the face plates, the placed plates, whose edges are not exactly of the length $\Ledge$, are then made rigid by a second solver. With $\mathbf{x}_i$ the corners of the plates, where neighbouring plates share the corner at their joint, and $\mathbf{x}_i^{0}$ their placed positions, this solver minimizes
\begin{equation}
\sum_{(i,j)}\Bigl(\frac{\lVert\mathbf{x}_i-\mathbf{x}_j\rVert}{\Ledge}-1\Bigr)^{2}+\frac{w^{2}}{\Ledge^{2}}\sum_{i}\Bigl(d_S(\mathbf{x}_i)^{2}+\mu^{2}\,\lVert\mathbf{x}_i-\mathbf{x}_i^{0}\rVert^{2}\Bigr),
\label{eq:rigid}
\end{equation}
where the first sum runs over the edges of all plates and $d_S$ is the distance from the target surface $S$. The first term restores the edge length $\Ledge$, which fixes the shape of a triangular plate. The second term keeps the corners near the target, with a weak pull towards their placed positions. In our experiments, $\mu=0.01$, and $w$ is lowered from $0.3$ to $3\times10^{-4}$ in four stages. On the dome sheet of 204 plates of Fig.~\ref{fig:fitted}, this step reduces the error of the edge lengths from $0.08\,\%$ to $4\times10^{-10}\,\%$, while the corners move by at most $0.015\,\Ledge$. The values for a spherical cap of 552 plates are given in Appendix~\ref{app:params}.
The flaps are then added joint by joint with Eq.~\ref{eq:d}, and the two flap angles and the pivot angle of every joint follow from Eq.~\ref{eq:ab}. Every flap hinge has its own angle, and the sheet is designed in its curved state, from which it has to open to become nearly flat. With different angles on the two flaps of a joint, the flaps give two different pivot hinge lines in the in-line state, and in any other flat state all flaps stand at $90^\circ$ (Prop.~\ref{prop:flat}). With rigid plates and flaps, the sheet therefore cannot be set exactly flat, and it is built on its target, where every fold of the model is at rest. If both flaps of a joint receive the mean of their two angles, the joint has a single pivot hinge line in the in-line state, and the flap angles can be set and locked while the sheet lies flat. The shape then differs from the target (Sec.~\ref{sec:drive}).

\begin{algorithm}[H]
\caption{Plates fitted to the target}
\label{alg:fitted}
\begin{algorithmic}[1]
\REQUIRE Target surface $S$, pattern with star bases, plate edge $\Ledge$, length $r$ of the pivot hinges
\ENSURE Rigid face plates on the target, flap angle of every flap hinge, pivot angle of every joint
\STATE Place the face plates on $S$ with a conformal map and a projection-based solver~\citep{konakovic2016beyond} \COMMENT{prior method}
\STATE Make the plates rigid by minimizing Eq.~\ref{eq:rigid}, with $w$ lowered in stages
\FOR{each joint $\mathbf{o}$, with face edges along $\mathbf{u}_1$ and $\mathbf{u}_2$}
  \STATE $\mathbf{d}\leftarrow$ pivot hinge from Eq.~\ref{eq:d}, and add the two flaps with the common corner $\mathbf{o}+r\,\mathbf{d}$
  \STATE $\fa_1$, $\fa_2$, $\pa\leftarrow$ angles of the joint from Eq.~\ref{eq:ab}
\ENDFOR
\STATE Optionally, for a sheet that is set while flat: $\fa_1,\fa_2\leftarrow(\fa_1+\fa_2)/2$ at every joint
\end{algorithmic}
\end{algorithm}

\begin{figure}[!tp]
\centering
\includegraphics[width=\columnwidth]{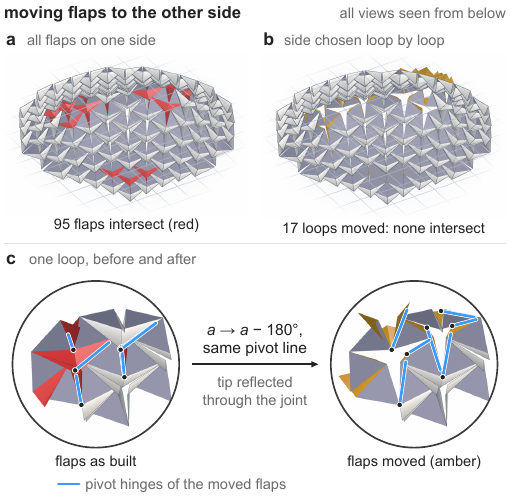}
\caption{Moving flaps to the other side, on the fitted two-bump sheet of 206 plates, seen from below. (a) All flaps on one side, with flaps that intersect another flap or a plate in red. (b) The flaps of 17 loops (amber) moved to the other side, after which none intersect. (c) One moved loop before and after: its flap angles change from $\fa$ to $\fa-180^\circ$ about the same pivot hinge lines.}
\label{fig:flip}
\end{figure}

\subsection{Moving Flaps to the Other Side of the Sheet}
\label{sec:flip}
The flaps hang below the face plates, and on a curved sheet the flaps of neighbouring joints can run into each other. The sign in Eq.~\ref{eq:d} leaves two positions for the flaps of a joint, one on each side of the sheet. If a flap is moved to the other side, its angle changes from $\fa$ to the negative angle $\fa-180^\circ$, which keeps the line of the pivot hinge, the cotangent and the tilt of Eq.~\ref{eq:tilt} (Sec.~\ref{sec:jointlaw}). Replacing $\fa$ by $180^\circ-\fa$ for a negative gain (Sec.~\ref{sec:local}) instead keeps the side and reverses the tilt. Since the flaps of the inner joints of a loop share its base, the side is chosen loop by loop, and in our tests, the flaps of a loop are moved when they intersect (Fig.~\ref{fig:flip}). Pivot hinges shorter than the length $r_{\max}$ of our runs also avoid them (Appendix~\ref{app:extended}). In the flat in-line sheet, only flaps that lean under a plate can meet, above a flap angle between $145^\circ$ and $166^\circ$ that depends on the angle of the flap they meet (Appendix~\ref{app:extended}).

\section{Mobility with Locked Flap Hinges}
\label{sec:loop}

The programming of Sec.~\ref{sec:program} locks every flap hinge of a sheet, leaves its pivot hinges free and moves the sheet at one actuated pivot hinge. To give the conditions under which a sheet with locked flap hinges can move, we note that every motion of the sheet has to be a motion of each of its loops, the face elements around one base with their flaps. We first count the freedoms and then analyse one loop, whose mobile settings underlie the base groups of the programming and are used in Sec.~\ref{sec:curvature}. Since neighbouring loops share their plates, however, mobile loops are not sufficient for a motion of the sheet with rigid plates~\citep{you2012motion}, and the sheets are therefore studied in an elastic model (Sec.~\ref{sec:model}).

\begin{figure*}[!tp]
\centering
\includegraphics[width=\textwidth]{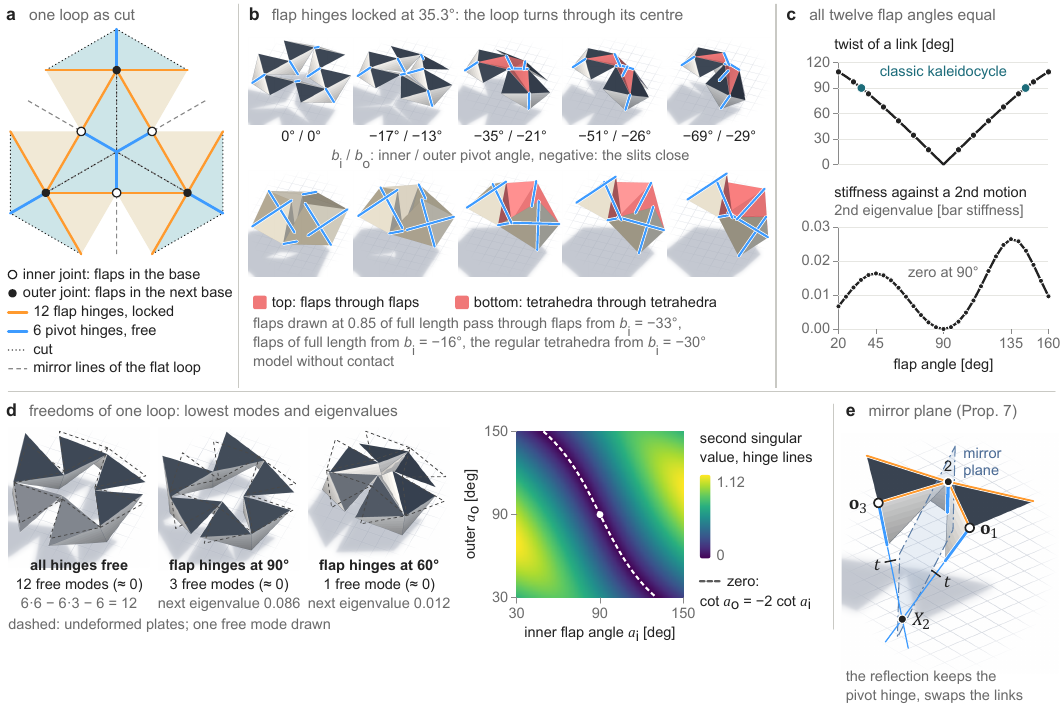}
\caption{One loop of the kagome kirigami. (a) Six face plates around a base, with flaps at three inner and three outer joints, and the mirror lines (dashed). (b) States of its single motion with all flap hinges at $35.3^\circ$, as plates and flaps (top) and as a kaleidocycle of six regular tetrahedra (bottom), red where parts pass through each other. (c) Twist (Eq.~\ref{eq:twisteq}) and second eigenvalue against a common flap angle. (d) One free mode each with free hinges and with flap hinges locked at $90^\circ$ and $60^\circ$, and the second singular value of the hinge lines over $\fa_{\mathrm{i}}$ and $\fa_{\mathrm{o}}$. With free hinges, the twelve free modes are the count of six plates on six ball joints. (e) Mirror plane at an outer joint (Prop.~\ref{prop:alternate}).}
\label{fig:loop}\label{fig:kaleido}
\end{figure*}

\subsection{Count of Freedoms}
\label{sec:count}
To estimate the mobility of a sheet with locked flap hinges, we first count its freedoms. If the flap hinges are locked, every face plate and the flaps hinged to it form one rigid body, and the two face plates of a joint can only turn about its pivot hinge. In the frame of a plate with normal $\mathbf{n}$, the pivot hinge at edge $k$ has the direction
\begin{equation}
\mathbf{d}_k=\cos \fa_k\,\mathbf{m}_k-\sin \fa_k\,\mathbf{n},
\label{eq:axis}
\end{equation}
which follows from Eq.~\ref{eq:ab}. This means that the flap angle is the inclination of the joint axis against the plate, which for $\fa_k=90^\circ$ is normal to the plate, as in the planar mechanism.

Since such a joint turns about one axis only, it removes five freedoms. For a sheet of $P$ face plates with $J$ joints, the count of Eq.~\ref{eq:count} then changes from $6P-3J$ to
\begin{equation}
M = 6P-5J .
\label{eq:mobility}
\end{equation}
In the interior of a kagome sheet, $J=3P/2$, which gives $M=-1.5\,P$, compared with $+1.5\,P$ for ball joints. A sheet with locked flap hinges is overconstrained in general and can only move if its hinge lines are in a special position. In the elastic model of Sec.~\ref{sec:model}, one loop with all hinges free has twelve free modes, here modes with an eigenvalue below $10^{-5}$ of the bar stiffness, which is the count of six plates on six ball joints. With the flap hinges locked at $90^\circ$, three remain, all in its plane, and at $60^\circ$ one, out of its plane, with next eigenvalues of $0.086$ and $0.012$ (Fig.~\ref{fig:loop}d, Appendix Fig.~\ref{fig:modes}).

\begin{figure*}[!tp]
\centering
\includegraphics[width=\textwidth]{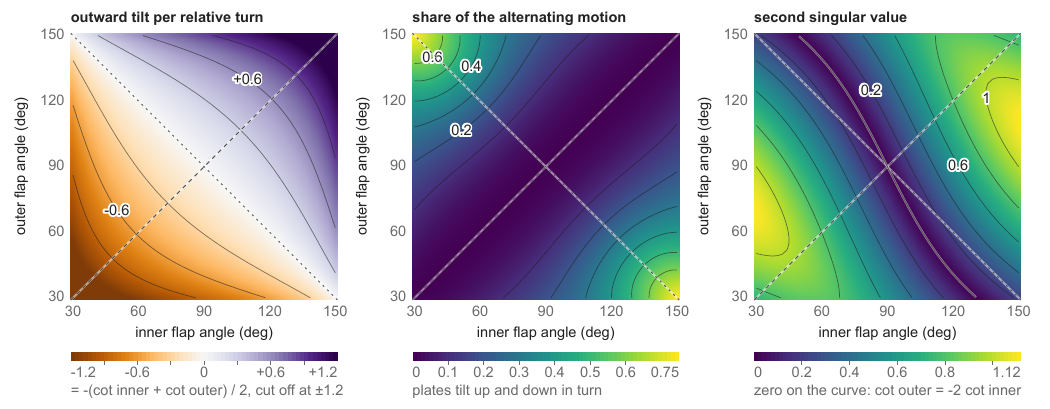}
\caption{One loop in the flat in-line state, plotted over the angle ${\fa}_{\mathrm{i}}$ of its inner joints and the angle ${\fa}_{\mathrm{o}}$ of its outer joints. Left: the tilt of the plates per turn of neighbouring plates against each other while the loop opens, counted positive when the plate normals lean away from the axis of the loop. It equals $-\tfrac{1}{2}(\cot {\fa}_{\mathrm{i}}+\cot {\fa}_{\mathrm{o}})$, the tilt of Eq.~\ref{eq:cone} with the opposite sign, and is therefore zero on the falling line ${\fa}_{\mathrm{i}}+{\fa}_{\mathrm{o}}=180^\circ$ and negative (orange to brown) where ${\fa}_{\mathrm{i}}+{\fa}_{\mathrm{o}}<180^\circ$, positive (purple) where it is larger. The colour scale is cut off at $\pm1.2$. In all three maps, thin lines are contours at the values marked on the colour bar under the map, and some of them are labelled. Middle: the share of the motion in which the plates tilt up and down in turn. Right: the second singular value of the hinge lines (moments about the centre of the loop, $\Ledge=1$), which equals the third. It is a measure of the stiffness of the hinge lines against a second motion, lies between 0 and 1.12, and is zero on the curve $\cot{\fa}_{\mathrm{o}}=-2\cot{\fa}_{\mathrm{i}}$ (solid line, Prop.~\ref{prop:alternate}), as in Fig.~\ref{fig:loop}d.}
\label{fig:loopplane}
\end{figure*}

\subsection{One Loop as a Bricard Linkage}
\label{sec:kaleido}
To find the special positions in which the hinge lines allow a motion, we consider one loop of the kagome pattern, with six face plates, six joints, twelve flap hinges and six pivot hinges, as depicted in Fig.~\ref{fig:loop}a. Its joints alternate between three \emph{inner joints}, whose flaps lie in the base of the loop, and three \emph{outer joints}, whose flaps lie in the neighbouring bases. With the flap hinges locked, every plate with its two flaps is a rigid \emph{link} that carries two hinge lines, namely the pivot hinges at its two joints, and the loop is a closed chain of six links and six hinges. With $\mathbf{T}_j(\pa_j)$ the rigid transformation from link $j$ to link $j+1$, which is a rotation by the pivot angle $\pa_j$ about the hinge line of joint $j$ followed by the fixed transformation of the link, the loop is closed when
\begin{equation}
\mathbf{T}_1(\pa_1)\,\mathbf{T}_2(\pa_2)\cdots\mathbf{T}_6(\pa_6)=\mathbf{I}.
\label{eq:closure}
\end{equation}
These are six conditions on six pivot angles, in agreement with Eq.~\ref{eq:mobility}, which gives $M-6=0$ for $P=J=6$. To first order, the rates $\dot \pa_j$ have to satisfy
\begin{equation}
\sum_{j=1}^{6}\dot \pa_j\,\mathbf{s}_j=\mathbf{0},\qquad \mathbf{s}_j=\begin{pmatrix}\mathbf{d}_j\\ \mathbf{p}_j\times\mathbf{d}_j\end{pmatrix},
\label{eq:screw}
\end{equation}
where $\mathbf{d}_j$ is the direction of hinge line $j$ and $\mathbf{p}_j$ a point on it. The number of first-order motions of a loop is therefore $6-\operatorname{rank}\,[\mathbf{s}_1\,\cdots\,\mathbf{s}_6]$, and we call the loop \emph{mobile} if such a motion continues over a finite range.

A kaleidocycle is a chain of the same kind, in which each tetrahedron is a link and its two hinges are two opposite edges. In both chains, a link is described by three quantities. The twist is the angle between its two hinge lines, the length is the distance between them, and the offset is the distance between the points at which the common normals of neighbouring links meet a hinge. In the terms of Denavit and Hartenberg~\citep{denavit1955kinematic}, a threefold-symmetric Bricard linkage has six links of the same length, twists that alternate between $\alpha$ and $360^\circ-\alpha$, and zero offsets. For any twist $\alpha$, it moves with one degree of freedom, apart from a bifurcation in its most compact state for $\alpha=60^\circ$ and $120^\circ$~\citep{chen2005threefold}.

The links of the loop have these properties when the three inner joints share one angle $\fa_{\mathrm{i}}$ and the three outer joints share one angle $\fa_{\mathrm{o}}$. By Eq.~\ref{eq:axis}, the two hinge lines of a link are fixed in the frame of its plate, and for the corner angle of $60^\circ$ of the kagome triangles their twist $\alpha$ is
\begin{equation}
\cos\alpha = \sin \fa_{\mathrm{i}}\,\sin \fa_{\mathrm{o}} - \tfrac{1}{2}\cos \fa_{\mathrm{i}}\,\cos \fa_{\mathrm{o}}
\label{eq:twist}
\end{equation}
(Prop.~\ref{prop:twist}, Fig.~\ref{fig:ptwist}). By the mirror symmetry of the flat loop, the six links have equal lengths and zero offsets, and with the hinge lines directed as in Eq.~\ref{eq:axis}, the twists are $\alpha$ and $360^\circ-\alpha$ in turn (Prop.~\ref{prop:sym}, Fig.~\ref{fig:psym}). Since these quantities are fixed in the rigid links, they hold in every state, and the loop is therefore a threefold-symmetric Bricard linkage. On the curve $\cot\fa_{\mathrm{o}}=-2\cot\fa_{\mathrm{i}}$, however, the links have zero length, apart from the point $90^\circ/90^\circ$, and near the flat state the loop is a spherical linkage with three degrees of freedom (Fig.~\ref{fig:loop}d, right; Prop.~\ref{prop:alternate}, Fig.~\ref{fig:propalternate}). For $\fa_{\mathrm{i}}=\fa_{\mathrm{o}}=\fa$, Eq.~\ref{eq:twist} reduces to
\begin{equation}
\cos\alpha=1-\tfrac{3}{2}\cos^{2}\fa ,
\label{eq:twisteq}
\end{equation}
and the twist is $90^\circ$ for $\cos^{2}\fa=2/3$, that is, for $\fa=35.3^\circ$ and its supplement. At this angle, the hinge lines of the loop are those of the classic kaleidocycle, which is a trihedral Bricard linkage~\citep{chen2005threefold,you2012motion}. Its links have the length $\Ledge/\sqrt{2}$, and the tetrahedra spanned by segments of length $\Ledge$ on its pivot hinges are regular. These tetrahedra pass through each other from an inner pivot angle of $-30^\circ$, whereas flaps of full length pass through flaps from $-16^\circ$ (Fig.~\ref{fig:loop}b). For other angles, the loop is a threefold-symmetric linkage with a different twist, for example $51.3^\circ$ at $\fa=60^\circ$. At $\fa=90^\circ$, the hinges are parallel, and the loop is the planar linkage of the auxetic mechanism (Fig.~\ref{fig:loop}c).

By the threefold symmetry, the inner joints share one pivot angle $\pa_{\mathrm{i}}$ and the outer joints one angle $\pa_{\mathrm{o}}$, both measured from the flat in-line loop and negative where the slit closes (right-handed about $-\mathbf{d}$ at inner and $+\mathbf{d}$ at outer joints, Eq.~\ref{eq:axis}). With the coefficient $Q=\sin\fa_{\mathrm{i}}\sin\fa_{\mathrm{o}}-2\cos\fa_{\mathrm{i}}\cos\fa_{\mathrm{o}}$, the closure equation of \citet{chen2005threefold}, written in these pivot angles and the flap angles, becomes (Appendix~\ref{app:loopspace})
\begin{equation}
\begin{aligned}
&\cos\tfrac{\pa_{\mathrm{i}}}{2}\cos\tfrac{\pa_{\mathrm{o}}}{2}+Q\sin\tfrac{\pa_{\mathrm{i}}}{2}\sin\tfrac{\pa_{\mathrm{o}}}{2}\\
&\quad+\sqrt{3}\Bigl(\sin\fa_{\mathrm{o}}\cos\tfrac{\pa_{\mathrm{i}}}{2}\sin\tfrac{\pa_{\mathrm{o}}}{2}-\sin\fa_{\mathrm{i}}\sin\tfrac{\pa_{\mathrm{i}}}{2}\cos\tfrac{\pa_{\mathrm{o}}}{2}\Bigr)=1,
\end{aligned}
\label{eq:loopclosure}
\end{equation}
and to first order it gives $\pa_{\mathrm{i}}\sin\fa_{\mathrm{i}}=\pa_{\mathrm{o}}\sin\fa_{\mathrm{o}}$. By Eq.~\ref{eq:jointexact} of Sec.~\ref{sec:jointlaw}, neighbouring plates then turn against each other by the same angle in the plane at the inner and at the outer joints.

A kaleidocycle turns through its centre with a single motion~\citep{schattschneider1977kaleidocycles}. Its stability~\citep{safsten2016kaleidocycles} and everting rings with a twist~\citep{schonke2019everting} have been studied, and \citet{kaji2019linkage} modelled rings of identical hinged bodies as discrete closed curves of constant torsion up to sign. For kaleidocycles of six congruent isosceles tetrahedra, \citet{kociemba2026kaleidocycles} derived a compact form of the closure equation and criteria under which the ring turns without being blocked. \citet{you2012motion} list the classes of Bricard linkages, among them the plane-symmetric one, which contains the threefold-symmetric case, and show that a kaleidocycle of six tetrahedra is a trihedral Bricard linkage. The solutions and bifurcations of the plane-symmetric linkage~\citep{feng2017kinematic} and the mobility of a network of threefold-symmetric ones~\citep{song2020mobility} are known. \citet{liu2025morphing} tessellated plane-symmetric and line-symmetric Bricard loops of panels into morphing surfaces, and \citet{li2023assembly} connected threefold-symmetric Bricard-like mechanisms into a deployable arch.

\subsection{Mobile Settings of a Loop}
\label{sec:settings}
To find settings of the twelve flap angles for which a loop is mobile, we enumerated the groupings of the angles into sets that share one value and tested each grouping with random draws of the values between $30^\circ$ and $150^\circ$. For each draw, the loop was closed (Eq.~\ref{eq:closure}), turned along its softest first-order motion (Eq.~\ref{eq:screw}) by $10^\circ$ and closed again, and a grouping counts as mobile if more than $80\,\%$ of its draws that close pass this test (Appendix~\ref{app:loopspace}).

If both flap hinges of every joint share one angle, the loop has six values $\fa_1,\dots,\fa_6$, one per joint, with odd indices for the inner joints. In this case, the flat loop is closed for any six values, and it has one first-order motion, or two or three when joints are at $90^\circ$ or the angles satisfy special relations, such as the curve of Sec.~\ref{sec:kaleido}.
The test was passed by 9793 of the 9800 draws of the groupings in which
\begin{equation}
\begin{aligned}
&\fa_1=\fa_3=\fa_5, \quad\text{or}\quad \fa_2=\fa_4=\fa_6, \quad\text{or}\\
&\fa_{k+1}=\fa_{k-1},\ \fa_{k+2}=\fa_{k-2}\ \ \text{for one joint } k,
\end{aligned}
\label{eq:rule}
\end{equation}
with indices counted around the loop, and by 5 of the $30\,800$ draws of the other 154 groupings.
The loop is thus mobile in 49 of the 203 groupings of the six joints (Table~\ref{tab:families}). In the third, mirrored case of Eq.~\ref{eq:rule}, the closed loop was mirror symmetric in our computations (Appendix~\ref{app:loopspace}), which makes it a plane-symmetric Bricard linkage~\citep{you2012motion,feng2017kinematic}.
If only the inner joints share one angle, the two links at each outer joint are mirror images in a plane through its pivot hinge, whatever the angle of this joint (Fig.~\ref{fig:loop}e). The three inner hinge lines therefore meet in one point or lie in one plane (Fig.~\ref{fig:propalternate}b), and near the flat state the loop has one degree of freedom, unless two or three outer angles satisfy $\cot\fa_k=-2\cot\fa_{\mathrm{i}}$ (Prop.~\ref{prop:alternate}, in whose proof two steps are verified numerically), and likewise with the roles exchanged.

If every flap hinge has its own angle, the loop is in general rigid, and with up to three values its mobile settings form five families (Table~\ref{tab:familieshinges}, Appendix~\ref{app:loopspace}).
The loops with alternate joints alike, whose full cycle we followed numerically, are not contained in the classes of 6R linkages, the closed chains of six hinges, that we checked (Appendix~\ref{app:loopspace}).

\begin{table}[!tp]
\centering\small
\begin{tabular}{@{}lcc@{}}
\toprule
Setting of the flap angles & Values & Groupings \\
\midrule
Inner three alike & 4 & 15 \\
Outer three alike & 4 & 15 \\
Mirrored through two opposite joints & 4 & 41 \\
Any of these three & & 49 of 203 \\
\bottomrule
\end{tabular}
\caption{One loop with locked flap hinges and one angle per joint: the settings in which it is mobile, with their free values and their groupings of the joints, counted as in Table~\ref{tab:familieshinges}. A grouping can fulfil several settings, so that the rows overlap.}
\label{tab:families}
\end{table}

\section{Curvature from Flap Angles}
\label{sec:curvature}
The procedures of Sec.~\ref{sec:program} take the flap angles from the curvature of the target through Eqs.~\ref{eq:kappa} and~\ref{eq:kdir}. To derive these relations, we relate the locked flap angles to the shape of the sheet, first for one joint and one loop, and then for the two layouts of the tessellated flap groups of Sec.~\ref{sec:groups}, groups by base and groups by direction. The layout by base uses the mobile settings of the loop from Sec.~\ref{sec:loop}, and the local-curvature rule of Sec.~\ref{sec:local} applies the relation of the groups by direction point by point.

\subsection{One Joint and One Loop}
\label{sec:jointlaw}
To relate a locked flap angle to the shape, we first consider, to first order, a joint of a flat sheet whose two flap hinges are locked at the same angle $\fa$. In the following, $\theta$ denotes the turn of its two plates against each other about the normal, measured from the in-line state (Sec.~\ref{sec:jointgeom}) as the turn of the face edge in the plane of the first plate. For $\fa=90^\circ$, this turn equals the pivot angle, $\theta=\pa=\theta_{\mathrm{s}}-\theta^{*}$ (Eq.~\ref{eq:flat}), and for other flap angles it follows from the pivot angle by Eq.~\ref{eq:jointexact}. By Eq.~\ref{eq:axis}, the axis of this joint is parallel to $\mathbf{n}-\cot \fa\,\mathbf{m}$, as depicted in Fig.~\ref{fig:groups}a. Since the relative rotation of the two plates has to be parallel to this axis, the turn $\theta$ comes with a tilt of the two plates against each other about $\mathbf{m}$, of the magnitude
\begin{equation}
\tau=\theta\,\cot \fa .
\label{eq:tilt}
\end{equation}
This means that the cotangent of the flap angle is the tilt which a joint adds per unit of turn. A joint at $90^\circ$ adds none, and joints at $\fa$ and $180^\circ-\fa$ add opposite tilts. Beyond first order, the rotation by the pivot angle $\pa$ about the axis of the joint gives the turn $\theta$ and the angle $\psi$ between the two plate normals exactly,
\begin{equation}
\tan\theta=\sin\fa\,\tan\pa,\qquad \sin\tfrac{\psi}{2}=\lvert\cos\fa\rvert\,\sin\tfrac{\lvert\pa\rvert}{2}.
\label{eq:jointexact}
\end{equation}
To first order, these relations reduce to $\theta=\pa\sin\fa$ and to $\psi=\lvert\theta\cot\fa\rvert$, the size of the tilt of Eq.~\ref{eq:tilt}.

The shape of a loop follows from the tilts of its six joints. For a loop with the angle $\fa_{\mathrm{i}}$ on its inner joints and $\fa_{\mathrm{o}}$ on its outer joints, every plate tilts against the plane of the loop, about the tangent of the loop at the centroid of the plate, by
\begin{equation}
\tau_{\mathrm{loop}}=\tfrac{1}{2}\left(\cot \fa_{\mathrm{i}}+\cot \fa_{\mathrm{o}}\right)\theta ,
\label{eq:cone}
\end{equation}
so that the loop closes into a cone (Fig.~\ref{fig:loopplane}, left, Appendix~\ref{app:loopspace}). For $\fa_{\mathrm{i}}+\fa_{\mathrm{o}}=180^\circ$, the two cotangents cancel, and the loop opens without a cone.

\subsection{Groups by Base}
\label{sec:basegroups}
To bend a whole sheet into a cap, we group its flap hinges such that every loop of the sheet is mobile. When angles are assigned to the loops of a sheet, every joint belongs to two loops. It is an inner joint of the loop in whose base its flaps lie, and an outer joint of the neighbouring loop. We colour the bases, the voids of the sheet, with colours in a cyclic order such that, at every joint, the base without its flaps has the colour that follows the colour of the base with its flaps. A base group (Sec.~\ref{sec:groups}) is then the set of flap hinges whose flaps lie in bases of one colour. With this layout, every loop has one angle on its inner joints and one on its outer joints, and is therefore mobile (Eq.~\ref{eq:rule}). The kagome pattern needs three colours and has three base groups, with the angles $\fa_0$, $\fa_1$ and $\fa_2$ (Fig.~\ref{fig:groups}b).

For this layout, the first-order motion of the periodic flat sheet can be solved exactly among the motions that combine a periodic part, a uniform strain and a uniform curvature (Prop.~\ref{prop:cot}), with one step of the proof, a rank, computed numerically. In this motion, the plates turn in the plane as in the auxetic mechanism and, at the same time, the sheet bends into a spherical cap with the curvature
\begin{equation}
\kappa=\frac{\cot \fa_0+\cot \fa_1+\cot \fa_2}{3\,\Ledge}\;\theta ,
\label{eq:kappa}
\end{equation}
where $\theta$ is the angle by which neighbouring plates turn against each other. Since the angle of every base group is the inner angle of the loops of one colour and the outer angle of the loops of another, $\kappa\Ledge$ is the mean of the cone tilt of Eq.~\ref{eq:cone} over the three colours. The sheet therefore stays flat to first order exactly when
\begin{equation}
\cot \fa_0+\cot \fa_1+\cot \fa_2=0 .
\label{eq:cot}
\end{equation}
A base group at $90^\circ$ does not enter this rule, and two supplementary angles cancel, as in $50^\circ/130^\circ/90^\circ$, the setting of the sheet that contracts in Fig.~\ref{fig:hero} (bottom). The rule is not the same as a mean angle of $90^\circ$, since $50^\circ/150^\circ/70^\circ$ averages $90^\circ$ and violates it, whereas $50^\circ/150^\circ/48.2^\circ$ fulfils it.

It has to be noted that Eq.~\ref{eq:kappa} describes a motion in which all plates turn by the same angle and the sheet contracts by one factor everywhere, whereas a cap needs a scale factor that changes from the middle to the rim~\citep{konakovic2016beyond}. The cap is therefore reached only with a strain of second order in $\theta$, and in our computations rigid plates had no exact motion (Appendix~\ref{app:props}).

\begin{figure}[!tp]
\centering
\includegraphics[width=\columnwidth]{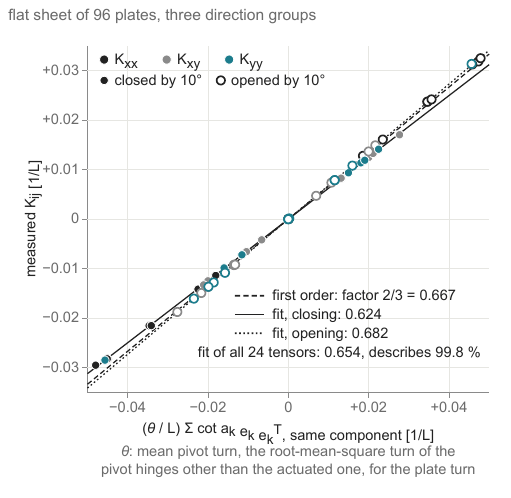}
\caption{Curvature of flat sheets of 96 plates with three direction groups, for twelve settings, each closed (dots) and opened (rings) by $10^\circ$. Each point is one component of the curvature tensor, in units of $1/\Ledge$, against the same component of $\theta\sum_k\cot\fa_k\,\mathbf{e}_k\mathbf{e}_k^{\mathsf{T}}$, with the mean pivot turn in place of $\theta$. Lines: the factor $2/3$ of Eq.~\ref{eq:kdir} (dashed) and the factors fitted to the closing runs (solid) and to the opening runs (dotted).}
\label{fig:kfit}
\end{figure}

\begin{table*}[!tp]
\centering\small
\setlength{\tabcolsep}{5pt}
\begin{tabular}{@{}llllccc@{}}
\toprule
Grouping & Flap angles & Shape & Curvature or height & $\eps$, 96 plates & $\eps$, 216 plates & Zero modes \\
\midrule
By base & $50^\circ/130^\circ/90^\circ$ & contracts & 0 & $9\times10^{-5}$ & -- & 1 \\
By base & $70^\circ/110^\circ/75^\circ$ & cap & $0.08/\Ledge$ & $6.2\times10^{-4}$$^{*}$ & -- & 1 \\
By direction & $75^\circ/90^\circ/90^\circ$ & cylinder & $0.17/\Ledge$ and 0 & $8\times10^{-5}$ & $2\times10^{-4}$ & 3 \\
By direction & $82^\circ/98^\circ/90^\circ$ & saddle & $\pm0.08/\Ledge$ & $2\times10^{-4}$ & $5\times10^{-4}$ & 1 \\
By direction, two regions & $75^\circ$ and $105^\circ/90^\circ/90^\circ$ & wave & $0.5\,\Ledge$ high & $1\times10^{-4}$ & $1.9\times10^{-4}$ & 4 \\
By direction, a band & $70^\circ$ in the band$/90^\circ/90^\circ$ & ridge & $1.0\,\Ledge$ high & $1.5\times10^{-4}$ & $2.1\times10^{-4}$$^{\dagger}$ & 3 \\
By direction, three regions & $75^\circ$, $105^\circ$, $75^\circ/90^\circ/90^\circ$ & two waves & $0.2\,\Ledge$ high & $1.2\times10^{-4}$ & $1.9\times10^{-4}$ & 3 \\
\bottomrule
\end{tabular}
\caption{Flat kagome sheets with three flap angles, with one pivot hinge closed by $40^\circ$. Curvature and height: on the sheet of 96 plates. $\eps$: largest plate strain during the run, in command steps of $10^\circ$. Zero modes: first-order motions with rigid plates (Sec.~\ref{sec:model}) at the flat state, alike on 96 and 216 plates. A dash marks a case that was not run with a closing of $40^\circ$. At $30^\circ$, the sheet with $50^\circ/130^\circ/90^\circ$ on 216 plates reaches $1.7\times10^{-4}$ (Sec.~\ref{sec:discussion}). $^{*}$With the flaps of the $70^\circ$ and $75^\circ$ groups on the other side (Fig.~\ref{fig:direction}a), free of intersections. With all flaps on one side, the strain is $5.5\times10^{-4}$, and flaps intersect from a closing of $35^\circ$. $^{\dagger}$In steps of $2.5^\circ$. In steps of $10^\circ$, the solver did not reach equilibrium for this sheet within its 30 iterations (Sec.~\ref{sec:resgroups}).}
\label{tab:groups}
\end{table*}

\subsection{Groups by Direction}
\label{sec:direction}
A base group contains joints of all three directions of the pattern and bends the sheet equally in all directions. To bend it differently in different directions, the flap hinges are grouped by the direction of their face edges. The kagome pattern has three such directions, with unit vectors $\mathbf{e}_1$, $\mathbf{e}_2$ and $\mathbf{e}_3$ at $60^\circ$ to each other, which gives three direction groups with the angles $\fa_1$, $\fa_2$ and $\fa_3$ (Fig.~\ref{fig:groups}c). In this subsection, the index of a flap angle denotes its direction group. For this grouping, the first-order motion of the periodic flat sheet can again be solved exactly among motions of the same form (Prop.~\ref{prop:dir}). Apart from rigid motions, there is exactly one such motion, in which neighbouring plates turn against each other by $\theta$ and the sheet takes the curvature tensor
\begin{equation}
\mathbf{K}=\frac{2\,\theta}{3\,\Ledge}\sum_{k=1}^{3}\cot \fa_k\;\mathbf{e}_k\mathbf{e}_k^{\mathsf{T}} .
\label{eq:kdir}
\end{equation}
As in Eq.~\ref{eq:tilt} for a single joint, the cotangent of a direction group sets the bending of the sheet along its direction.

In the elastic model of Sec.~\ref{sec:model}, Eq.~\ref{eq:kdir} describes $99.8\,\%$ of the curvature tensors of flat sheets of 96 plates with twelve settings, closed and opened by $10^\circ$ at one pivot hinge, with a fitted factor of $0.654$ in place of $2/3$ (Fig.~\ref{fig:kfit}, Appendix~\ref{app:extended}).

Since $\sum_k\mathbf{e}_k\mathbf{e}_k^{\mathsf{T}}=\tfrac{3}{2}\mathbf{I}$ for the three directions, three equal angles give a cap with $\kappa=\theta\cot \fa/\Ledge$, in agreement with Eq.~\ref{eq:kappa}. The mean curvature of the sheet is
\begin{equation}
H=\tfrac{1}{2}\operatorname{tr}\mathbf{K}=\frac{\cot \fa_1+\cot \fa_2+\cot \fa_3}{3\,\Ledge}\;\theta ,
\label{eq:mean}
\end{equation}
which has the form of Eq.~\ref{eq:kappa}, and the grouping by direction distributes this mean curvature over the directions. If one direction is set away from $90^\circ$ and the other two are kept at $90^\circ$, the sheet bends into a cylinder along this direction. If two directions are set to $90^\circ-\delta$ and $90^\circ+\delta$, the trace vanishes, and the sheet takes a saddle with the principal curvatures $\pm\,\theta\tan\delta/(\sqrt{3}\,\Ledge)$.

On a single loop, this grouping gives opposite joints the same angle. With two of the three angles equal, as in the cylinder, such a loop is mirrored through two opposite joints and is mobile by Eq.~\ref{eq:rule}. With three different angles, as in the saddle, it has a first-order motion only, although it is a soft setting, $4^\circ$ from a mirrored one (Appendix~\ref{app:loopspace}).

\begin{figure*}[!tp]
\centering
\includegraphics[width=\textwidth]{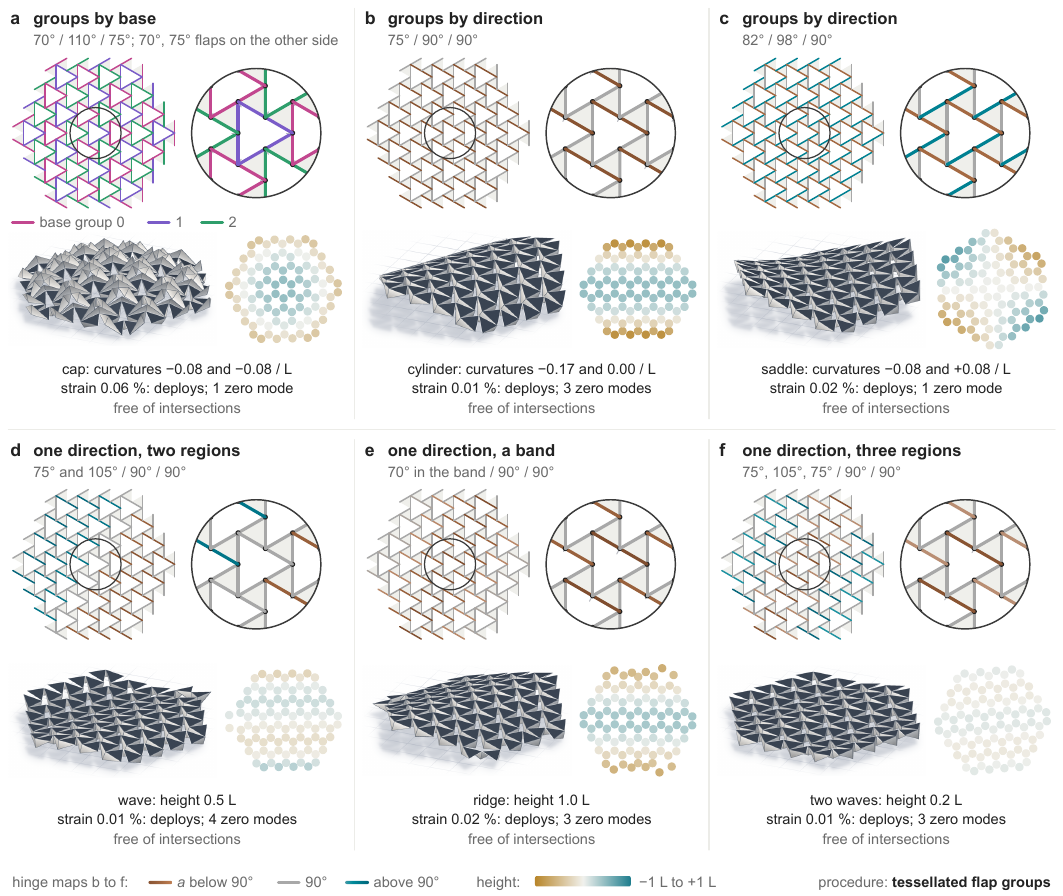}
\caption{Flat kagome sheets of 96 plates whose flap hinges share three angles, after one pivot hinge has closed by $40^\circ$. Each panel shows the hinge map (every face edge is one flap hinge) with a zoom, the closed sheet and the heights of its plate centres. (a) Grouped by the base of the flaps: a cap. (b, c) Grouped by the direction of the face edges, with one angle per direction: a cylinder and a saddle. (d to f) The angle of one direction changes from region to region along this direction: a wave, a ridge and two waves.}
\label{fig:direction}
\end{figure*}

\section{Results}
\label{sec:results}
Since the relations of Sec.~\ref{sec:curvature} hold to first order and the count of Sec.~\ref{sec:count} gives no stiffness, the procedures of Sec.~\ref{sec:program} are tested here in an elastic model. In this model, one actuated pivot hinge (Figs.~\ref{fig:hero} and~\ref{fig:program}) moves flat sheets into a cap, a cylinder, a saddle and a ridge with groups and into a bell with the local-curvature rule. Each of these shapes is reached in at least one run that is free of intersections and stays below a plate strain of $0.1\,\%$ (Tables~\ref{tab:groups} and~\ref{tab:compare}). Fitted sheets open from their target to a nearly flat state and return to it (Sec.~\ref{sec:drive}).

\subsection{Elastic Model and Classes}
\begin{figure}[!t]
\centering
\includegraphics[width=\columnwidth]{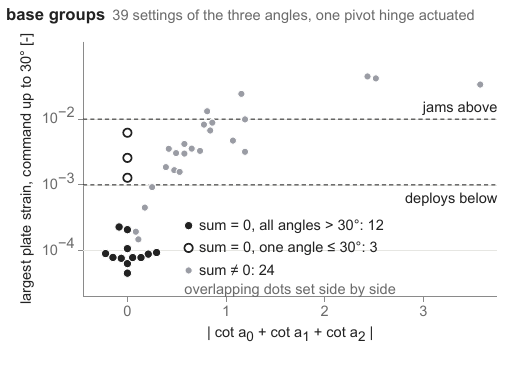}
\caption{Kagome sheets with three base groups, for 39 settings. Largest plate strain when one pivot hinge is actuated up to $30^\circ$ in either direction, against the magnitude of the sum of the cotangents of the three flap angles. Black dots: sum zero, all angles above $30^\circ$. Rings: sum zero, one angle of $30^\circ$ or less. Grey dots: sum not zero. Dashed: the limits of Eq.~\ref{eq:classes}.}
\label{fig:loops}
\end{figure}

\label{sec:model}
We simulate sheets with locked flap hinges and one actuated pivot hinge in an elastic bar-and-hinge model~\citep{filipov2017barhinge}, and we sort the runs into three classes by the strain of their plates. In this model, every face plate and every flap is a triangle of bars, and each fold is a rotational spring, with the energy
\begin{equation}
E(\mathbf{x})=\frac{1}{2}\sum_{e}k_{\mathrm{s}}\,\eps_e^{2}+\frac{1}{2}\sum_{h}k_h\left(\rho_h-\hat\rho_h\right)^{2},
\label{eq:energy}
\end{equation}
where $\mathbf{x}$ collects the positions of the nodes. The strain of bar $e$ is $\eps_e=(\ell_e-\ell_e^{0})/\ell_e^{0}$, with the current length $\ell_e$ and the length $\ell_e^{0}$ in the state in which the sheet is built, in-line or fitted. Further, $\rho_h$ and $\hat\rho_h$ are the current and the set angle of fold $h$, which is its angle in this state, plus the command for the actuated hinge. In units of the plate edge, $\Ledge=1$, the bars have $k_{\mathrm{s}}=1$, a locked or actuated fold has $k_h=1$, and a free fold has $k_h=10^{-6}$ in the actuated runs and $10^{-7}$ for the soft modes of Sec.~\ref{sec:drive} (Appendix~\ref{app:params}). With this stiffness, the locked flap hinges stay within $0.203^\circ$ of their angles in the runs that deploy or are strained (Secs.~\ref{sec:reslocal} and~\ref{sec:drive}).
We call a first-order motion of the sheet with rigid plates and flaps, locked flap hinges and free pivot hinges a \emph{zero mode}. We count them as the eigenvalues of $\mathbf{G}^{\mathsf{T}}\mathbf{G}$ below $10^{-9}$, minus six, with $\mathbf{G}$ the first derivatives of the bar strains and the locked hinge angles (Appendix~\ref{app:params}). On a finite sheet, the count includes motions of plates at its boundary.

To test a sheet over a finite range, we actuate the pivot hinge nearest the centre of the sheet towards a commanded angle, the \emph{command}. A negative command closes the slit of the actuated hinge, which we call closing, and a positive one opens it (Eq.~\ref{eq:scale}). During such a run, we record the turn of the other pivot hinges and the \emph{plate strain} $\eps=\max_e\lvert\eps_e\rvert$, the largest relative change in length of an edge of a plate or a flap. By these two quantities, we classify the response over the first $30^\circ$ or $40^\circ$ of a run (Appendix~\ref{app:params}). With $\eps$ the largest plate strain of the run, the sheet
\begin{equation}
\begin{cases}
\text{deploys} & \text{if } \eps<10^{-3},\\
\text{is strained} & \text{if } 10^{-3}\le\eps<10^{-2},\\
\text{jams} & \text{if } \eps\ge 10^{-2},
\end{cases}
\label{eq:classes}
\end{equation}
provided that all pivot hinges turn with the actuated one. These limits are our own choice for comparing the runs of this paper, and the classes depend on the stiffness of the free folds, but not on that of the locked folds (Appendix~\ref{app:params}). A sheet is \emph{underconstrained} when the actuated hinge moves at a plate strain below $10^{-3}$ while the other pivot hinges turn by less than a quarter of the command (root mean square), and the term mobile is kept for loops (Sec.~\ref{sec:kaleido}).
We solve the model quasi-statically and minimize $E$ at every step of the command, with pivot hinges of length $r_{\max}$ (Appendix~\ref{app:params}).

For the first two procedures, flat kagome sheets of 96 and 216 plates are built in the in-line state, and for the third, sheets of about 205 and of 358 to 402 plates are fitted to target surfaces. Of the three patterns with rods and star bases (Fig.~\ref{fig:family}), also run with base groups and fitted plates, only the pattern of squares and rods deploys, with two base groups at $50^\circ/130^\circ$ and a plate strain of $1.5\times10^{-4}$, whereas with fitted plates it is strained (Fig.~\ref{fig:procedures}b, Appendix~\ref{app:extended}). In the comparisons with Eqs.~\ref{eq:kappa} and~\ref{eq:kdir}, the turn $\theta$ of the plates is replaced by the root-mean-square turn of the other pivot hinges, which we call the \emph{mean pivot turn}, or by the command where this is stated. To first order, a pivot hinge that turns by $\pa$ turns its plates against each other by $\theta=\pa\sin\fa$ (Eq.~\ref{eq:jointexact}).

The sheets with groups move along a zero mode (Sec.~\ref{sec:resgroups}), whereas the sheets of the local-curvature rule, apart from the saddle, and all fitted sheets, among them the saddle of Fig.~\ref{fig:hero}, have no zero mode that spreads over the whole sheet. One actuated hinge moves them along a path on which their plates and locked flap hinges take up energy from the start of the run, denoted as an \emph{elastic path} (Secs.~\ref{sec:reslocal} and~\ref{sec:drive}).

\subsection{Tessellated Flap Groups}
\begin{figure*}[!tp]
\centering
\includegraphics[width=\textwidth]{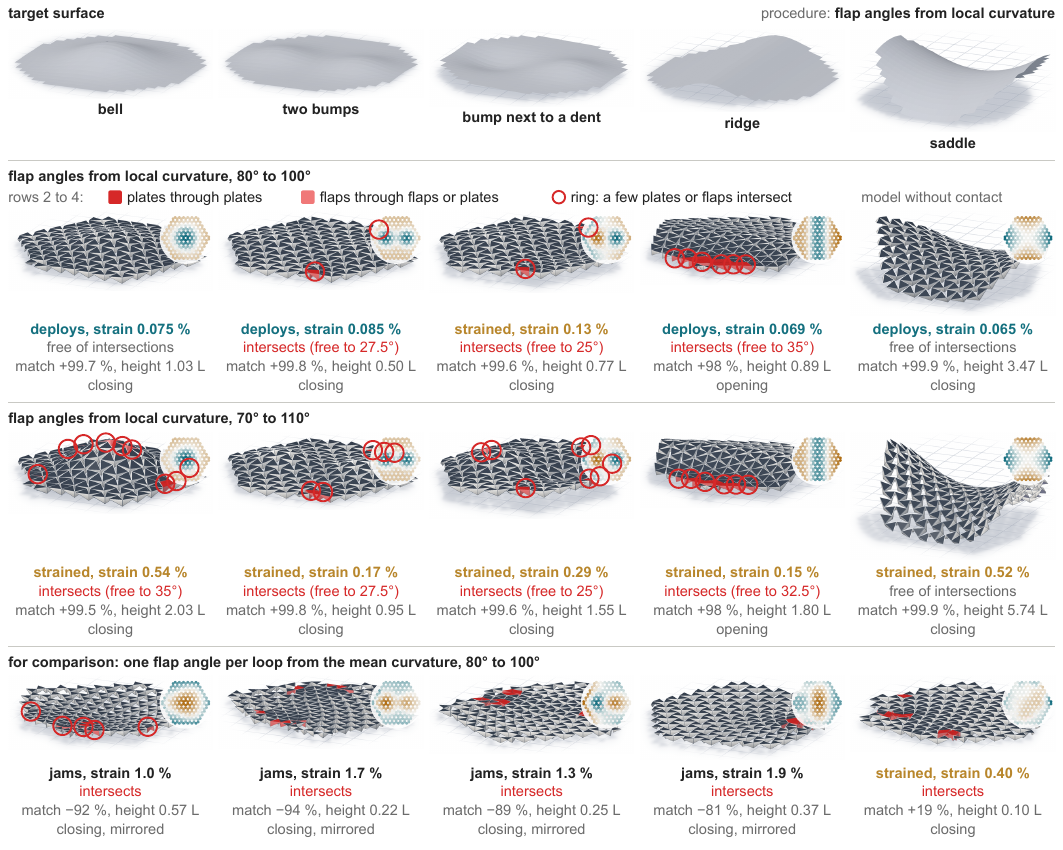}
\caption{Flat kagome sheets of 216 plates programmed point by point for five targets (top), after one pivot hinge was actuated by $40^\circ$. The second and third rows: the local-curvature rule of Eq.~\ref{eq:local} with two ranges of flap angles. The fourth row: one flap angle per loop from the mean curvature. Sheets are at true scale with the flaps below, and the insets show the heights of the plate centres in the flat sheet. Under each sheet: the class and plate strain (Eq.~\ref{eq:classes}), intersections of plates or flaps, with the command up to which the run is free (steps of $2.5^\circ$, flaps of full length), the signed match (Sec.~\ref{sec:reslocal}, rounded down, with one decimal above $99\,\%$) and height, and the direction of the run, marked mirrored for a negative match. The match, a correlation of the plate heights with the target, compares the shape alone, and the height gives its size. Red rings mark places where a few plates or flaps pass through each other.}
\label{fig:localrule}
\end{figure*}

\begin{figure*}[!tp]
\centering
\includegraphics[width=\textwidth]{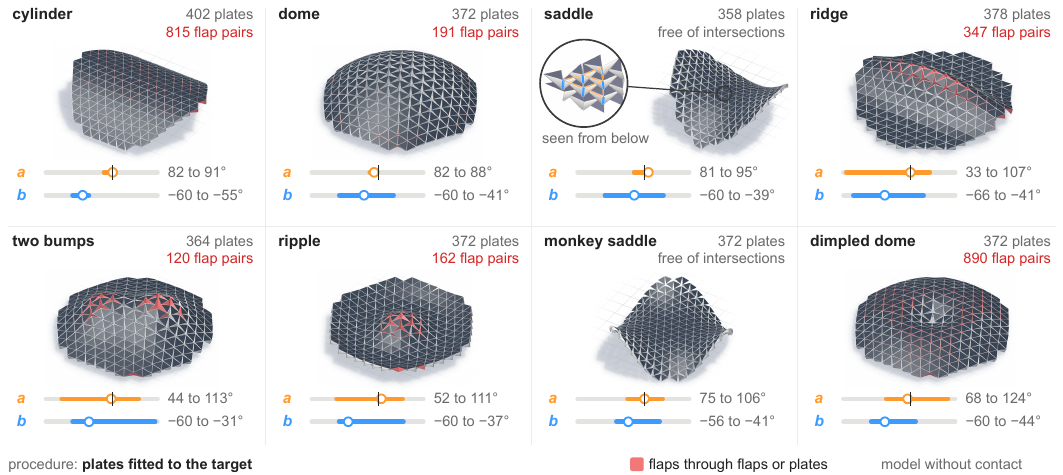}
\caption{Eight target shapes, each fitted by a kagome sheet of rigid face plates (dark) with flaps (white) below them. Under each shape, the ranges of the flap angles $\fa$ (orange, axis $30^\circ$ to $130^\circ$) and pivot angles $\pa$ (blue, axis $-70^\circ$ to $-30^\circ$) over all joints, with the median as a small circle. As drawn, flaps pass through flaps or plates at the most closed joints of six of the eight states (red, with the number of pairs), most of all on the cylinder, whose slits are nearly closed. The large circle shows one loop of the saddle from below.}
\label{fig:fit}
\end{figure*}

\label{sec:resgroups}
With the first procedure, the flat sheet contracts or takes a cap, a cylinder, a saddle, a wave or a ridge, as depicted in Fig.~\ref{fig:direction} and listed in Table~\ref{tab:groups}. Every flat sheet with three base groups that we tested (Fig.~\ref{fig:direction}a), of 96 to 384 plates and with settings between $10^\circ$ and $170^\circ$ other than $90^\circ/90^\circ/90^\circ$, has exactly one zero mode, which spreads over the whole sheet. With all angles at $90^\circ$, it has 21, the in-plane motions of the auxetic mechanism (Appendix~\ref{app:extended}).
On 96 plates, where we fitted the shape of this zero mode for two settings, it is the cap of Prop.~\ref{prop:cot}, up to the difference between the turns of the pivot hinges and of the plates.
When Eq.~\ref{eq:cot} holds, this zero mode keeps the sheet flat to first order, and the elastic sheet follows it at a small strain (Fig.~\ref{fig:loops}).
For twelve settings on this rule with all angles above $30^\circ$, the sheet deploys, with a plate strain between $5\times10^{-5}$ and $2\times10^{-4}$ at a command of $30^\circ$. The settings that violate Eq.~\ref{eq:cot} are more strained the further the sum is from zero, up to $4.4\times10^{-2}$ for three equal angles of $130^\circ$. A sum of about 0.4 or more, an angle of $30^\circ$ or less, or one angle on every hinge leaves the sheet strained or jammed (Appendix~\ref{app:extended}).
The sheet with $50^\circ/130^\circ/90^\circ$, which fulfils this rule, stays close to a plane while it narrows (Fig.~\ref{fig:hero}, bottom). Up to a closing of $56^\circ$, its plate centres lie within $0.19\,\Ledge$ of a plane (root mean square $0.11\,\Ledge$). With the flaps of the $50^\circ$ base group on the other side, it narrows free of intersections from a width of $13.0\,\Ledge$ to $8.8\,\Ledge$ at a closing of $56^\circ$. Beyond $56^\circ$, plates pass through plates in the model without contact (Sec.~\ref{sec:other}).

If the sum of the cotangents differs from zero, the sheet closes into a cap, as predicted by Eq.~\ref{eq:kappa}, and beyond small angles it bends more than this first-order value when it closes and less when it opens (Appendix~\ref{app:extended}).

With three direction groups, $75^\circ/90^\circ/90^\circ$ gives a cylinder and $82^\circ/98^\circ/90^\circ$ a saddle with equal and opposite curvatures, and both sheets deploy on 96 and on 216 plates (Fig.~\ref{fig:direction}b and c, Table~\ref{tab:groups}).
With one angle per direction, the zero mode in which all joints turn by the same angle $\theta$ has the curvature of Eq.~\ref{eq:kdir} (Prop.~\ref{prop:dir}). The cylinder, with two directions at $90^\circ$, has two further zero modes that are not periodic, a curvature that changes linearly across it and an in-plane motion near its boundary (Appendix~\ref{app:props}).
With the command of $40^\circ$ in place of $\theta$, Eqs.~\ref{eq:kappa} and~\ref{eq:kdir} lie $22\,\%$ to $29\,\%$ below the curvatures of Table~\ref{tab:groups}, that is, the sheets bend more than to first order. Larger deviations from $90^\circ$ give more curved shapes at a higher strain, up to limits given in Appendix~\ref{app:extended}.
If the angle of one direction changes from region to region along this direction, the sheet takes a wave or a ridge (Fig.~\ref{fig:direction}d to f). With such regions, the sheets have three or four zero modes, one of them sheet-wide, and the further ones are not set by the actuated hinge.
Regions split across the direction, in contrast, are strained or jam, and the twelve further layouts of groups of Fig.~\ref{fig:layouts} jam at plate strains of $10^{-2}$ to $5\times10^{-2}$ (Appendix~\ref{app:extended}).
Base groups whose angles vary smoothly over the sheet can also be fitted to a target through runs of the elastic model. They remove $97\,\%$ of the height difference between the flat sheet and a cap and $80\,\%$ to $83\,\%$ of that to a bell, and at most $24\,\%$ for four others, and flaps intersect in all six (Appendix~\ref{app:extended}).

With the settings of Table~\ref{tab:groups}, the elastic sheet follows the sheet-wide zero mode below a plate strain of $10^{-3}$. Repeated with command steps of $5^\circ$ and $2.5^\circ$, every run of the table except the ridge on 216 plates gives the same largest plate strain and the same final state.

\subsection{Flap Angles from Local Curvature}
\label{sec:reslocal}
\begin{table}[!tp]
\centering\footnotesize
\setlength{\tabcolsep}{2.5pt}
\begin{tabular}{@{}lcccccccc@{}}
\toprule
 & & \multicolumn{4}{c}{$80^\circ$ to $100^\circ$} & \multicolumn{3}{c}{$70^\circ$ to $110^\circ$} \\
\cmidrule(lr){3-6}\cmidrule(l){7-9}
Target & Run & $\eps$ [\%] & Match & Height & Free to & $\eps$ [\%] & Height & Free to \\
\midrule
Bell & closes & 0.075 & $+99.7\,\%$ & $1.03\,\Ledge$ & $40^\circ$ & 0.54 & $2.03\,\Ledge$ & $35^\circ$ \\
Two bumps & closes & 0.085 & $+99.8\,\%$ & $0.50\,\Ledge$ & $27.5^\circ$ & 0.17 & $0.95\,\Ledge$ & $27.5^\circ$ \\
Bump and dent & closes & 0.13 & $+99.6\,\%$ & $0.77\,\Ledge$ & $25^\circ$ & 0.29 & $1.55\,\Ledge$ & $25^\circ$ \\
Ridge & opens & 0.069 & $+98\,\%$ & $0.89\,\Ledge$ & $35^\circ$ & 0.15 & $1.80\,\Ledge$ & $32.5^\circ$ \\
Saddle & closes & 0.065 & $+99.9\,\%$ & $3.47\,\Ledge$ & $40^\circ$ & 0.52 & $5.74\,\Ledge$ & $40^\circ$ \\
\bottomrule
\end{tabular}
\caption{The local-curvature rule on flat kagome sheets of 216 plates, for two ranges of the flap angles, after one pivot hinge was actuated by $40^\circ$ (values of Fig.~\ref{fig:localrule}). $\eps$: largest plate strain of the run, where a sheet deploys below $0.1\,\%$ (Eq.~\ref{eq:classes}). Match: correlation of the plate heights with the target. Free to: command up to which the run is free of intersections, in steps of $2.5^\circ$.}
\label{tab:local}
\end{table}

With the local-curvature rule, we programmed flat sheets of 216 plates for five targets whose curvature changes over the sheet, namely a bell, two bumps, a bump next to a dent, a ridge and a saddle (Fig.~\ref{fig:localrule}). The \emph{match} of a sheet is the correlation between the heights of its plate centres and the target, after the best plane is removed, and a negative match denotes the mirror image of the target. With flap angles between $80^\circ$ and $100^\circ$, the bell, the two bumps and the saddle deploy while the actuated hinge closes, and the ridge while it opens (direction and sign of the gain: Sec.~\ref{sec:local}, Appendix~\ref{app:extended}). The bump next to a dent is strained (Table~\ref{tab:local}). In all five cases, the sheet follows the shape of its target, with a match of $+98\,\%$ or more. After scaling, the heights differ from the target by $0.1\,\%$ to $5\,\%$ of the height of the sheet (root mean square). The sheets reach $70\,\%$ to $72\,\%$ of the height that the rule aims at for the command of $40^\circ$, which follows from Eq.~\ref{eq:kdir} with $\theta=40^\circ$ and the gain of the sheet. With flap angles between $70^\circ$ and $110^\circ$, the sheets are 1.6 to 2 times as high, and all five are strained.

Unlike the sheets with groups, the sheets of the local-curvature rule on 216 plates have no zero mode, apart from one at the boundary of the ridge and one over the saddle, whose target has a single curvature tensor, so that the others follow an elastic path. In the runs with groups and with the local-curvature rule, the locked flap hinges stay within $0.024^\circ$ of their angles when the sheet deploys and within $0.203^\circ$ when it is strained. The sheets with one angle per loop in the fourth row of Fig.~\ref{fig:localrule} are compared with their loops in Sec.~\ref{sec:linktypes}.

\begin{figure*}[!tp]
\centering
\includegraphics[width=\textwidth]{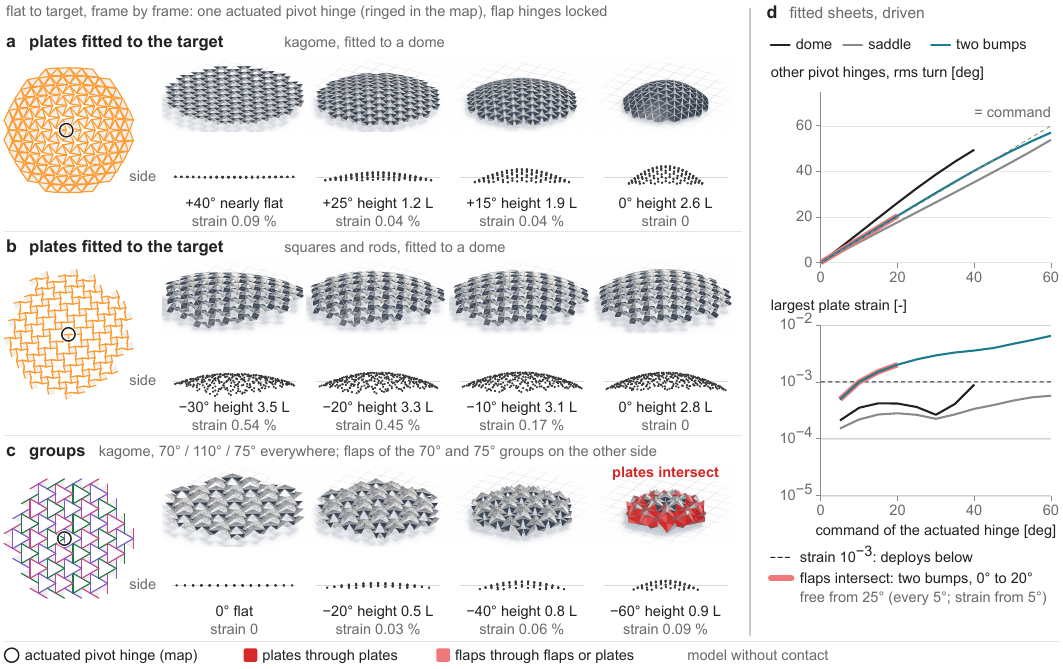}
\caption{From a flat or nearly flat state to curved with one actuated pivot hinge (ring). (a to c) Hinge map and states, each with a side view, the command, the height and the plate strain. (a) Kagome sheet with plates fitted to a dome, from nearly flat to its fitted state. (b) Squares and rods with fitted plates, strained. (c) Kagome sheet with base groups at $70^\circ/110^\circ/75^\circ$, closed up to $60^\circ$, where plates pass through each other. (d) Turn of the other pivot hinges (root mean square) and largest plate strain while sheets fitted to a dome, a saddle and two bumps open.}
\label{fig:procedures}
\end{figure*}

\subsection{Plates Fitted to the Target}
\begin{figure*}[!tp]
\centering
\includegraphics[width=\textwidth]{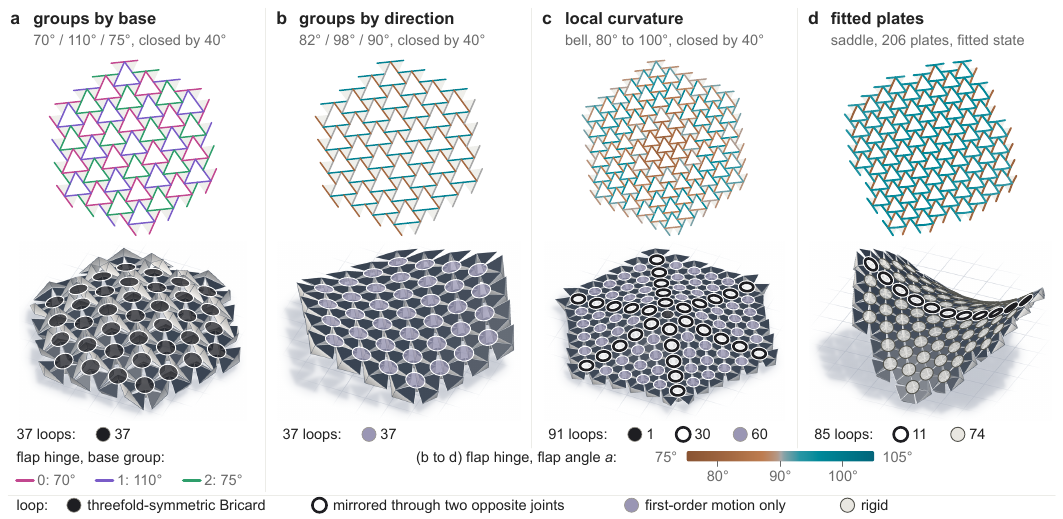}
\caption{Linkage type of the loops of four sheets, programmed with base groups, direction groups, the local-curvature rule and fitted plates. Top: the hinge map of the flat sheet, in which every face edge is one flap hinge, coloured as in Fig.~\ref{fig:direction} by its base group in (a) and by its flap angle in (b) to (d), and turned to the view below. In (d), the map shows the nearly flat state that the fitted saddle reaches when its actuated hinge opens (Sec.~\ref{sec:drive}). Bottom: the sheet after one pivot hinge has closed by $40^\circ$ in (a) to (c) and in its fitted state in (d), with a mark at the base of every loop for its class and the number of loops in each class. Threefold-symmetric and mirrored loops are mobile, and the other loops have a first-order motion only or are rigid (Appendix~\ref{app:loopspace}). The sheets are those of Fig.~\ref{fig:direction}a and c, the bell of Fig.~\ref{fig:localrule} with flap angles of $80^\circ$ to $100^\circ$, and the saddle of 206 plates of Fig.~\ref{fig:hero}.}
\label{fig:linktypes}
\end{figure*}

\label{sec:drive}
For the third procedure, we fitted eight target shapes with kagome sheets of 358 to 402 plates, as depicted in Fig.~\ref{fig:fit}. The corners of the plates lie within $0.09\,\Ledge$ of the surface. As drawn, the saddle and the monkey saddle are free of intersections, and a side of the flaps chosen per loop frees three more (Appendix~\ref{app:extended}). On every shape, the median flap angle is within $4^\circ$ of $90^\circ$, and the spread of the flap angles grows with the unevenness of the shape, from $82^\circ$ to $88^\circ$ on the dome to $33^\circ$ to $107^\circ$ on the ridge. The pivot angles lie between $-66^\circ$ and $-31^\circ$.
The fitted flap angles partly follow the relation of Sec.~\ref{sec:direction}, with $99\,\%$ of the variance of $\cot\fa$ described by the curvature of the target along the face edges on the saddle and less on the other sheets (Appendix~\ref{app:extended}).

A fitted sheet has its own angle at every flap hinge, a setting in which a single loop is in general rigid (Sec.~\ref{sec:settings}). Apart from the loops whose angles fulfil a mobile setting, which on the fitted dome and saddle lie on mirror lines of the target (Sec.~\ref{sec:linktypes}), its loops are rigid on their own, and the sheet has no zero mode. In the elastic model, however, such a sheet is soft, with 35 to 39 modes below an eigenvalue of $10^{-3}$ of the bar stiffness on fits with about 205 plates. Two or three of them remain when the pivot hinges are locked as well.
We ran three of the shapes, the dome, the saddle and the two bumps, on these fits of about 205 plates, on which one actuator drives the soft modes and moves the whole sheet (Fig.~\ref{fig:procedures}a and d). At a command of $30^\circ$ to $40^\circ$, the other pivot hinges turn by $26^\circ$ to $49^\circ$ (root mean square), and the flap hinges stay within $0.15^\circ$ of their locked angles.
If the actuated hinge opens, it takes the dome and the saddle to a nearly flat state at a plate strain below $10^{-3}$, as listed in Table~\ref{tab:fitted}. In this state, the sheet is strained and held by the actuator. The two-bump shape stays further from a plane, and it is strained.
Driven back from these nearly flat states, the dome and the saddle return to the target and not to its mirror image in all 15 starts, among them perturbed ones (Appendix~\ref{app:extended}).
Without any spring in the free pivot hinges, both sheets still return to the target, to within $3\times10^{-12}\,\Ledge$. These runs suggest that the target is set by the plates and their locked flap angles. In further runs with springs in the free pivot hinges that rest in the nearly flat state, the end state lies away from the target by a distance that grows with the spring stiffness (Appendix~\ref{app:extended}).

\begin{table*}[!tp]
\centering\small
\begin{tabularx}{\textwidth}{@{}L{1.9cm}L{3.0cm}L{4.4cm}L{1.9cm}L{2.5cm}Y@{}}
\toprule
Procedure & Flap angles to set & Shapes reached & Height & Plate strain $\eps$ & Zero modes \\
\midrule
Groups & 3, chosen by Eqs.~\ref{eq:kappa} and~\ref{eq:kdir} & contraction, cap, cylinder, saddle, and wave and ridge with regions & up to $1.4\,\Ledge$ (96 plates) & $8\times10^{-5}$ to $6.2\times10^{-4}$ (96 plates) & 1 to 4 \\
Local curvature & one per joint, in closed form (Eq.~\ref{eq:local}) & bell, two bumps$^{*}$, ridge$^{*}$ and saddle. The bump next to a dent$^{*}$ is strained & $0.5\,\Ledge$ to $3.5\,\Ledge$ (216 plates) & $6.5\times10^{-4}$ to $8.5\times10^{-4}$, and $1.3\times10^{-3}$ for the bump next to a dent & 0, or 1 for the ridge (at the boundary) and the saddle \\
Fitted plates & one per flap hinge, from a solver & dome and saddle, opened from the target to nearly flat and back. Two bumps are strained & $2.6$ to $5.3\,\Ledge$ (about 205 plates) & up to $9\times10^{-4}$, and $6.5\times10^{-3}$ for two bumps & 0 \\
\bottomrule
\end{tabularx}
\caption{The three procedures on kagome sheets with one actuated pivot hinge. Height: with the size of the sheet in brackets, not divided by its width. Plate strain: the largest of each run, and a sheet deploys below $10^{-3}$ (Eq.~\ref{eq:classes}). Zero modes: first-order motions with rigid plates at the starting state of the run (Sec.~\ref{sec:model}). Fitted plates: built on the target and run from it to a nearly flat state and back, with zero modes at the fitted state. $^{*}$Free of intersections only up to a command of $27.5^\circ$ (two bumps), $25^\circ$ (bump next to a dent) and $35^\circ$ (ridge) (Sec.~\ref{sec:other}).}
\label{tab:compare}
\end{table*}

\begin{table}[!tp]
\centering\small
\setlength{\tabcolsep}{3pt}
\begin{tabularx}{\columnwidth}{@{}Yccc@{}}
\toprule
 & Dome & Saddle & Two bumps \\
\midrule
Command at the nearly flat state & $40^\circ$ & $60^\circ$ & $60^\circ$ \\
Plate centres from a plane & $0.1\,\Ledge$ & $0.1\,\Ledge$ & $0.23\,\Ledge$ \\
Largest plate strain on the way & $9\times10^{-4}$ & $6\times10^{-4}$ & $6.5\times10^{-3}$ \\
Class (Eq.~\ref{eq:classes}) & deploys & deploys & strained \\
Returns to the target & 15 of 15 & 15 of 15 & -- \\
Free of intersections, opening & to $40^\circ$ & to $70^\circ$ & from $25^\circ$ \\
\midrule
\multicolumn{4}{@{}l}{One flap angle per joint, set flat in the in-line state} \\
Its two flap angles differ by & $0.22^\circ$ & $1.19^\circ$ & -- \\
Curved state from the target & $0.007\,\Ledge$ & $0.12\,\Ledge$ & -- \\
\bottomrule
\end{tabularx}
\caption{Sheets of about 205 plates fitted to three targets, opened by one actuated pivot hinge from the fitted state to a nearly flat state and driven back. Plate centres from a plane: largest distance. Returns: starts that end on the target, among them perturbed ones. The saddle was run past its nearly flat state, and the two bumps were tested every $5^\circ$. One flap angle per joint: largest difference of the two fitted angles, and the distance of the plate centres from the target (root mean square) after one actuated pivot hinge has moved the flat sheet. A dash marks a case that is not reported.}
\label{tab:fitted}
\end{table}

\paragraph{One flap angle per joint.} With the mean of its two flap angles on both flaps of every joint, the fitted dome and saddle are set flat in the in-line state, and one actuated pivot hinge moved both to a doubly curved state near the target, at plate strains below $8\times10^{-4}$ and without intersections (Table~\ref{tab:fitted}, Appendix~\ref{app:extended}).

\subsection{Intersections}
\label{sec:other}
Since the model has no contact, we tested the states of the runs for intersections, with flaps of full length and in steps of $2.5^\circ$ unless stated otherwise. On single loops, a contact model stopped exactly the 54 of 400 loops that intersect without it (Appendix~\ref{app:loopspace}). In every figure, plates or flaps that pass through each other are drawn in red, and where the actuated pivot hinge is marked, it is ringed, with its flaps in blue. With the flaps of one or two base groups moved to the other side, none of the 39 sheets of Fig.~\ref{fig:loops} intersects up to a command of $30^\circ$ in either direction (Appendix~\ref{app:extended}).

The sheets with direction groups are free over $\pm40^\circ$ on 96 and 216 plates, apart from the ridge on 216 plates, in which two pairs of flaps and two pairs of a flap and a plate intersect at a closing of $40^\circ$. The two sheets with base groups open without intersections, and with the flaps of one or two groups on the other side, they close free of intersections up to $56^\circ$ and $55^\circ$, beyond which face plates intersect (Fig.~\ref{fig:procedures}c, Appendix~\ref{app:extended}). The fitted sheets are free of intersections while they open over the ranges of Table~\ref{tab:fitted}, and they intersect as soon as they close beyond the fitted state.

Of the sheets of the local-curvature rule with flap angles between $80^\circ$ and $100^\circ$, the bell and the saddle are free in every state of their runs. The two bumps, the bump next to a dent and the ridge are free only up to the commands of Table~\ref{tab:local}, and at $40^\circ$ pairs of plates intersect in all three. With flap angles between $70^\circ$ and $110^\circ$, only the saddle stays free (Fig.~\ref{fig:localrule}).

\begin{table*}[!tp]
\centering\small
\begin{tabular}{@{}llrrrrrrrr@{}}
\toprule
 & & & & \multicolumn{3}{c}{Mobile} & \multicolumn{2}{c}{Not mobile} & \\
\cmidrule(lr){5-7}\cmidrule(lr){8-9}
Procedure & Sheet & Plates & Loops & Threefold & Mirrored & Alike & First-order only & Rigid & Miss \\
\midrule
Base groups & $50^\circ/130^\circ/90^\circ$, flat & 96 & 37 & 37 & 0 & 0 & 0 & 0 & -- \\
 & $70^\circ/110^\circ/75^\circ$, cap & 96 & 37 & 37 & 0 & 0 & 0 & 0 & -- \\
Direction groups & $75^\circ/90^\circ/90^\circ$, cylinder & 96 & 37 & 0 & 37 & 0 & 0 & 0 & -- \\
 & $82^\circ/98^\circ/90^\circ$, saddle & 96 & 37 & 0 & 0 & 0 & 37 & 0 & $4.00^\circ$ \\
Local curvature, $80^\circ$ to $100^\circ$ & bell & 216 & 91 & 1 & 30 & 0 & 60 & 0 & $1.15^\circ$ \\
 & two bumps & 216 & 91 & 0 & 11 & 0 & 80 & 0 & $0.86^\circ$ \\
 & bump next to a dent & 216 & 91 & 0 & 11 & 0 & 80 & 0 & $1.32^\circ$ \\
 & ridge & 216 & 91 & 0 & 91 & 0 & 0 & 0 & -- \\
 & saddle & 216 & 91 & 0 & 91 & 0 & 0 & 0 & -- \\
One angle per loop & bell & 216 & 91 & 1 & 0 & 90 & 0 & 0 & -- \\
Fitted plates & dome & 204 & 85 & 1 & 24 & 0 & 0 & 60 & $0.78^\circ$ \\
 & saddle & 206 & 85 & 0 & 11 & 0 & 0 & 74 & $0.21^\circ$ \\
\bottomrule
\end{tabular}
\caption{Class of every interior loop of the programmed sheets. Mobile: threefold-symmetric (inner joints alike and outer joints alike), mirrored through two opposite joints, or with only the inner or only the outer joints alike (Table~\ref{tab:families}), each to within $10^{-3}$ degrees, and passing the turn of $10^\circ$. First-order only: a first-order motion that does not continue. Rigid: no first-order motion. Miss: median, over the loops that are not mobile, of the smallest change of the flap angles, measured by the largest change of one angle, that puts the loop into a mobile setting. The fitted dome and saddle are those of Sec.~\ref{sec:drive}, and the saddle is also that of Figs.~\ref{fig:hero} and~\ref{fig:linktypes}d.}
\label{tab:linktypes}
\end{table*}

\subsection{Linkages in the Loops}
\label{sec:linktypes}
To relate the loop study of Sec.~\ref{sec:loop} to the motion of a whole sheet, we tested every loop of the programmed sheets on its own as in Sec.~\ref{sec:settings}. The class of each loop is marked in Fig.~\ref{fig:linktypes} on four sheets, one each for base groups, direction groups, the local-curvature rule and fitted plates. All loops with base groups are threefold-symmetric Bricard linkages. The loops of the cylinder with direction groups are mirrored through two opposite joints, whereas those of the saddle have a first-order motion that does not continue. With the local-curvature rule and with fitted plates, the mobile loops lie on lines of symmetry of the target, 31 of the 91 loops of the bell and 11 of the 85 loops of the fitted saddle, and the other loops have a first-order motion only or are rigid (Table~\ref{tab:linktypes}). Although none of its loops continues its first-order motion on its own, the elastic saddle with direction groups follows its zero mode at a plate strain of $2\times10^{-4}$ (Table~\ref{tab:groups}, Sec.~\ref{sec:resgroups}).

In our runs, the mobility of single loops did not predict the deployment of a sheet. With one angle per loop (Sec.~\ref{sec:local}, Fig.~\ref{fig:localrule}, row 4), every loop is mobile, but the sheets have no zero mode, four of the five jam at plate strains of $1.0\times10^{-2}$ to $1.9\times10^{-2}$, and none is higher than $0.6\,\Ledge$. A possible reason is that neighbouring loops share their joints, and their motions disagree once the angles change over the sheet. The bell and the two bumps of the local-curvature rule and the fitted dome and saddle deploy although most of their loops are not mobile (Appendix~\ref{app:loopspace}).

\section{Discussion}
\label{sec:discussion}
The results of Sec.~\ref{sec:results} suggest a procedure per target, and the paper prototype gives a first physical use of the kirigami.

\begin{figure}[!tp]
\centering
\includegraphics[width=\columnwidth]{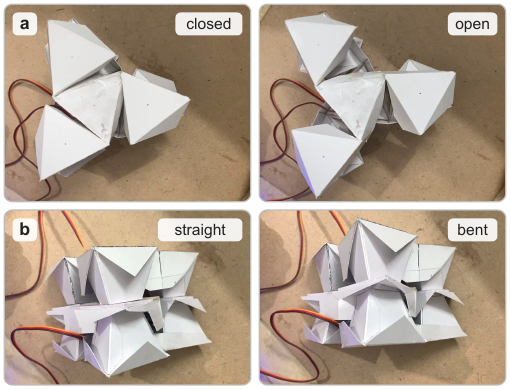}
\caption{Paper prototype of the three-layer stack of \citet{karunanidhi2023programmable}, in which the middle layer is the mirror image of the outer two, with the kirigami of this work as its layers, cut and folded from paper. (a) The stack seen from the top, closed and open. (b) The stack seen from the side, with its middle layer straight and bent upward at the centre. Two servo motors, one between each pair of neighbouring layers, move the stack between these states.}
\label{fig:prototype}
\end{figure}

\paragraph{Choice of the procedure.} As compared in Table~\ref{tab:compare}, groups set the shape with three numbers and give the lowest plate strain, also on 216 plates (Table~\ref{tab:groups}). Base groups, set by the void between the plates in which a flap lies, give a cap. Direction groups give a cylinder or a saddle, and waves and ridges when one angle changes from region to region. The local-curvature rule gives the flap angles for one target in closed form on the flat sheet, where they can be set during folding. Fitted plates lie on the target itself, which would suit a reflector or a shading fa\c{c}ade~\citep{lethanh2021facade,khidmat2022daylight}. With the mean of the two flap angles of every joint, a fitted sheet can also be set while it lies flat, and in our runs the actuated sheet then came within $0.007\,\Ledge$ of the target on the dome and $0.12\,\Ledge$ on the saddle (root mean square, Sec.~\ref{sec:drive}). On a cap, fitted plates reach a curvature of $0.17/\Ledge$ against $0.08/\Ledge$ with base groups (Fig.~\ref{fig:procedures}a and c, Appendix~\ref{app:extended}). The local-curvature rule and fitted plates both reach the saddle, but on two bumps the sheet of the local-curvature rule stays below $0.1\,\%$ plate strain, whereas the fitted sheet is strained at $6.5\times10^{-3}$ (Table~\ref{tab:compare}). With groups and with the local-curvature rule, a wider range of flap angles gives a higher sheet at a higher plate strain.

\paragraph{Paper prototype.} The kirigami served as the paper layers of the three-layer stack of \citet{karunanidhi2023programmable} (Fig.~\ref{fig:prototype}), in which a mirrored layer lies between two equal layers. In that stack, the shape is selected after fabrication by actuators between the layers, and its plates meet at points, whose joints the kirigami provides as folds. Our paper prototypes were cut by hand with a knife or with a laser cutter, and laser cutting took less than a minute per sheet. Two servo motors, one between each pair of neighbouring layers, moved the stack repeatedly between its states, and the paper sheets did not tear. Its flap hinges were not locked, and nothing was measured.

\paragraph{Limitations.} All results on the motion of the sheet come from simulation with a simplified model. (i) The flaps and plates have no thickness, and the actuated runs have no contact, so the states of a run are physical only up to the limits of Sec.~\ref{sec:other}. (ii) The model treats folds as ideal lines and plates as triangles of bars that cannot bend, whereas a physical joint has a finite fold width where three folds meet and the plates of a paper sheet bend. A single sheet with locked flap hinges therefore has to be built to measure its mobility. (iii) In the model, deployment depends on the stiffness of the free folds against the plates. The limit of $0.1\,\%$ plate strain is our own choice, and the runs use a free-fold stiffness of $10^{-6}$ in the units of the model (Sec.~\ref{sec:model}). With free folds ten times stiffer, the sheet with base groups at $50^\circ/130^\circ/90^\circ$ stays below this limit, whereas the fitted dome, which has no motion with rigid plates, is strained above it (Appendix~\ref{app:params}). (iv) The strain grows with the number $P$ of plates. For $50^\circ/130^\circ/90^\circ$ at a command of $30^\circ$, it rises from $6\times10^{-5}$ at 96 plates to $1.7\times10^{-4}$ at 216 and $8\times10^{-4}$ at 384 plates. It grows about as $P^{1.3}$ between the first two and as $P^{2.7}$ between the last two. Larger sheets may therefore need softer free folds or several actuators.
(v) The curvature of sheets with base and with direction groups (Eqs.~\ref{eq:kappa} and~\ref{eq:kdir}) is derived to first order for a periodic sheet. The local-curvature rule applies Eq.~\ref{eq:kdir} point by point, although a periodic sheet with random angles per joint had no first-order motion (Appendix~\ref{app:props}), and its sheets reach $70\,\%$ to $72\,\%$ of the height that the rule aims at.
For the two targets whose flat state keeps a zero mode, a motion with rigid plates, the side to which the sheet bulges is sensitive to small changes of the flap angles (Appendix~\ref{app:extended}). (vi) For a single loop, the motion over its whole range is known only when the inner joints share one flap angle and the outer joints another, since the loop is then a known linkage~\citep{chen2005threefold}. When only every second joint shares an angle, one degree of freedom is proved for small turns from the flat state, and the full turn was followed numerically (Sec.~\ref{sec:settings}). The comparison of these loops with the known linkages of six hinges is not complete (Appendix~\ref{app:loopspace}). (vii) The sheets are actuated at one hinge near their centre, which on sheets with several zero modes does not fix the others. The conversion was tested on the regular patterns with star bases and on Huffman's extruded boxes, and on the extruded boxes only for the in-plane motion, with one common locked flap angle and without a curved target (Sec.~\ref{sec:boxes}).

\raggedbottom
\section{Conclusion}
\label{sec:conclusion}
Applied to the four regular patterns with star bases and to Huffman's extruded boxes, the conversion rule gave a kirigami whose joints are folds of a single sheet on all five. On patterns whose voids have a joint in the middle of every side, which we call star bases, they can take the place of ball joints to first order, and on Huffman's extruded boxes, whose bases are of another kind, they kept the in-plane motions of the mechanism in our simulations. It also served as the layers of a paper three-layer stack with free flap hinges. On star bases, the locked flap angles set the joint axes and thereby the shape of the sheet. Three shared angles give a cap, a cylinder or a saddle, and the local-curvature rule or fitted plates give shapes whose curvature changes over the sheet. In our simulations, one actuated pivot hinge moves the sheets between a flat or nearly flat state and these shapes. The study of one loop gives the settings in which a loop can move, which we used to lay out the shared angles, but in our runs the mobility of single loops did not predict the deployment of a sheet. A cut sheet could be reprogrammed if its flap hinges could be released and locked at new angles. Such a design is limited by plates and flaps that intersect when some sheets close further (Sec.~\ref{sec:other}) and by a plate strain that grows with the size of the sheet.

\paragraph{Outlook.} A physical sheet needs a design for the fold at which three hinges meet, including its strength against tearing at the end of the cut, and flap hinges that can be locked and released. A first estimate of the forces at one joint comes from a shell model with a sheet that yields, at a thickness of $0.01\,\Ledge$ (Appendix~\ref{app:params}). In this model, the flap joint carried at least two to six times the in-plane force of a bridge that is one to three sheet thicknesses wide, and more than 200 times its force out of the plane, which is the load between stacked layers. After a tear of $0.1\,\Ledge$ from the joint along the pivot hinge, it kept about half of its in-plane capacity. A bridge as long as it is wide passed a few percent of strain after a turn of $2^\circ$ to $5^\circ$, whereas a kagome joint turns by $60^\circ$ to $120^\circ$, which the flap joint takes up in its folds. In the modelled flap joint, yield starts at the point where its three hinge lines meet. The model has no fracture and no crease that is weaker than the sheet, and the stiffening of a plate by its locked flaps is not studied here.

The local-curvature rule applies the relation of the periodic sheet point by point, and a relation for flap angles that change over the sheet is still missing. Of the periodic layouts of flap groups, two have a first-order relation here, and the twelve further layouts that we tried jammed (Appendix~\ref{app:extended}), so that other layouts and their symmetries remain to be explored.
The flap angles can also be taken from a known linkage. First sheets of four and of five plates made from a Bennett and a Goldberg linkage are given in Appendix~\ref{app:loopspace}. The 6R linkages built from Bennett linkages, the linkage of \citet{sarrus1853note} and the other Bricard linkages remain to be cut in this way and tested for motion without contact. The relation of the loop types of larger programmed sheets to the motion of the sheet is also open.
For the two families with local mirrors (Appendix~\ref{app:loopspace}), whose mobility near a closed state follows from the steps of Prop.~\ref{prop:alternate} (remark after its proof), the existence of a closed state has still to be shown. The flap hinges could also yield above a torque threshold, which would let the sheet be trained in the manner of learning in physical networks~\citep{stern2021supervised}, starting from the local-curvature rule.

\section*{Funding}
This work received no external funding. It is independent student research.

\acknowledgments{I thank Prof.~J\"org Rainer Noennig and Sebastian Wiesenh\"utter for their encouragement and motivation to explore programmable materials in this direction since 2021. I thank Prof.~Bo Zhu for encouraging me to continue this work during the CS~8903 research projects course in Fall 2025, and Prof.~Bolei Deng for encouragement and insightful discussions during Fall 2025.}

\bibliographystyle{abbrvnat_ordered}
\bibliography{main}

\appendix

\raggedbottom
\section{Propositions and Proofs}
\label{app:props}
This appendix states and proves the propositions of Secs.~\ref{sec:conversion}, \ref{sec:loop} and~\ref{sec:curvature}. Props.~\ref{prop:joint} to~\ref{prop:rmax} concern the conversion and the flap joint of Sec.~\ref{sec:conversion}, Props.~\ref{prop:twist} to~\ref{prop:alternate} the single loop of Sec.~\ref{sec:loop}, and Props.~\ref{prop:cot} and~\ref{prop:dir} the sheets with three base groups and with three direction groups of Sec.~\ref{sec:curvature}. Each proposition is accompanied by a diagram that shows the idea of its proof, which for Prop.~\ref{prop:dir} is the joint of Fig.~\ref{fig:groups}a of the main text.

\begin{prop}[The flap joint has the rotations of a ball joint]
\label{prop:joint}
Let two face elements share the point $\mathbf{o}$ and be connected by two flaps with hinges along $\mathbf{u}_1$ (first element to its flap), $\mathbf{d}$ (flap to flap) and $\mathbf{u}_2$ (second flap to the second element), all through $\mathbf{o}$, with $\mathbf{d}$ perpendicular to $\mathbf{u}_1$ and $\mathbf{u}_2$. If $\mathbf{u}_1$ and $\mathbf{u}_2$ are not parallel, the second element can turn against the first about any axis through $\mathbf{o}$, to first order, and the rates of the three hinges are unique. If they are parallel, the possible axes fill a plane only.
\end{prop}
\propfig{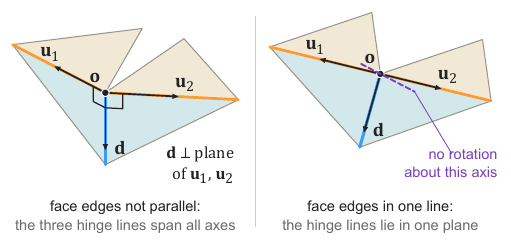}{Prop.~\ref{prop:joint}: the three hinge lines of a flap joint, with the flap hinges in orange and the pivot hinge in blue. Left: for face edges that are not parallel, $\mathbf{u}_1$, $\mathbf{u}_2$ and $\mathbf{d}$ span all rotation axes. Right: in the in-line state they lie in the plane of the two flaps, and the rotation about the normal of this plane (purple) is lost.}{fig:pjoint}
\begin{proof}
All three hinge lines pass through $\mathbf{o}$, so $\mathbf{o}$ stays common to both elements, and the relative motion is a rotation about $\mathbf{o}$ with angular velocity $\boldsymbol{\omega}=\dot {\fa}_1\mathbf{u}_1+\dot {\pa}\,\mathbf{d}+\dot {\fa}_2\mathbf{u}_2$. If $\mathbf{u}_1$ and $\mathbf{u}_2$ are not parallel (Fig.~\ref{fig:pjoint}, left), they span a plane, and $\mathbf{d}$ is perpendicular to it. The three vectors are then a basis, so every $\boldsymbol{\omega}$ has exactly one set of rates. If $\mathbf{u}_1$ and $\mathbf{u}_2$ are parallel (Fig.~\ref{fig:pjoint}, right), the three vectors span only the plane of $\mathbf{u}_1$ and $\mathbf{d}$, which is the plane of the two flaps, and a rotation about the normal of this plane is not possible.
\end{proof}
The proposition concerns one joint with a flap of its own on each face element. Where one flap serves two joints, as the rod flap of Huffman's extruded boxes does (Sec.~\ref{sec:boxes}), the two joints share this body, and in that pattern the squares have one freedom per rod fewer out of the plane than on ball joints.

\begin{prop}[Conversion on star bases]
\label{prop:conversion}
Consider a tessellation in which every joint lies in the middle of a side of exactly one base and at a corner of another base, with tucks whose creases run from the centre of each base to the middles of its sides and to its corners. After the creases to the corners are cut, (i) the two face elements of every joint are connected through exactly one pair of flaps, (ii) no part is cut loose, which means that every flap stays hinged to its face element along a whole face edge, every face element stays connected to each face element with which it shares a joint, and the sheet stays in one piece if the mechanism is connected, and (iii) with all hinges free and no joint in the in-line state, the kirigami has the first-order motions of the mechanism with ball joints. For $P$ face elements and $J$ joints, both have $6P-3J$ freedoms before dependent constraints are counted.
\end{prop}
\propfig{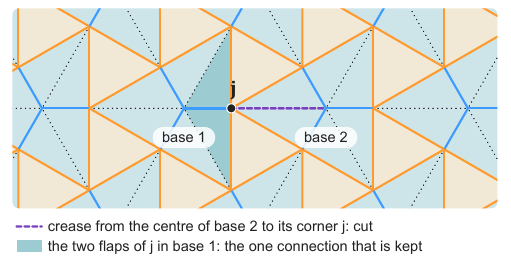}{Prop.~\ref{prop:conversion}: a joint $j$ of the kagome crease pattern lies in the middle of a side of base~1 and at a corner of base~2. Before the cut, its two face plates are connected through the tucks of both bases. Cutting the crease from the centre of base~2 to $j$ (purple, dashed) leaves the two flaps of $j$ in base~1 (darker) as their only connection. Dotted: the other cut creases. Orange: flap hinges. Blue: pivot hinges.}{fig:pconversion}
\begin{proof}
(i) The triangles of a tuck are bounded by a half side of the base, a crease to the middle of a side and a crease to a corner, as depicted in Fig.~\ref{fig:pconversion}. Cutting the creases to the corners leaves each triangle attached to its face edge and to the one triangle with which it shares the crease to the middle of the side. These two triangles are the flaps of the joint in the middle of that side, as shown for the joint $j$ in base~1. At a joint that is a corner of a base, as $j$ is for base~2, the two face elements were connected through the two triangles on either side of the crease to this corner, and this connection is cut. (ii) Every flap stays hinged to its face element, and the two face elements of every joint stay connected through their pair of flaps, so the kirigami is connected whenever the graph of face elements and joints is. (iii) The kirigami has $P+2J$ rigid bodies and $3J$ hinges, each of which removes five freedoms, which gives $6(P+2J)-15J=6P-3J$, the count of $P$ bodies with $J$ ball joints. Since no joint is in the in-line state and no two face edges of a joint are folded onto each other, its two face edges are not parallel, and by Prop.~\ref{prop:joint}, whose proof only needs the three hinge lines to be linearly independent, every relative rotation of the two face elements of a joint about the joint is produced by one set of hinge rates, and no other relative motion is possible. A first-order motion of the face elements is therefore possible in the kirigami exactly if it is possible with ball joints, and the flaps follow uniquely.
\end{proof}
In Sec.~\ref{sec:conversion}, the rule is stated by the fold sense of the creases. In the regular fold of Resch's patterns, the creases to the corners are the valley folds, whereas the creases on the face edges and the creases to the middles of the sides are mountain folds~\citep{tachi2013resch}. This assignment is taken from that work and from a rigid folding of a patch of 19 bases, and it is not derived here.

\begin{prop}[Flaps of a flat sheet]
\label{prop:flat}
Let the two face elements of a joint lie in one plane, with corner angles $\gamma_1$ and $\gamma_2$ at the joint, and let the slit between them be open by the angle $\theta_{\mathrm{s}}\neq\theta^{*}=180^\circ-\gamma_1-\gamma_2$. Then both flaps are perpendicular to the plane, so ${\fa}=90^\circ$, and ${\pa}=\theta_{\mathrm{s}}-\theta^{*}$.
\end{prop}
\begin{proof}
Each flap is a right triangle with the right angle at the joint, so the pivot hinge is perpendicular to the face edge of each flap. For $\theta_{\mathrm{s}}\neq\theta^{*}$, the two face edges are not parallel and span the plane, so the pivot hinge is perpendicular to the plane. Each flap contains its face edge and the pivot hinge, hence it is perpendicular to the plane and ${\fa}=90^\circ$. Around the joint, the four angles $\theta_{\mathrm{s}}$, $\gamma_1$, $\gamma_2$ and the angle $\varphi$ between the two face edges on the side of the base add up to $360^\circ$ (Fig.~\ref{fig:pflat}). Seen along the pivot hinge, the two flaps appear as the two face edges, so the fold between them is ${\pa}=180^\circ-\varphi=\theta_{\mathrm{s}}+\gamma_1+\gamma_2-180^\circ=\theta_{\mathrm{s}}-\theta^{*}$.
\end{proof}
On a flat kagome sheet with 30 joints, the angles computed from the flaps agree with Eq.~\ref{eq:flat} to $3\times10^{-13}$ degrees.

\begin{prop}[Longest pivot hinge]
\label{prop:rmax}
Let a base be a regular polygon with $N$ sides of length $2\Ledge$, with a joint in the middle of every side. The $2N$ flaps with legs $\Ledge$ and $r$ lie in the base without overlap if and only if $r\le\Ledge\cot(\pi/N)$, and they fill it for $r=\Ledge\cot(\pi/N)$.
\end{prop}
\begin{proof}
In the flat state, the flaps of a joint are the two right triangles spanned by the half sides next to the joint and by the segment of length $r$ from the joint towards the centre, perpendicular to the side. The distance from the middle of a side to the centre is the apothem $\Ledge\cot(\pi/N)$, since the apothem and the line from a corner to the centre enclose the angle $\pi/N$ (Fig.~\ref{fig:prmax}). For $r$ equal to the apothem, each flap is the triangle between a half side, the apothem and the segment from a corner to the centre, and these $2N$ triangles tile the polygon. For smaller $r$, each flap is contained in this triangle. For larger $r$, the tip of each flap passes the centre, so that the flaps of two neighbouring joints overlap across the line from their common corner to the centre.
\end{proof}

\begin{prop}[Twist of a link]
\label{prop:twist}
Let a face plate carry flaps on two of its edges, which enclose the corner angle $\gamma$, with locked angles ${\fa}_1$ and ${\fa}_2$. Then the angle $\alpha$ between the two pivot hinges of the plate satisfies $\cos\alpha=\sin {\fa}_1\sin {\fa}_2-\cos\gamma\,\cos {\fa}_1\cos {\fa}_2$, and it does not change when the plate moves. For the triangles of the kagome pattern, $\gamma=60^\circ$, which gives Eq.~\ref{eq:twist}.
\end{prop}
\propfig{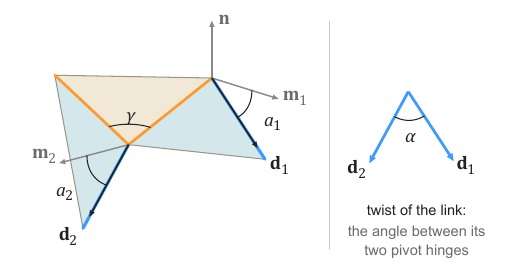}{Prop.~\ref{prop:twist}: a face plate with flaps on two edges that enclose the corner angle $\gamma$. In the frame of the plate, the pivot hinge $\mathbf{d}_k$ is turned by the locked angle ${\fa}_k$ from the outward normal $\mathbf{m}_k$ of its edge towards $-\mathbf{n}$. Right: the twist $\alpha$ is the angle between $\mathbf{d}_1$ and $\mathbf{d}_2$.}{fig:ptwist}
\begin{proof}
By Eq.~\ref{eq:axis}, the pivot hinge at edge $k$ has the direction $\mathbf{d}_k=\cos {\fa}_k\,\mathbf{m}_k-\sin {\fa}_k\,\mathbf{n}$ in the frame of the plate, where $\mathbf{n}$ is the normal of the plate and $\mathbf{m}_k$ is the unit vector in the plate that is perpendicular to edge $k$ and points away from the plate (Fig.~\ref{fig:ptwist}). With ${\fa}_k$ locked, $\mathbf{d}_k$ is fixed in this frame. Since $\mathbf{m}_k\cdot\mathbf{n}=0$, we have $\mathbf{d}_1\cdot\mathbf{d}_2=\cos {\fa}_1\cos {\fa}_2\,(\mathbf{m}_1\cdot\mathbf{m}_2)+\sin {\fa}_1\sin {\fa}_2$. The outward normals of two edges that enclose the angle $\gamma$ enclose $180^\circ-\gamma$, so $\mathbf{m}_1\cdot\mathbf{m}_2=-\cos\gamma$, and inserting this into $\cos\alpha=\mathbf{d}_1\cdot\mathbf{d}_2$ gives the stated relation.
\end{proof}

\begin{prop}[Congruent links]
\label{prop:sym}
Let a loop with locked flap hinges be in a state that is mapped to itself by the reflections in three planes through one axis, each of which contains the pivot hinge of an inner joint and the pivot hinge of the opposite outer joint and exchanges the joints on either side of them. Then the six links have the same length, their twists have the same size and alternate in sign, and at every hinge the common normals of the two neighbouring links meet the hinge in one point. Here, the two hinge lines of each link are assumed to be skew.
\end{prop}
\propfig{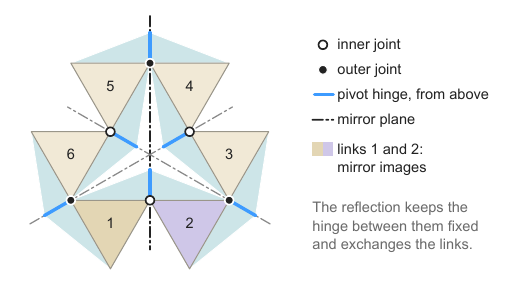}{Prop.~\ref{prop:sym}: a loop with one angle on its inner joints and one on its outer joints, seen from above in the flat state. Each of the three mirror planes contains the pivot hinge of an inner joint and that of the opposite outer joint. The reflection in the plane drawn in black exchanges links 1 and 2 and keeps the hinge between them fixed.}{fig:psym}
\begin{proof}
Consider one of the planes and a hinge that lies in it, for example the plane drawn in black in Fig.~\ref{fig:psym} and the inner hinge between links 1 and 2. The reflection keeps every point of this hinge fixed and exchanges the two hinges next to it, hence it exchanges the two links that meet at this hinge. The two links are therefore mirror images. They have the same length, and their twists have the same size and opposite signs, since a reflection reverses the sense of a twist. For this, every hinge line is directed as in Eq.~\ref{eq:axis}, which the reflection maps from one hinge to its image, and the twist of a link is measured about the common normal from its first to its second hinge in the order of the loop. Exchanging the two hinges of a link reverses this normal as well and therefore keeps the twist. The reflection maps link 1, from hinge 0 to hinge 1, onto link 2 taken from hinge 2 to hinge 1, so that a twist $\alpha$ of link 1 gives link 2 the twist $-\alpha$, that is, $360^\circ-\alpha$. The common normal of one link is mapped to the common normal of the other, and its foot on the hinge is a fixed point, so both normals meet the hinge there. Every hinge lies in one of the three planes, which gives the statement for all six links.
\end{proof}
Prop.~\ref{prop:sym} applies to the loops of Sec.~\ref{sec:kaleido}, since a flat loop whose inner joints share one flap angle and whose outer joints share another has this symmetry. Since the length, the twist and the offset are fixed in the rigid links, they keep these values in every state of the loop. \citet{chen2005threefold} introduce the threefold-symmetric Bricard linkage as the loop of six hinges with three planes of symmetry in every position, and Prop.~\ref{prop:sym} gives its link parameters from these planes.

\begin{prop}[Loops with one angle on alternate joints]
\label{prop:alternate}
Let both flap hinges of every joint of a loop be locked at one angle, the angle of the joint. Let the inner joints 1, 3 and 5 share one flap angle $\fa$, the angle $\fa_{\mathrm{i}}$ of Sec.~\ref{sec:settings}, and let the outer joints 2, 4 and 6 have any angles $\fa_2$, $\fa_4$ and $\fa_6$. Then (i) in every state, the two links at each outer joint are mirror images in a plane through its pivot hinge. (ii) In every closed state, the hinge lines of the joints 1, 3 and 5 meet in pairs, so that they pass through one point $O$, possibly at infinity, or lie in one plane. If they pass through $O$, their joint points lie at one signed distance $t$ from $O$. (iii) In a neighbourhood of the flat in-line state, the closed states form a curve, so that the loop has one degree of freedom there, unless two or three outer angles satisfy
\begin{equation}
\cot\fa_k=-2\cot\fa ,
\label{eq:zerolink}
\end{equation}
which is the condition under which the two hinge lines of a plate at joint $k$ meet. If two or three do, the loop has two or three degrees of freedom there. If all three do, the six hinge lines pass through $O$, and the loop is a spherical linkage, or a planar one for $\fa=90^\circ$. The same holds with the inner and the outer joints exchanged, with the joints 2, 4 and 6 in (ii) and $\cot\fa_k=-\tfrac{1}{2}\cot\fa$ for the inner joints in place of Eq.~\ref{eq:zerolink}.
\end{prop}
\propfig{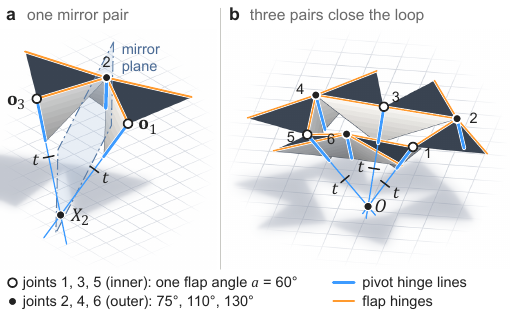}{Prop.~\ref{prop:alternate}: (a) the two plates at the outer joint 2 of a loop whose inner joints 1, 3 and 5 share the flap angle $60^\circ$, with the mirror plane through the pivot hinge of joint 2 (shaded). The pivot hinge lines of joints 1 and 3 are mirror images in this plane and meet in it at the point $X_2$, at the same distance $t$ from the joint points $\mathbf{o}_1$ and $\mathbf{o}_3$. (b) The closed loop with the outer angles $75^\circ$, $110^\circ$ and $130^\circ$, in which the pivot hinge lines of the three inner joints meet in the point $O$, at the same distance $t$ from their joint points.}{fig:propalternate}
\begin{proof}
(i) In the flat state, the reflection in the plane through an outer joint $k$ and the axis of the base exchanges the two plates at $k$ (Fig.~\ref{fig:propalternate}a). By Eq.~\ref{eq:axis}, it keeps hinge $k$, and since $\fa_{k-1}=\fa_{k+1}$, it maps hinge $k-1$ onto hinge $k+1$ with its direction. A turn by $\pa_k$ about hinge $k$ followed by this reflection is the reflection in the plane turned by $\pa_k/2$.

(ii) Hinges $k-1$ and $k+1$ thus meet in this plane at a point $X_k$, possibly at infinity, and their joint points lie at one signed distance $t_k$ from it. Lines that meet in pairs pass through one point or lie in one plane, and in the first case $X_2=X_4=X_6=O$ and $t_2=t_4=t_6$ (Fig.~\ref{fig:propalternate}b). Let $X_k=\mathbf{o}_{k-1}+t_k\mathbf{d}_{k-1}$, with $\mathbf{d}$ of Eq.~\ref{eq:axis} and $\pa_k$ right-handed about $\mathbf{d}_k$, which at the inner joints is the sense opposite to that of Sec.~\ref{sec:kaleido}. With the length $A_k$ and the signed twist $\alpha_k$ of the plate between the joints $k-1$ and $k$, measured about the common normal from hinge $k-1$ to hinge $k$ as in the proof of Prop.~\ref{prop:sym}, the foot $\mathbf{o}_{k-1}+f_k\mathbf{d}_{k-1}$ of its common normal, and $\pa_k^{0}$ the angle at which the common normals from hinge $k$ to its two neighbours point the same way,
\begin{equation}
t_k=f_k-\frac{A_k\tan\chi_k}{\sin\alpha_k},\qquad \chi_k=\tfrac{1}{2}\bigl(\pa_k-\pa_k^{0}\bigr).
\label{eq:tk}
\end{equation}
We state Eq.~\ref{eq:tk} without derivation and verified it numerically, to a relative error below $10^{-13}$ in 50 states of each of twelve loops.

(iii) In the flat state, the hinge lines 1, 3 and 5 meet on the axis of the base at the depth $\Ledge\tan\fa/\sqrt{3}$ below it, with $t=\Ledge/(\sqrt{3}\cos\fa)$, and any two of them enclose the angle $\beta$ with $\cos\beta=1-\tfrac{3}{2}\cos^{2}\fa$. For $\fa\neq90^\circ$, $0<\beta<120^\circ$, and the case $\fa=90^\circ$ follows in the remark below. The lines then do not lie in one plane and span a strict spherical triangle, also near the flat state, where closed states thus have $t_2=t_4=t_6$. Conversely, if $t_2=t_4=t_6$, the three pairs fit together at $O$ along this triangle, with each joint point at $t$ on its directed hinge line, which fixes $\pa_1$, $\pa_3$ and $\pa_5$. We did not argue this step further and checked it on ten loops, which closed to $5\times10^{-15}$ with $t$ imposed in this way. Near the flat state, the closed states are therefore the solutions of $t_2(\pa_2)=t_4(\pa_4)=t_6(\pa_6)$. By Eq.~\ref{eq:tk}, $\mathrm{d}t_k/\mathrm{d}\pa_k=-A_k/(2\sin\alpha_k\cos^{2}\chi_k)$, and by Eq.~\ref{eq:axis}, $A_k=\Ledge\,\lvert\cos\fa\sin\fa_k+\tfrac{1}{2}\sin\fa\cos\fa_k\rvert/\lvert\sin\alpha_k\rvert$, which is zero exactly for Eq.~\ref{eq:zerolink}. If no $A_k$ is zero, every $\pa_k$ follows from $t$ along a curve. If $A_k=0$, hinge $k$ passes through $X_k$, and $t_k$ is constant. Then $t$ keeps its flat value, these $\pa_k$ are free, and the other outer pivot angles stay at zero. With the joints exchanged, the planes pass through the inner joints, $\fa$ and $\fa_k$ change places in $A_k$, and $O$ lies $2\Ledge\tan\fa/\sqrt{3}$ above the base.
\end{proof}
Prop.~\ref{prop:alternate} is local. Its steps hold near every closed state in which the hinge lines 1, 3 and 5 do not lie in one plane, so that the motion through the flat state is a curve up to the first state in which they do. Such states occur on some motions, where the spherical triangle degenerates and $t$ turns back. That the motion continues through them over a full cycle was found by continuation for 800 loops (Appendix~\ref{app:loopspace}), and closed states not connected to the flat state are not covered. For $\fa=90^\circ$, the hinge lines 1, 3 and 5 are parallel in the flat state, and the steps hold with $1/t_k$ in place of $t_k$. For $\fa_k\neq90^\circ$, $1/t_k$ is zero at $\pa_k=0$ with the derivative $\sin\alpha_k/(2A_k)\neq0$, so that the closed states near the flat state again form a curve. An outer joint at $90^\circ$, which is Eq.~\ref{eq:zerolink} for $\fa=90^\circ$, has $1/t_k=0$ in all its states. With one, two or three such joints, the other outer joints stay at zero, and the loop moves as a planar linkage with one, two or three degrees of freedom. In terms of the link parameters, the two links at each outer joint have the same length and opposite twists, and the offsets vanish at the outer joints. In our computations, the offsets at the three inner joints add up to zero, which we have not proven. The threefold-symmetric loops of Sec.~\ref{sec:kaleido} are the case $\fa_2=\fa_4=\fa_6$, with one degree of freedom away from the curve $\cot\fa_{\mathrm{o}}=-2\cot\fa_{\mathrm{i}}$, near the flat state by Prop.~\ref{prop:alternate} and along the whole motion by \citet{chen2005threefold}, apart from the bifurcation for twists of $60^\circ$ and $120^\circ$, and three on it. The same steps apply to the two families with local mirrors of Table~\ref{tab:familieshinges}, since the two links at each of their mirror joints are mirror images by definition. Since their flat state is not closed, steps (i) to (iii) have to be applied at a closed state found numerically, in place of the flat state. Near every closed state in which the hinge lines of their other three joints do not lie in one plane, the closed states then form a curve unless two of the $A_k$ are zero. Their mobility therefore holds under the condition that such a closed state exists, which was found numerically only.

\begin{prop}[First-order motion of the flat sheet with three base groups]
\label{prop:cot}
Consider the periodic kagome sheet in the flat in-line state, with the flap hinges locked at the angles ${\fa}_0$, ${\fa}_1$ and ${\fa}_2$ of the three base groups. Among the first-order motions that combine a periodic part, a uniform in-plane strain and a uniform curvature, there is exactly one apart from rigid motions. In it, neighbouring plates turn against each other by $\theta$ about the normal of the sheet, and the sheet takes the curvature $\kappa=(\cot {\fa}_0+\cot {\fa}_1+\cot {\fa}_2)\,\theta/(3\Ledge)$, equal in all directions. Here, $\theta$ is positive when the slits open, and $\kappa$ is positive when the sheet rises towards $\mathbf{n}$, the side opposite to the flaps. A flat first-order motion exists if and only if the three cotangents add up to zero.
\end{prop}
\propfig{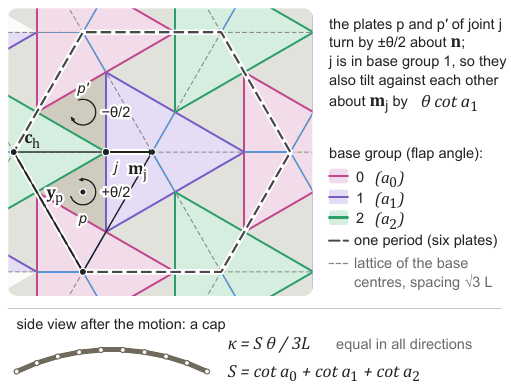}{Prop.~\ref{prop:cot}: a part of the flat kagome sheet with the flaps and flap hinges coloured by base group, and the lattice of the base centres (grey). The dashed hexagon is one period, with six plates. Plate $p$ fills the lattice triangle with the corners $\mathbf{c}_h$ at the centres of its three bases and the centroid $\mathbf{y}_p$. At joint $j$, which lies on a lattice edge parallel to $\mathbf{m}_j$, the plates $p$ and $p'$ turn by $+\theta/2$ and $-\theta/2$ about $\mathbf{n}$. Since $j$ belongs to base group 1, they tilt against each other about $\mathbf{m}_j$ by $\theta\cot\fa_1$. Bottom: the sheet takes up a cap of the curvature $\kappa=S\theta/(3\Ledge)$, equal in all directions.}{fig:propcot2}
\begin{proof}
We use the triangular lattice of the base centres, with the spacing $\sqrt{3}\,\Ledge$ (Fig.~\ref{fig:propcot2}). Plate $p$ belongs to one triangle of this lattice, with the corners $\mathbf{c}_h$ at the centres of the three bases around it and the centroid at its centre $\mathbf{y}_p$. Joint $j$ lies on the edge from the base that holds its flaps to the next base, and $\mathbf{m}_j$ points along this edge into the base that holds the flaps (Eq.~\ref{eq:axis}). Its plates $p$ and $p'$ fill the two triangles on this edge. Their centroids are mirror images in the edge at the distance $\Ledge/2$, so that $\mathbf{y}_{p'}-\mathbf{y}_p$ has the length $\Ledge$ along $\mathbf{n}\times\mathbf{m}_j$, and the corners opposite the edge are $3(\mathbf{y}_{p'}-\mathbf{y}_p)$ apart. To first order, plate $p$ turns at the rate $\omega_p$ about $\mathbf{n}$, its centre moves in the plane at $\mathbf{v}_p$, and its point $\mathbf{x}$ rises at $z_p+\mathbf{q}_p\cdot(\mathbf{x}-\mathbf{y}_p)$, so that its angular velocity is $\omega_p\mathbf{n}+\mathbf{q}_p\times\mathbf{n}$. With the relative rotation parallel to $\cot\fa_k\,\mathbf{m}_j-\mathbf{n}$ (Eq.~\ref{eq:axis}), the conditions at the point $\mathbf{o}_j$ of a joint of the base group $k$ are
\[
\begin{aligned}
\text{(a)}\;& \mathbf{v}_p+\omega_p\,\mathbf{n}\times(\mathbf{o}_j-\mathbf{y}_p)\\
&\quad=\mathbf{v}_{p'}+\omega_{p'}\,\mathbf{n}\times(\mathbf{o}_j-\mathbf{y}_{p'}),\\
\text{(b)}\;& \mathbf{q}_{p'}-\mathbf{q}_p=\cot\fa_k\,(\omega_p-\omega_{p'})\,\mathbf{n}\times\mathbf{m}_j,\\
\text{(c)}\;& z_p+\mathbf{q}_p\cdot(\mathbf{o}_j-\mathbf{y}_p)\\
&\quad=z_{p'}+\mathbf{q}_{p'}\cdot(\mathbf{o}_j-\mathbf{y}_{p'}),
\end{aligned}
\]
where (b) is Eq.~\ref{eq:tilt} written for the slopes. In the ansatz, $\mathbf{v}$ gains a uniform strain and $\mathbf{q}$ a uniform curvature per period, and all other rates are periodic.

Condition (a) contains only the turns and the in-plane velocities. Around a base, the velocity of the joint points changes along plate $p$ by $\omega_p\,\mathbf{n}\times\mathbf{l}_p$, with $\mathbf{l}_p$ its half side, so that $\sum_p\omega_p\,\mathbf{l}_p=\mathbf{0}$. As the three sides are independent apart from adding up to zero, the two plates on each side have the same sum $s$ of turns. The corners of the base are side middles of three neighbouring bases, and the turns close around the base only if $3s=s_1+s_2+s_3$ for their sums. A periodic $s$ takes its largest value at some base. There, $3s=s_1+s_2+s_3$ with none of $s_1$, $s_2$, $s_3$ above $s$ forces $s_1=s_2=s_3=s$ at its three corner bases. Repeating this step from the corner bases reaches every base, since the steps to them add up to zero, and $s$ is constant. Apart from a rigid rotation, this leaves $\omega_p=\pm\theta/2$, positive on the plates around which the base groups 0, 1 and 2 follow each other counter-clockwise. The velocities follow by adding the changes, and the strain takes up the mismatch over a period. A period holds six plates and nine joints. Condition (a) then gives two rows per joint, 18 in all, for 22 unknowns, namely the turn and the two velocity components of each plate and the four entries of the uniform gradient of $\mathbf{v}$. These rows have rank 18. We obtained this rank numerically from the $18\times22$ matrix of the six plates and nine joints of one period, so that this step of the proof rests on a computation. This leaves the two translations, the rotation and this counter-rotation as solutions.

For these turns, (b) is solved by
\[
\mathbf{q}_p=\frac{\theta}{3\Ledge}\Big(S\,\mathbf{y}_p+\sum_{h=1}^{3}\cot\fa_{(h)}\,(\mathbf{c}_h-\mathbf{y}_p)\Big),
\]
with $S=\cot\fa_0+\cot\fa_1+\cot\fa_2$ and $\fa_{(h)}$ the angle of the joint on the edge opposite $\mathbf{c}_h$. For the two plates of a joint, (i) the shared corners carry the same angles, which are set by the colour of their bases, (ii) the opposite corners both carry $\fa_k$, and (iii) each plate carries all three angles. Hence $\mathbf{q}_{p'}-\mathbf{q}_p=\theta\cot\fa_k\,(\mathbf{y}_{p'}-\mathbf{y}_p)/\Ledge$, which is (b) by the geometry of the joint. A second solution differs by one slope on all plates, which is a rigid tilt. Up to a periodic part, the slopes are those of the cap $\tfrac{1}{2}\kappa\lvert\mathbf{x}\rvert^{2}$ with $\kappa=S\theta/(3\Ledge)$, which is equal in all directions, takes the three cotangents with equal weight and vanishes only for $S=0$.

By (c), the height rate changes along an edge $\mathbf{l}$ of plate $p$ by $\mathbf{q}_p\cdot\mathbf{l}$. As the plates and the bases tile the plane, the heights exist if these changes add up to zero around each plate, where the slope is constant, and around each base, for bases of each of the three colours, where they cancel in pairs under the mirror through each side middle. Over a period vector $\boldsymbol{\lambda}$, the slopes grow by $\kappa\boldsymbol{\lambda}$, so the height changes from $\mathbf{o}_j$ to its image by $\kappa\boldsymbol{\lambda}\cdot\mathbf{o}_j+C(\boldsymbol{\lambda})$. Joining two periods shows that $C(\boldsymbol{\lambda})-\tfrac{1}{2}\kappa\lvert\boldsymbol{\lambda}\rvert^{2}$ is linear in $\boldsymbol{\lambda}$, so that the heights are those of the cap plus a rigid tilt and a periodic part, unique up to a translation. A symbolic solver gave the same result for (a) to (c) on a period of six plates and nine joints.
\end{proof}
The motion of Prop.~\ref{prop:cot} turns all plates by the same angle, so that the sheet contracts by one factor everywhere, whereas a cap needs a scale factor that changes from the middle to the rim~\citep{konakovic2016beyond}. The cap is therefore reached only with some strain. Since its Gaussian curvature is $\kappa^{2}$, this mismatch is of second order in $\theta$. On sheets of 30 to 148 rigid plates, the smallest residual of the joint conditions grows with $\theta^{2}$ when Eq.~\ref{eq:cot} is violated and with $\theta^{4}$ when it holds, in line with the residual that \citet{you2012motion} found for tilings of threefold-symmetric loops, so that the computations indicate no exact motion of rigid plates even on this rule.

\begin{prop}[First-order motion of the flat sheet with three direction groups]
\label{prop:dir}
Consider the periodic kagome sheet in the flat in-line state, with the flap hinges locked at the angles $\fa_1$, $\fa_2$ and $\fa_3$ of the three direction groups, so that the two flap hinges of a joint, which lie on one face edge, share its angle. Among the first-order motions that combine a part with the period of the pattern, a uniform in-plane strain and a uniform curvature, there is exactly one apart from rigid motions. In it, neighbouring plates turn against each other by $\theta$ about the normal of the sheet, and the sheet takes the curvature tensor
\begin{equation}
\mathbf{K}=\frac{2\,\theta}{3\,\Ledge}\sum_{k=1}^{3}\cot\fa_k\,\mathbf{e}_k\mathbf{e}_k^{\mathsf{T}} .
\label{eq:kdirprop}
\end{equation}
\end{prop}
\begin{proof}
We use the conditions (a) to (c) of the proof of Prop.~\ref{prop:cot}, with the angle $\fa_k$ of the direction of each joint in (b). A period of the pattern holds one plate $p$ of each orientation and three joints, one of each direction, which join $p$ to the copies of the other plate $p'$ at $\mathbf{y}_p+\boldsymbol{\xi}_k$, with $\boldsymbol{\xi}_k=\Ledge\,\mathbf{n}\times\mathbf{m}_j=\pm\Ledge\,\mathbf{e}_k$. By the threefold symmetry of $p$, $\sum_k\boldsymbol{\xi}_k=\mathbf{0}$ and $\boldsymbol{\xi}_k\cdot\boldsymbol{\xi}_h=-\Ledge^{2}/2$ for $k\neq h$. If $p$ and $p'$ turn alike, (a) at the three joints gives equal velocities and no strain, which is a rigid motion. The in-plane part is therefore the counter-rotation of the auxetic mechanism, with $\omega_p-\omega_{p'}=\theta$ and an isotropic strain. That (a) has no other solution follows from the rank step of Prop.~\ref{prop:cot}, since (a) contains no flap angle and a motion with this period also has the period of six plates, and the count was also checked symbolically and numerically (remark below). Let the slope of a plate at $\mathbf{y}$ be its periodic part plus $\mathbf{K}\mathbf{y}$, and let $\mathbf{w}$ be the difference of the periodic parts of $p'$ and $p$. With $\mu_k=\theta\cot\fa_k/\Ledge$, (b) at the three joints reads
\begin{equation}
\left(\mu_k\,\mathbf{I}-\mathbf{K}\right)\boldsymbol{\xi}_k=\mathbf{w},\qquad k=1,2,3 .
\label{eq:dirproof}
\end{equation}
Their sum gives $\mathbf{w}=\tfrac{1}{3}\sum_k \mu_k\boldsymbol{\xi}_k$. Two of the $\boldsymbol{\xi}_k$ span the plane, so $\mathbf{K}$ is fixed, and the third equation then holds by the sum. The tensor of Eq.~\ref{eq:kdirprop} equals $\tfrac{2}{3\Ledge^{2}}\sum_h \mu_h\boldsymbol{\xi}_h\boldsymbol{\xi}_h^{\mathsf{T}}$ and solves Eq.~\ref{eq:dirproof}, since by $\boldsymbol{\xi}_k\cdot\boldsymbol{\xi}_h=-\Ledge^{2}/2$ it maps $\boldsymbol{\xi}_k$ to $\mu_k\boldsymbol{\xi}_k-\tfrac{1}{3}\sum_h \mu_h\boldsymbol{\xi}_h$. It is symmetric, so the slopes are those of a surface. By (c), the three joints of $p$ give three equations for the height difference of $p$ and $p'$ and for the two height steps per period. Their coefficients $(1,\boldsymbol{\lambda})$, with the lattice vectors $\boldsymbol{\lambda}=\mathbf{0}$, $\boldsymbol{\lambda}_1$, $\boldsymbol{\lambda}_2$ to the three copies of $p'$, are independent, so the heights exist and are unique up to a rigid motion.
\end{proof}
Equation~\ref{eq:kdirprop} is Eq.~\ref{eq:kdir} of Sec.~\ref{sec:direction}, with the factor $2/3$ exactly. The same single motion results with the six-plate period of the base colours, which we checked symbolically, and for periods of up to 72 plates, which we checked numerically for eight settings, among them $90^\circ/90^\circ/90^\circ$. With random angles per joint that repeat with a period of three, four or nine plate pairs, in contrast, the periodic sheet had no motion other than rigid ones in 12 trials. On finite sheets of 24 to 384 plates in the exact in-line state, the zero mode in which all joints turn by the same angle $\theta$ has the curvature of Eq.~\ref{eq:kdirprop} to within $1.5\times10^{-14}$. With two directions at $90^\circ$, as in the cylinder $75^\circ/90^\circ/90^\circ$, a finite sheet has two further zero modes, which are not periodic. In one, the turn at the joints of the tilted direction grows linearly along this direction, so that the curvature of the cylinder changes linearly across it, as Eq.~\ref{eq:kdirprop} gives joint by joint. In the other, only the joints at $90^\circ$ turn, mostly near the boundary, and the sheet stays flat. A direction at $90^\circ$ adds no tilt (Eq.~\ref{eq:tilt}), so that the heights are constrained along the tilted direction only.

\section{Model Parameters}
\label{app:params}
The parameters of the method and of the model are collected in Table~\ref{tab:params}, and those of the solver and of the tests in Table~\ref{tab:solver}, together with the values used in our experiments, so that the runs of Secs.~\ref{sec:program} to~\ref{sec:results} can be reproduced.

\begin{table*}[!tp]
\centering\small
\begin{tabularx}{\textwidth}{@{}L{3.2cm}L{6.2cm}Y@{}}
\toprule
Parameter & Value used & Meaning and range \\
\midrule
Pattern & kagome, three patterns with rods, and Huffman's extruded boxes for the conversion and the in-plane motion only & face elements and bases, star bases, rectangular bases (extruded boxes) \\
Unit of length & $\Ledge=1$ & edge of a face plate (Sec.~\ref{sec:model}) \\
$r$ & $r_{\max}$ & length of the pivot hinge, $(0,r_{\max}]$ \\
$r$ in the figures & $0.85\,r_{\max}$ in the renders of sheets, $r_{\max}$ in Figs.~\ref{fig:family} to~\ref{fig:variants} and in the diagrams & drawing only, so that the openings in the bases of the renders are visible (Sec.~\ref{sec:star}) \\
Side of the flaps & one side, or chosen per loop & sign in Eq.~\ref{eq:d} \\
Scale factor & 1.0 to 1.5 & local opening of the kagome pattern, 1 to 2 \\
Groups & 3 (kagome), 2 (squares and rods, hexagons and rods), 1 (triangles and rods) & flap hinges that share an angle, by base or by direction. Layouts with 1 to 7 groups were tried \\
Flap angles & $10^\circ$ to $170^\circ$ (groups, flaps meet in the flat sheet above $145^\circ$ to $166^\circ$, Sec.~\ref{sec:flip}), $80^\circ$ to $100^\circ$ and $70^\circ$ to $110^\circ$ (local-curvature rule), $33^\circ$ to $124^\circ$ (fitted plates, lowest on the ridge and highest on the dimpled dome) & angle of a group, of a joint or of a flap hinge, $(0^\circ,180^\circ)$, and $(-180^\circ,0^\circ)$ for a flap moved to the other side (Sec.~\ref{sec:flip}) \\
Gain $g$ & set from the range of the flap angles & local-curvature rule, Eq.~\ref{eq:local}. Eq.~\ref{eq:kdir} relates it to the turn by $g=2\Ledge/\theta$, which the runs do not use to set $g$ \\
Targets of the local-curvature rule & bell, two bumps, bump next to a dent, ridge, saddle & heights over the flat sheet \\
Sheets & 96 and 216 plates (flat), about 205 and 358 to 402 plates (fitted) & kagome sheets of the results \\
Further sheets & 30 to 148 plates, 384 plates, 552 plates, about 42 squares & rigid plates (Appendix~\ref{app:props}), size of the sheet (Sec.~\ref{sec:discussion}), fitted cap (Sec.~\ref{sec:fit}), squares and rods (Appendix~\ref{app:extended}) \\
Fold stiffness & 1 locked or actuated, $10^{-7}$ free (soft modes), $10^{-6}$ free (actuated runs) & rotational springs of the model, Eq.~\ref{eq:energy}. Tested from 0.1 to 10 (locked) and from $10^{-7}$ to $10^{-4}$ (free) \\
Bar stiffness & 1, per unit strain & edges of plates and flaps, Eq.~\ref{eq:energy} \\
Model of the runs & bars of plates and flaps, one node per joint at the end of the pivot hinge, $r=r_{\max}$, no contact, no thickness & quasi-static (Sec.~\ref{sec:model}) \\
Set angles & angle in the state in which the sheet is built (in-line or fitted) for locked and free folds, this angle plus the command for the actuated fold & Eq.~\ref{eq:energy} \\
Actuated hinge & pivot hinge nearest the centre of the sheet & one actuator per run \\
\bottomrule
\end{tabularx}
\caption{Parameters of the method and of the model, and the values used in our experiments.}
\label{tab:params}
\end{table*}

\begin{table*}[!tp]
\centering\small
\begin{tabularx}{\textwidth}{@{}L{3.2cm}L{6.2cm}Y@{}}
\toprule
Parameter & Value used & Meaning and range \\
\midrule
Solver & Levenberg--Marquardt, damping from $10^{-6}$, divided by 4 after an accepted and multiplied by 10 after a rejected step, stop at a node step below $10^{-7}\,\Ledge$ or after 30 iterations, no node held & minimum of $E$ at every step of the command \\
Actuation & $\pm30^\circ$ to $\pm80^\circ$, in steps of $2.5^\circ$ to $10^\circ$ & command of the actuated pivot hinge. Classes over $30^\circ$ or $40^\circ$ (Sec.~\ref{sec:model}) \\
Steps of the command & $10^\circ$ (groups, local-curvature rule), $2.5^\circ$ (ridge on 216 plates in Table~\ref{tab:groups}), $5^\circ$ (fitted plates), $2.5^\circ$ (repeated runs, Sec.~\ref{sec:other}) & runs of Table~\ref{tab:groups} repeated with steps of $5^\circ$ and $2.5^\circ$ (Sec.~\ref{sec:resgroups}) \\
Underconstrained & other pivot hinges turn by less than a quarter of the command (root mean square), with $\eps<10^{-3}$ & Sec.~\ref{sec:model} \\
Reverse runs & 15 starts per sheet: three of the nearly flat end state (computed again, rounded to $10^{-4}\,\Ledge$, and projected onto a plane), eight states with random out-of-plane displacements of $10^{-3}\,\Ledge$, and four with a bulge of $\pm0.5$ and $\pm1\,\Ledge$ & Sec.~\ref{sec:drive} \\
Zero mode & eigenvalue of $\mathbf{G}^{\mathsf{T}}\mathbf{G}$ below $10^{-9}$, with $\mathbf{G}$ the first derivatives of the bar strains and the locked hinge angles, which means singular values below about $7\times10^{-6}$ of the largest. On exact sheets, the zero values lie below $10^{-7}$ of the largest and the others above $8\times10^{-6}$ & first-order motion with rigid plates and flaps, locked flap hinges and free pivot hinges, after the six rigid motions (Sec.~\ref{sec:model}) \\
Soft mode & eigenvalue below $10^{-3}$, free folds $10^{-7}$, unit masses & fitted sheets (Sec.~\ref{sec:drive}) \\
Free mode & eigenvalue below $10^{-5}$ ($10^{-12}$ for the extruded boxes) & one loop and further sheets (Appendices~\ref{app:loopspace} to~\ref{app:closing}) \\
Classes & plate strain of $10^{-3}$ and $10^{-2}$ over a run to $30^\circ$ or $40^\circ$, with $\eps$ over all bars of plates and flaps & Eq.~\ref{eq:classes} \\
Test of one loop & values $30^\circ$ to $150^\circ$, 200 draws per grouping of the joints and 6 per grouping of the hinges, turn of $10^\circ$, closure error below $10^{-9}\,\Ledge$, mobile if more than $80\,\%$ of the draws pass, singular values below $10^{-7}$, continuation to a closure error below $10^{-12}\,\Ledge$ & mobile settings of a loop (Sec.~\ref{sec:settings}, Appendix~\ref{app:loopspace}) \\
Contact of one loop & distance $0.02\,\Ledge$, steps of $2.5^\circ$ up to $\pm30^\circ$ & one-sided springs, shapes of the loops only (Appendix~\ref{app:loopspace}) \\
Extruded boxes & patches of 9, 16 and 25 bases, bars and locked folds of stiffness 1, flaps raised in steps of $5^\circ$, free mode below an eigenvalue of $10^{-12}$ & conversion on a base of another kind (Sec.~\ref{sec:boxes}) \\
\bottomrule
\end{tabularx}
\caption{Parameters of the solver, of the runs and of the tests, and the values used in our experiments.}
\label{tab:solver}
\end{table*}

Since the classes of Eq.~\ref{eq:classes} depend on the ratio of the fold stiffnesses, we varied the stiffness of the locked and of the free folds, as summarized in item (iii) of Sec.~\ref{sec:discussion}. With a locked-fold stiffness between 0.1 and 10 and a free-fold stiffness between $10^{-7}$ and $10^{-5}$, the kagome sheet with $50^\circ/130^\circ/90^\circ$ stays below a plate strain of $10^{-3}$, and the sheets that jam stay above $10^{-2}$. At a free-fold stiffness of $10^{-4}$, however, the difference shrinks to a factor of about 2.5. The fitted dome, which has no zero mode, changes its class with the free-fold stiffness. When it opens by $30^\circ$, its plate strain is $1.5\times10^{-4}$ to $3.3\times10^{-4}$ at $10^{-7}$ and $10^{-6}$, $1.8\times10^{-3}$ at $10^{-5}$ and $1.5\times10^{-2}$ at $10^{-4}$. The drift of a locked hinge falls inversely with the locked-fold stiffness and reaches $0.66^\circ$ on the sheet with $50^\circ/130^\circ/90^\circ$ at a locked-fold stiffness of 0.1 and a free-fold stiffness of $10^{-4}$. These stiffnesses are values of the model in the units of Eq.~\ref{eq:energy}.
On the sheets as run, the eigenvalues of $\mathbf{G}^{\mathsf{T}}\mathbf{G}$ counted as zero modes belong to singular values of $\mathbf{G}$ below about $7\times10^{-6}$ of the largest. Rebuilt exactly in the in-line state or in their fitted state, the sheets have these singular values below $10^{-7}$ of the largest and the others above $8\times10^{-6}$, and the recount on the exact sheets agrees.

\paragraph{Fitting of the plates.} Fitted plates start from a design method for auxetic surfaces (Sec.~\ref{sec:fit}). In this method, a conformal map, which can also be computed by boundary first flattening~\citep{sawhney2018bff}, gives a scale factor at every point, between 1 and 2 for the kagome pattern, which the pattern provides by its local opening. A projection-based solver~\citep{bouaziz2012shapeup} keeps the corners of the plates close to the surface and the plates at their size. The second solver, which makes the plates rigid, is a Levenberg--Marquardt method for Eq.~\ref{eq:rigid} in which the weight of the surface is lowered in four stages. On a spherical cap with 552 plates, the same step, run with the pull towards the placed corners alone and its weight lowered in two stages, reduces the error of the edge lengths from $1.2\,\%$ to $4.5\times10^{-9}$, while the corners move by at most $0.17\,\Ledge$.

\paragraph{Model of the runs.} In the model of Sec.~\ref{sec:model}, every joint has one more node, at the end of its pivot hinge of length $r_{\max}$, joined by bars to the joint and to the far ends of its flap hinges. We solve it quasi-statically, and at every step of the command, we minimize $E$ with a Levenberg--Marquardt method, without a held node or a perturbation (stop criterion and steps in Table~\ref{tab:solver}). We checked the iterations in the runs of the sheet with $50^\circ/130^\circ/90^\circ$, in steps of $10^\circ$ and $2.5^\circ$, and of the fitted dome, in steps of $5^\circ$. The solver took 4 to 6 and 9 to 22 iterations per step, below the limit of 30, and ended on the step criterion. In the runs of Table~\ref{tab:groups}, the reported states are at equilibrium by the gradient of the energy, also where a step ended before the step criterion was met.

\paragraph{Estimate of the forces at one joint.} The estimate in the Outlook comes from a model of one kagome joint in its widest opening, with a pivot angle of $60^\circ$, which is separate from the model of the runs. Two plates of edge $\Ledge$ and thickness $0.01\,\Ledge$ are joined either by a bridge, a neck whose width $w$ equals its length, or by the flap joint, with flaps of length $r_{\max}$, locked flap hinges and a free pivot hinge. Plates, flaps and bridge are flat shell elements of an elastic, perfectly plastic material whose yield stress is $10^{-3}$ of its modulus. The far corners of one plate are held, and those of the other plate are moved without a turn, in the plane along the line through the joint or out of the plane. The force of a joint is the plateau of the reaction. In units of the yield stress times $\Ledge$ times the thickness, a bridge carried $w/\Ledge$ in the plane, that is, $0.010$ to $0.030$ for a width of one to three thicknesses, and $3.0\times10^{-5}$ to $8.9\times10^{-5}$ out of the plane. The flap joint carried at least $0.058$ in the plane and $0.0195$ out of the plane, and $0.044$, $0.035$ and $0.028$ in the plane after a tear of $0.02$, $0.05$ and $0.1\,\Ledge$ along the pivot hinge. The point at which the three hinge lines meet is resolved down to the thickness of the sheet, below which a shell model does not hold. Since the model has no fracture and the grips also hold the turn of the plates, the values serve to compare the two joints only.

\section{The Space of the Flap Angles of One Loop}
\label{app:loopspace}
This appendix places the loop among known overconstrained loops and gives the enumeration of the flap angles of one loop, the shape and range of its motion and its modes in the elastic model, on which Secs.~\ref{sec:kaleido} to~\ref{sec:jointlaw} rest.

\paragraph{Overconstrained loops.} Apart from cases with coinciding hinges, a loop of four hinges that moves is planar, spherical or the linkage of \citet{bennett1903new}, as summarized by \citet{li2018survey}, and an origami vertex of four creases is a spherical one~\citep{chen2015origami}. \citet{goldberg1943new} joined two Bennett linkages into a mobile loop of five hinges. Mobile loops of six hinges include the linkages of Bricard~\citep{bricard1897memoire,bricard1927lecons}, with the threefold-symmetric one among them~\citep{chen2005threefold}, the loops built from Bennett linkages by \citet{goldberg1943new}, \citet{waldron1968hybrid} and \citet{wohlhart1991merging} and compared by \citet{baker1993comparative}, the partially symmetric linkage of \citet{wohlhart1987new}, and the linkages of \citet{dietmaier1995new} and \citet{sarrus1853note}. \citet{mavroidis1995new} found further overconstrained mechanisms. Rings of seven or more identical links can also move with one degree of freedom~\citep{schonke2019everting}, and thick-panel origami replaces the spherical loops at the creases by panels joined by offset folds~\citep{chen2015origami}. However, apart from the origami vertex and the kaleidocycles folded from paper~\citep{schattschneider1977kaleidocycles}, the links of these works are bars or thick panels and are not made from one flat sheet.

\paragraph{Mobility of hinged structures.} Counting constraints against freedoms goes back to Maxwell~\citep{maxwell1864calculation}, with the extension to mechanisms and states of self-stress by \citet{calladine1978maxwell} and \citet{pellegrino1986matrix}. The kagome lattice is a known boundary case of this count~\citep{guest2003determinacy,kane2014topological}. For folded sheets, bar-and-hinge models replace every panel by bars and every fold by a rotational spring~\citep{filipov2017barhinge,liu2017merlin,ghassaei2018fast}, and the elastic model of Sec.~\ref{sec:model} is of this kind.

\paragraph{Method.} The loop is modelled as six rigid links connected by six hinge lines (Sec.~\ref{sec:kaleido}). For a given setting of the twelve flap angles, the closure of this chain is solved for the six pivot angles, starting from the flat loop in the in-line state and, if this fails, from two further openings. At a closed state, any combination of hinge rates that keeps the chain closed is a first-order motion. Here, their number is the number of singular values of the $6\times6$ matrix of the hinge lines below $10^{-7}$, and the smallest singular value is used as a measure of stiffness. Since a first-order motion need not continue, the loop is then turned in one step along the motion of the smallest singular value, until the pivot hinge that turns most has turned by $10^\circ$, and closed again with the other five pivot hinges free. A draw of the values passes if the closure error after this turn is below $10^{-9}\,\Ledge$, and a grouping counts as mobile if more than $80\,\%$ of its draws that close pass. For each grouping of the six joints, we tested 200 draws of values between $30^\circ$ and $150^\circ$, and for each grouping of the twelve hinges 6 draws.

\paragraph{Continuation of the motion.} Since the test of $10^\circ$ checks the closure only at the end of one step, we also followed the motion by pseudo-arclength continuation in the six pivot angles, with a Newton corrector and a step accepted only for a closure error below $10^{-12}\,\Ledge$, in both senses until the path returned to its start or stopped. For 400 loops with only the inner and 400 with only the outer joints alike, with flap angles between $30^\circ$ and $150^\circ$, every path returned to its starting state. Along these paths, exactly one singular value of the six hinge screws stayed zero, the second did not fall below $3.6\times10^{-3}$, and the largest turn of a pivot hinge exceeded $240^\circ$. Of 400 loops with six random angles and 100 with twelve random angles, in contrast, none moved, and the largest turn was $0.011^\circ$. The turns of the six hinges show no symmetry, whereas the three pivot axes of the joints that share one angle meet in one point in every state of the motion, to within $1.4\times10^{-6}\,\Ledge$, as Prop.~\ref{prop:alternate} states. These paths are for the hinge lines alone, without contact, so that turns of this size are not reached in a sheet.

\begin{table}[!htp]
\centering\small
\setlength{\tabcolsep}{4pt}
\begin{tabular}{@{}lrrrrr@{}}
\toprule
Values & Groupings & Mobile & \begin{tabular}[b]{@{}r@{}}First-order\\ only\end{tabular} & Rigid & Other \\
\midrule
\multicolumn{6}{@{}l}{\emph{One angle per joint}} \\
1 & 1 & 1 & 0 & 0 & 0 \\
2 & 31 & 19 & 12 & 0 & 0 \\
3 & 90 & 24 & 66 & 0 & 0 \\
4 & 65 & 5 & 60 & 0 & 0 \\
5 & 15 & 0 & 15 & 0 & 0 \\
6 & 1 & 0 & 1 & 0 & 0 \\
\addlinespace
\multicolumn{6}{@{}l}{\emph{One angle per flap hinge}} \\
1 & 1 & 1 & 0 & 0 & 0 \\
2 & 2047 & 115 & 12 & 1919 & 1 \\
3 & $86\,526$ & 414 & 66 & $86\,029$ & 17 \\
4 (random) & $20\,000$ & 14 & 1 & $19\,985$ & 0 \\
\bottomrule
\end{tabular}
\caption{Groupings of the flap angles of one loop by the number of values. Mobile: more than $80\,\%$ of the draws of the values passed the test of $10^\circ$. First-order only: a first-order motion that does not continue. Rigid: no first-order motion. Other: with two values, one grouping that was rigid for some draws and had a first-order motion for others, and with three values, three such groupings and 14 groupings in which no draw closed from the flat starts. Each row adds up to its number of groupings. For four values, $20\,000$ groupings were drawn at random.}
\label{tab:groupings}
\end{table}

\paragraph{Groupings.} With this method, every grouping of the flap angles into sets with one value was tested, and Table~\ref{tab:groupings} sorts the groupings by the number of values. With one angle per joint, every grouping has a first-order motion, and 49 of the 203 groupings are mobile. In these 49, 9793 of the 9800 draws passed the test of $10^\circ$, and the other seven, whose second singular value at the flat state was $0.04$ to $0.08$, also proved mobile when their hinge lines were followed by continuation without contact. In the remaining 154 groupings, only 5 of the $30\,800$ draws passed. Each of these five lies within $0.03^\circ$ of a setting of Eq.~\ref{eq:rule}, and followed further, these loops stop after $0.6^\circ$ to $2.5^\circ$.
If a member of a group may also take the supplement of the angle of its group, there are 1539 groupings, tested with 100 draws each, and 185 of them are mobile. These are exactly the groupings that fulfil Eq.~\ref{eq:rule} when a supplement counts as a value of its own, which shows that a supplement cannot stand in for the angle of its group. With its own angle on every flap hinge, no setting had a first-order motion in two samples of $200\,000$, one with angles between $30^\circ$ and $150^\circ$ and one between $70^\circ$ and $110^\circ$, of which $84\,\%$ and $81\,\%$ closed. With one angle per flap hinge, the enumeration is complete up to three values, and every grouping in which the loop has only a first-order motion has one angle per joint. Of the 530 mobile groupings with up to three values, all six draws passed in 526, and in each of the other four, one draw did not close from the flat starts or did not pass. In 14 groupings with three values, no draw closed from the flat starts.

\paragraph{Families and the angle of $90^\circ$.} Since a loop with its own angle on every flap hinge is in general rigid, we grouped the twelve hinges into at most three values. Of these $88\,574$ groupings, 530 are mobile, and they belong to five families with six free values each, which reduce to Eq.~\ref{eq:rule} for one angle per joint. In three of them, one for each pair of opposite joints $k$ and $k+3$, the angles are mirrored through these joints. The flap hinge on the plate after joint $k+j$ and the flap hinge on the plate before joint $k-j$ then share one angle. These three families form one row of Table~\ref{tab:familieshinges}. In our computations, the closed loop is then mirror symmetric, and the pivot hinges of the two joints lie in the mirror plane. In the other two families, every inner joint, or every outer joint, is a local mirror. Its two flap hinges share one angle, and the two flap hinges next to it, one on each of its plates, share another. In 3000 random settings of each family, the loop closed from a flat start in at least $99.8\,\%$ (2995 of 3000). In the family with local mirrors at the outer joints, $99.67\,\%$ of all settings passed the test of $10^\circ$, and all nine closed settings of the five families that did not pass it are mobile when followed by continuation.
\citet{li2015technique} give the conditions on the link parameters of the line-symmetric, plane-symmetric and orthogonal Bricard linkages and of further 6R linkages, \citet{li2013angle} classify the 6R linkages whose opposite joints turn by equal angles, and \citet{hegedus2013bonds,hegedus2015bonds} analyse 6R linkages by their bonds. However, these works do not give a family that contains the loops with one angle on alternate joints in general. The families of these works contain the threefold-symmetric case~\citep{chen2005threefold} and, for twists of $90^\circ$ and zero offsets, the orthogonal Bricard linkage~\citep{li2015technique}.
At the special angle of $90^\circ$, with one angle per joint, the loop has three first-order motions if all six joints are at $90^\circ$, two if five joints are at $90^\circ$ or if four are and the other two lie opposite each other, and one otherwise, apart from special relations. With one angle on the inner and one on the outer joints, the three first-order motions occur on the whole curve of Sec.~\ref{sec:kaleido}, for example at $60^\circ/139.1^\circ$, and not only at $90^\circ/90^\circ$ (Fig.~\ref{fig:loopplane}, right). On this curve, the two hinge lines of each plate meet, and the motion with three degrees of freedom of Prop.~\ref{prop:alternate} was also followed numerically for $60^\circ/139.1^\circ$.

\begin{table}[!htp]
\centering\small
\begin{tabular}{@{}lcc@{}}
\toprule
Setting of the flap angles & Values & Groupings \\
\midrule
Mirrored through two opposite joints & 6 & 362 \\
Local mirror at every inner joint & 6 & 122 \\
Local mirror at every outer joint & 6 & 122 \\
Any of these three & & 530 of $88\,574$ \\
\bottomrule
\end{tabular}
\caption{One loop with locked flap hinges and one angle per flap hinge, with up to three values: the settings of its flap angles in which it is mobile, as in Table~\ref{tab:families}. Values: number of free values of the setting. Groupings: number of groupings of the angles into sets with one value that fulfil the setting. A grouping can fulfil several settings. The five families with one angle per flap hinge (Sec.~\ref{sec:settings}) split into the three rows as $3+1+1$: three mirrored families, one for each pair of opposite joints, and the two families with local mirrors. A grouping is counted if more than $80\,\%$ of its random draws of the values (200 per grouping of the joints, 6 per grouping of the hinges) passed the test of Sec.~\ref{sec:settings}. In every counted grouping, at least 197 of 200, or 5 of 6, draws passed. Not counted are four groupings of the hinges that were rigid for some draws and had a first-order motion for others, and 14 groupings with three values in which no draw closed from the flat starts.}
\label{tab:familieshinges}
\end{table}

\paragraph{Relation to linkages built from Bennett linkages.} For a plate with the joint points $\mathbf{o}_1$ and $\mathbf{o}_2$, the normal $\mathbf{n}$, the outward normals $\mathbf{m}_1$ and $\mathbf{m}_2$ of its two edges and the locked angles $\fa_1$ and $\fa_2$, Eq.~\ref{eq:axis} gives the twist $\alpha$ of Prop.~\ref{prop:twist} and the length $A$ of the link, the distance between its two pivot hinges, from
\begin{equation}
\begin{aligned}
A\sin\alpha=\bigl\lvert&\cos\fa_1\sin\fa_2\,(\mathbf{o}_2-\mathbf{o}_1)\cdot(\mathbf{n}\times\mathbf{m}_1)\\
&-\sin\fa_1\cos\fa_2\,(\mathbf{o}_2-\mathbf{o}_1)\cdot(\mathbf{n}\times\mathbf{m}_2)\bigr\rvert .
\end{aligned}
\label{eq:linklength}
\end{equation}
A plate can therefore have a nonzero length and a nonzero twist at the same time. A joint carries a \emph{Bennett pair} if the offset on its hinge is zero and its two links share the ratio $\lvert A/\sin\alpha\rvert$, which is the condition on two neighbouring links of a Bennett linkage~\citep{bennett1903new,hegedus2013bonds}. In samples of the enumeration, the loops have Bennett pairs exactly at the joints at which their two links are mirror images, three in each of 798 loops with the inner or the outer joints alike or with local mirrors, six in each of 200 threefold-symmetric loops, and two in each of 300 loops mirrored through two opposite joints. None of 200 rigid loops with six random angles has one. No loop is the hybrid linkage of \citet{waldron1968hybrid}, which needs Bennett pairs at two opposite joints whose Bennett linkages share their fourth hinge, or a 6R linkage of two degrees of freedom made of two Bennett linkages~\citep{guerreiro2021classification}, which needs zero offsets and one signed ratio $A/\sin\alpha$ for all links, after the hinge lines are directed suitably. The threefold-symmetric loops share the magnitude of this ratio but not its sign. The double Goldberg linkage of \citet{wohlhart1991merging} and the 6R linkages of \citet{goldberg1943new} were not compared with these loops.
Conversely, the flap angles of a sheet can be taken from a known linkage. A plane that crosses all hinge lines of a closed linkage gives the joint points and flap angles of a flat sheet, which is a valid pattern when its plates and flaps fit in the plane without overlap. Made in this way from a Bennett linkage~\citep{li2018survey}, a sheet of four plates with flap angles between $40^\circ$ and $133^\circ$ moved with one degree of freedom in a rigid model of its hinge lines, and one of its hinges turned through a range of $173^\circ$. A sheet of five plates made from a Goldberg linkage of five hinges moved in the same way (Table~\ref{tab:bennett}). Contact between plates and flaps during these motions was not tested.

\begin{table}[!htp]
\centering\small
\setlength{\tabcolsep}{4pt}
\begin{tabularx}{\columnwidth}{@{}Y L{2.3cm} L{2.75cm}@{}}
\toprule
 & Bennett 4R & Goldberg 5R \\
\midrule
Flap angles & $40.2^\circ$, $132.0^\circ$, $43.2^\circ$, $132.6^\circ$ & $118.4^\circ$, $38.0^\circ$, $155.7^\circ$, $133.0^\circ$, $27.9^\circ$ \\
States followed & 601 & 601 \\
Zero singular values in every state & 1 & 1 \\
Largest closure error & $8.9\times10^{-14}$ & $9.2\times10^{-14}$ \\
Smallest nonzero singular value & $0.97$ & $0.42$ \\
Largest range of a hinge & $173^\circ$ & $182^\circ$ \\
\addlinespace
\multicolumn{3}{@{}l}{\emph{One flap angle changed by $+2^\circ$}} \\
Smallest singular value, flat & $(1.4$ to $1.5)\times10^{-2}$ & $5.6\times10^{-3}$ to $1.5\times10^{-2}$ \\
Closure error after 10 steps & $(1.7$ to $1.9)\times10^{-3}$ & $5.7\times10^{-4}$ to $1.5\times10^{-3}$ \\
\bottomrule
\end{tabularx}
\caption{Sheets of four and of five plates cut from a Bennett linkage (4R) and from a Goldberg linkage of five hinges (5R), in a rigid model of their hinge lines, in which contact is not modelled. Flap angles: one per joint, shared by its two flap hinges. States: followed from the flat sheet in both senses by pseudo-arclength continuation, 300 steps each way of $0.01$ rad of arclength in the space of the pivot angles, with the flat state counted once. Range of a hinge: its turn over both senses together, $70^\circ$ in one sense and $103^\circ$ in the other (4R), and $109^\circ$ and $73^\circ$ (5R). Singular values: of the matrix of the hinge screws (Eq.~\ref{eq:screw}), with moments about the centroid divided by the mean side, the smallest nonzero one taken over all states. Closure error: norm of the residual rotation (rad) and translation (in units of a link of length 1). Control: the same sheet with one flap angle changed by $+2^\circ$, with ranges over the runs.}
\label{tab:bennett}
\end{table}

\begin{figure*}[!tp]
\centering
\includegraphics[width=\textwidth]{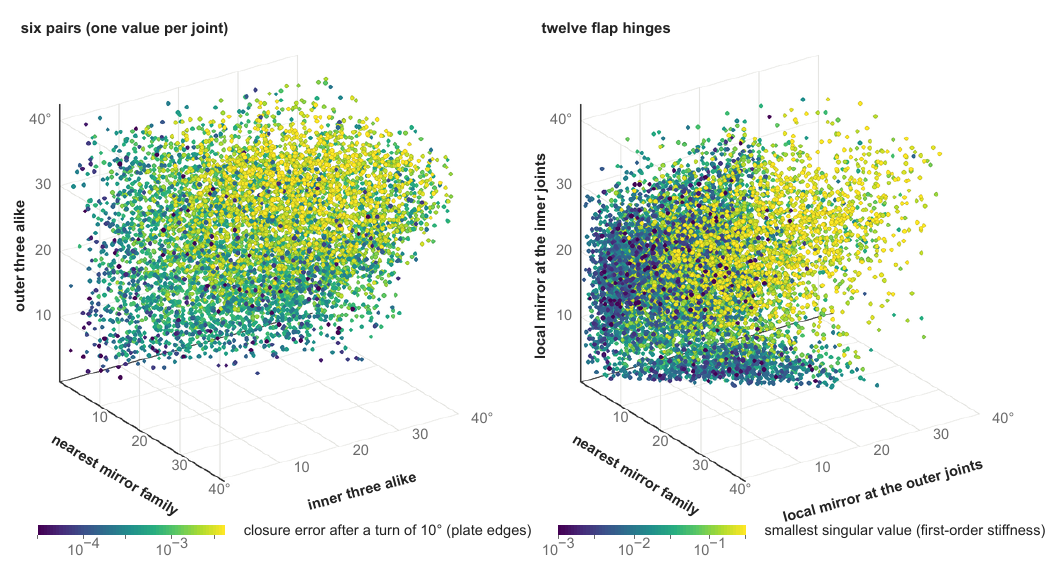}
\caption{The space of the flap angles of one loop, shown by the distances of a setting to the three kinds of families in which the loop is mobile (root mean square over the hinges, in degrees). A setting at zero distance from one kind lies on a coordinate plane of the plot and is mobile. Left: 9000 of a separate sample of $200\,000$ random settings with one angle per joint, coloured by the closure error after a turn of $10^\circ$. Right: 9000 settings with one angle per flap hinge at graded distances from the families, coloured by the smallest singular value of the hinge lines. In both panels the colour scale is logarithmic, and dark colours mark low values, that is, soft settings on the right.}
\label{fig:loopspace}
\end{figure*}

\begin{figure*}[!tp]
\centering
\includegraphics[width=\textwidth,height=0.87\textheight,keepaspectratio]{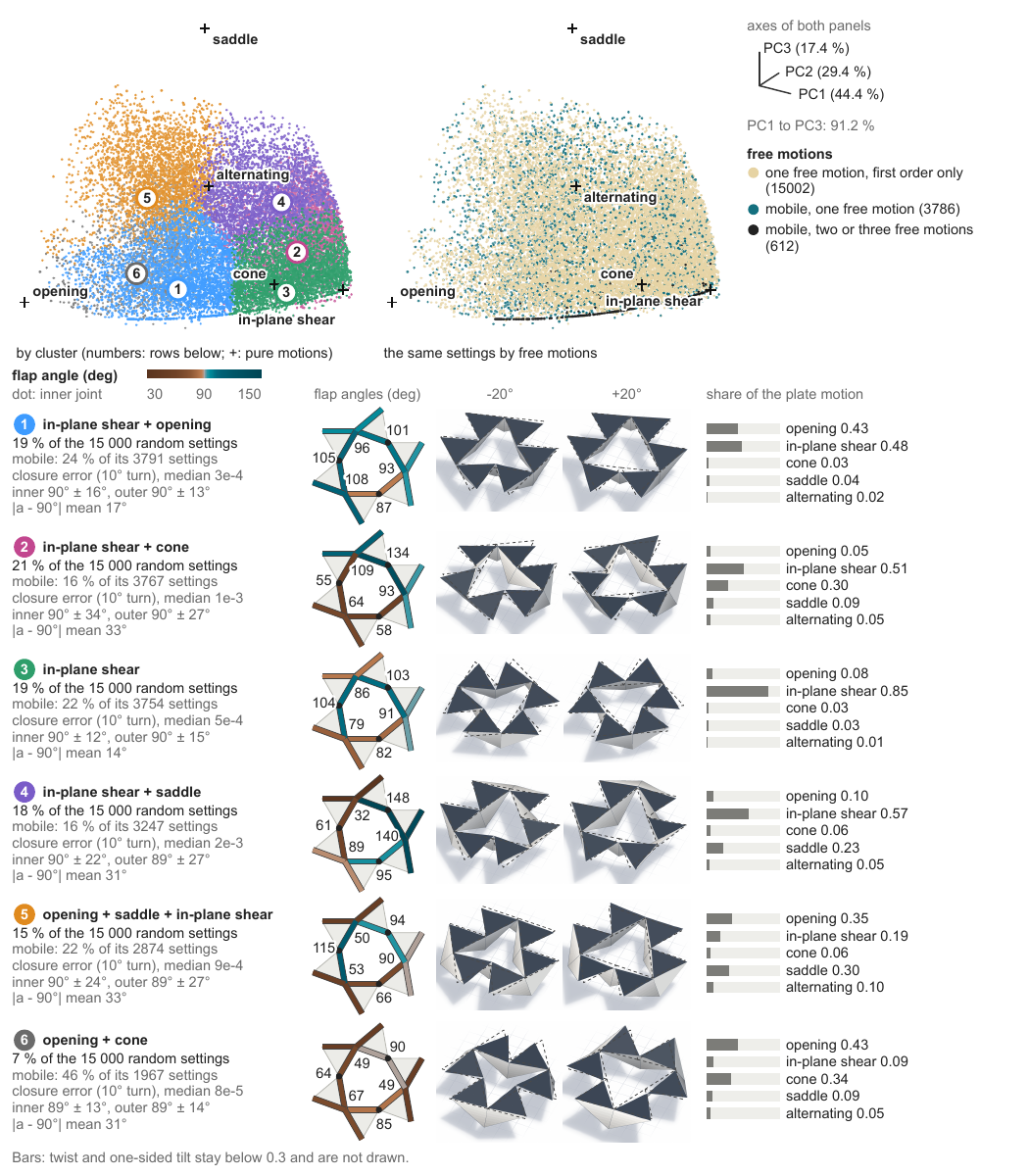}
\caption{Clusters of the settings of one loop with one flap angle per joint, 19\,400 settings ($15\,000$ random). Axes: the first three principal components of the shares of the plate motion. Top: the settings coloured by k-means cluster (left) and by their free motions (right). Rows: for each cluster, a loop near its centre as a map of its flap angles, two states of its softest motion ($\pm20^\circ$) and its shares of the plate motion.}
\label{fig:loopclusters}
\end{figure*}

\paragraph{Linkages in the loops of a programmed sheet.} For Sec.~\ref{sec:linktypes}, every interior loop of a sheet was classified by the twelve flap angles of its design. A loop is threefold-symmetric, mirrored through two opposite joints or has its inner or its outer joints alike if its angles fulfil one of the mobile settings of Tables~\ref{tab:families} and~\ref{tab:familieshinges} to within $10^{-3}$ degrees. Every loop was also tested as in Table~\ref{tab:groupings}, with a first-order motion counted for a singular value below $10^{-7}$ and the turn of $10^\circ$. With groups and with the local-curvature rule, every loop has one angle per joint, so that the flat in-line loop is closed and has a first-order motion for any angles, and the test runs at this state. All loops of a mobile setting then pass the turn of $10^\circ$, and all others have a first-order motion only. With its own angle on every flap hinge, a loop is not closed in the flat state, since the two flaps of a joint then give two different pivot hinge lines. The test then runs at a closed state found from a flat start, where the loop has in general no first-order motion, which is the class rigid of Table~\ref{tab:groupings}. On the fitted dome and saddle, whose angles are given to $10^{-4}$ degrees, the loops of a mobile setting lie on mirror lines of the target through its centre, one line on the saddle and three on the dome. With the angles of each mirrored pair made equal, which changes them by at most $5\times10^{-4}$ degrees, all of them pass the turn of $10^\circ$. None of the other loops has a first-order motion, at the fitted state or, for those that close from a flat start, at that closed state, so that they are rigid. Table~\ref{tab:linktypes} gives the counts.

\paragraph{Stiffness near a family.} Between the families, we use the smallest singular value of the hinge lines as a measure of stiffness. A loop whose angles lie close to one of the families is soft, although it is not mobile. For settings at a root-mean-square distance $\Delta$ from the nearest family, in degrees, the smallest singular value is about $0.02\,\Delta^{0.76}$ in our sample (Fig.~\ref{fig:loopspace}). For example, if one hinge of a setting in a family is changed by $1^\circ$, the smallest singular value is $7\times10^{-3}$ in the median, compared with $0.18$ for random settings. Grouped by the shares of their plate motion, the settings with one angle per joint fall into six clusters of mixed in-plane shear, opening, cone and saddle, and the clusters seem to be regions of one cloud rather than separate groups (Fig.~\ref{fig:loopclusters}).

\begin{figure*}[!tp]
\centering
\includegraphics[width=\textwidth]{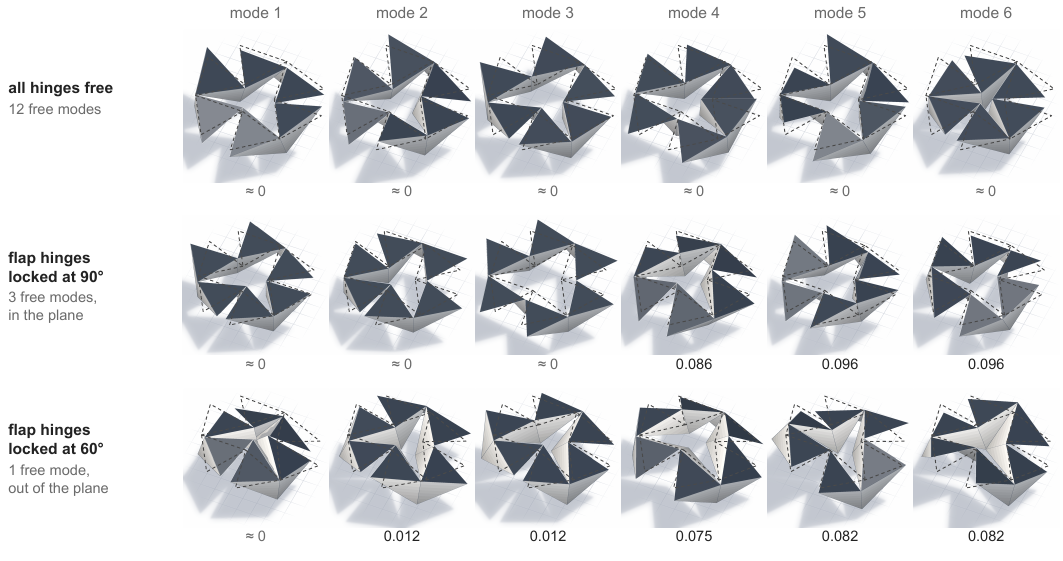}
\caption{The six lowest modes of one loop in the elastic model, after the six rigid motions, for three settings of its hinges, namely all hinges free and the flap hinges locked at $90^\circ$ and at $60^\circ$. Each row gives its number of free modes, that is, of eigenvalues below $10^{-5}$, and below each mode is its eigenvalue in units of the bar stiffness, printed as $\approx0$ for a free mode. Dashed: the undeformed plates. At $60^\circ$, the one free mode is the motion of the threefold-symmetric Bricard linkage with a twist of $51.3^\circ$ (Sec.~\ref{sec:kaleido}).}
\label{fig:modes}
\end{figure*}

\paragraph{Shape of the motion.} At the flat in-line state, the first-order motion of a loop with one angle on its inner joints and one on its outer joints has two parts. The plates turn in the plane, as in the auxetic mechanism. At the same time, every plate tilts against the plane. For the 3721 pairs of angles on a grid of $2^\circ$ between $30^\circ$ and $150^\circ$, a fit of this tilt to $\cot\fa_{\mathrm{i}}+\cot\fa_{\mathrm{o}}$ gives the factor $0.5000$ with $R^{2}=1.00000$, and the tilt follows Eq.~\ref{eq:cone} of Sec.~\ref{sec:jointlaw} to within $10^{-3}$ (Fig.~\ref{fig:loopplane}). It does not follow this form at other openings of the loop. When the two angles lie on opposite sides of $90^\circ$, their cotangents partly cancel. The cone is then small, and the plates tilt up and down in turn instead (Fig.~\ref{fig:loopplane}, middle).

\paragraph{Range of the motion.} Let $\mathbf{E}_{\mathrm{i}}$ and $\mathbf{E}_{\mathrm{o}}$ be the rotations by $\pa_{\mathrm{i}}$ about $-\mathbf{d}_{\mathrm{i}}$ and by $\pa_{\mathrm{o}}$ about $\mathbf{d}_{\mathrm{o}}$, for an inner hinge line $\mathbf{d}_{\mathrm{i}}$ and the next outer one $\mathbf{d}_{\mathrm{o}}$ of the flat in-line loop (Eq.~\ref{eq:axis}), so that a negative angle closes the slit at both, and $\mathbf{R}$ the turn by $120^\circ$ about the axis of the loop. By the threefold symmetry and $\mathbf{R}^{3}=\mathbf{I}$, Eq.~\ref{eq:closure} becomes $(\mathbf{E}_{\mathrm{i}}\mathbf{E}_{\mathrm{o}}\mathbf{R})^{3}=\mathbf{I}$, so that on the branch through the flat loop the rotation part of $\mathbf{E}_{\mathrm{i}}\mathbf{E}_{\mathrm{o}}\mathbf{R}$ is again a turn by $120^\circ$, and twice the scalar part of its quaternion equals $2\cos60^\circ=1$. Written out, this is Eq.~\ref{eq:loopclosure}, in which the 1 on the right-hand side stands for the turn by $120^\circ$. It is the closure equation of \citet{chen2005threefold}, their Eq.~(8), with their joint angles shifted by their values in the flat in-line loop and, at the inner joints, reversed in sense. Here, $Q=\cos\alpha-\tfrac{3}{2}\cos\fa_{\mathrm{i}}\cos\fa_{\mathrm{o}}$ collects $\mathbf{d}_{\mathrm{i}}\cdot\mathbf{d}_{\mathrm{o}}=\cos\alpha$ (Eq.~\ref{eq:twist}) and the component $-\tfrac{\sqrt{3}}{2}\cos\fa_{\mathrm{i}}\cos\fa_{\mathrm{o}}$ of $\mathbf{d}_{\mathrm{i}}\times\mathbf{d}_{\mathrm{o}}$ along the axis, while the terms in $\sqrt{3}\sin\fa$ come from the components of the two hinge lines along the axis.
Closure also requires the translation of this screw along its axis to vanish, which follows from the mirror symmetry of the loop. The reflection of Prop.~\ref{prop:sym} in the plane through the axis and the inner hinge line keeps this line, reverses the sense of $\mathbf{E}_{\mathrm{i}}$ and of $\mathbf{R}$, and maps the outer hinge line onto its image under $\mathbf{R}^{-1}$, so that it maps $\mathbf{E}_{\mathrm{i}}\mathbf{E}_{\mathrm{o}}\mathbf{R}$ to a screw congruent to its inverse. A reflection reverses the pitch of a screw, whereas the inverse and a congruent screw keep it, so the pitch is zero for all pivot angles.
Since Eq.~\ref{eq:loopclosure} is linear in the sine and the cosine of $\pa_{\mathrm{o}}/2$, it can be solved for the outer pivot angle in closed form, which gives the range of the motion of a loop with the angles $\fa_{\mathrm{i}}$ and $\fa_{\mathrm{o}}$. With $U=\cos\tfrac{\pa_{\mathrm{i}}}{2}-\sqrt{3}\sin\fa_{\mathrm{i}}\sin\tfrac{\pa_{\mathrm{i}}}{2}$ and $V=Q\sin\tfrac{\pa_{\mathrm{i}}}{2}+\sqrt{3}\sin\fa_{\mathrm{o}}\cos\tfrac{\pa_{\mathrm{i}}}{2}$, this gives
\begin{equation}
\pa_{\mathrm{o}}=2\Bigl[\operatorname{atan2}(V,U)\pm\arccos\bigl(1/\sqrt{U^{2}+V^{2}}\bigr)\Bigr],
\label{eq:outerpivot}
\end{equation}
which is real as long as $U^{2}+V^{2}\ge1$. A simpler form of the range follows from the closure equation of \citet{chen2005threefold}, which is linear in the cosine and the sine of one of their joint angles. With their inner joint angle, denoted $\eta$ here, $\eta=\eta^{0}-\pa_{\mathrm{i}}$, where $\eta^{0}$ is its value in the flat in-line loop, a real outer angle exists exactly when $\cos\eta\ge-(1+2\cos^{2}\alpha)/(2\sin^{2}\alpha)$, which follows from their equation. The inner pivot angle therefore lies within $\arccos[-(1+2\cos^{2}\alpha)/(2\sin^{2}\alpha)]$ of $\eta^{0}$, and at the ends of this interval it turns back while the loop keeps turning. The bound is below $-1$, so that the motion passes through every inner pivot angle, exactly when $\lvert\cos\alpha\rvert>\tfrac{1}{2}$, that is, for a twist below $60^\circ$ or above $120^\circ$. This is the bound that \citet{chen2005threefold} found from the paths of their closure equation and from models. With Eq.~\ref{eq:twist}, it reads
\begin{equation}
\begin{aligned}
&\sin^{2}\fa_{\mathrm{i}}+\sin^{2}\fa_{\mathrm{o}}-5\sin^{2}\fa_{\mathrm{i}}\sin^{2}\fa_{\mathrm{o}}\\
&\quad+4\sin\fa_{\mathrm{i}}\sin\fa_{\mathrm{o}}\cos\fa_{\mathrm{i}}\cos\fa_{\mathrm{o}}<0,
\end{aligned}
\label{eq:fullturn}
\end{equation}
whose left side equals $1-4\cos^{2}\alpha$. For the kaleidocycle with $\fa_{\mathrm{i}}=\fa_{\mathrm{o}}=35.3^\circ$, the left side is $1$, $\eta^{0}=-90^\circ$ and the interval is $-210^\circ\le\pa_{\mathrm{i}}\le30^\circ$, and for $45^\circ/45^\circ$ it is $0.75$, $\eta^{0}=-78.5^\circ$ and the interval $-205.3^\circ\le\pa_{\mathrm{i}}\le48.4^\circ$. In the boundary case of equality, $\alpha=60^\circ$, which for equal angles occurs at $\arctan\sqrt{2}=54.7^\circ$, the two branches of Eq.~\ref{eq:outerpivot} touch at one inner pivot angle, $109.5^\circ$ at $54.7^\circ/54.7^\circ$. This is the most compact state, in which the motion bifurcates~\citep{chen2005threefold}. For $60^\circ/60^\circ$, $50^\circ/130^\circ$, $70^\circ/110^\circ$ and $60^\circ/80^\circ$, the left side is negative, and the inner pivot angle runs through all $360^\circ$. On these loops, the motion passes the state in which all links cross the axis of the loop, where \citet{chen2005threefold} found their models made of bars to be blocked. In our computations, Eq.~\ref{eq:loopclosure} holds on 410 numerically closed states to $5.5\times10^{-10}$, and the six links have equal lengths and zero offsets to within $10^{-11}\,\Ledge$ at seven pairs of angles. The angles from Eq.~\ref{eq:outerpivot} close the whole chain, its translation included, to $4\times10^{-15}\,\Ledge$, and Eq.~\ref{eq:fullturn} agrees with a scan over the inner angle in 3000 of 3000 random settings. This range holds for the hinge lines alone, without the contact between plates and flaps that stops some loops earlier in the runs below. In the terms of \citet{chen2005threefold}, the plates and flaps are a form of the linkage whose bodies are not the common normals of the hinges, and as in their models, these bodies can stop a motion that the hinge lines allow.

\paragraph{Shapes with contact.} To obtain the shapes of the mobile loops, we actuated $15\,000$ settings of the three cases with one angle per joint in the bar-and-hinge model of Sec.~\ref{sec:model}. Here, the pivot hinge that turns most was actuated to $-30^\circ$ and to $+30^\circ$ in steps of $2.5^\circ$. Unlike the actuated runs of the main text, these runs include contact. In them, every corner is kept at a distance of at least $0.02\,\Ledge$ from every triangle to which it does not belong, and likewise every pair of edges without a common corner, by a one-sided spring. A loop stops at the last step without contact and keeps this state. In a test on 400 settings, the loops that stopped were exactly the 54 loops whose triangles intersect when contact is left out.
Of the $15\,000$ loops, $85\,\%$ reached both ends. In $6.5\,\%$, parts lie closer than the contact distance already in the flat state, and the others stopped on the way, nearly all of them while closing. The plate strain at the ends stayed below $10^{-5}$ in $95\,\%$ of the loops. Of the seven loops that failed the test of $10^\circ$, five reached $\pm30^\circ$ and two were stopped by contact, although their hinge lines move by continuation (Groupings above).

The sense of the cone follows the angles. If the inner and the outer angle both lie above $90^\circ$, the loop takes a cone of one sense, if both lie below, a cone of the other sense, and if they lie on opposite sides of $90^\circ$, it opens without a cone. Contact stops mainly the loops with angles below $90^\circ$, whose flaps fold under the plates.

\paragraph{Modes of one loop.} To compare the loop with locked and with free hinges in terms of stiffness, we computed its lowest modes in the elastic model (Fig.~\ref{fig:modes}). Here and in Appendices~\ref{app:extended} and~\ref{app:closing}, a mode with an eigenvalue below $10^{-5}$ is counted as a \emph{free mode} of the elastic model, which differs from the zero mode of Sec.~\ref{sec:model}, counted with rigid plates. With all hinges free, the loop has twelve free modes, which is the number that six plates on six ball joints have. If the flap hinges are locked at $90^\circ$, three free modes remain, all of them in the plane, and the next eigenvalue is $0.086$. If they are locked at $60^\circ$, only one free mode remains, which takes the loop out of its plane, and the next eigenvalue is $0.012$. For equal angles, the stiffness against a second motion is zero at $90^\circ$ and highest near $45^\circ$ and $135^\circ$ (Fig.~\ref{fig:loop}c). The two peaks differ in height although the twist is the same at $\fa$ and $180^\circ-\fa$. For the hinge lines alone, with all twelve angles equal, the second and the third singular value of the flat loop are equal and grow as $1.64\,\lvert\cos\fa\rvert$ near $90^\circ$, to within $1\,\%$ for $\lvert\fa-90^\circ\rvert\le20^\circ$. They take the same value at $\fa$ and $180^\circ-\fa$, for example $0.80$ at both $60^\circ$ and $120^\circ$, where the ratio to $\lvert\cos\fa\rvert$ has fallen to $1.60$. The difference between the two peaks therefore comes from the bar-and-hinge model, in which the flaps are bars and springs.

\section{Extended Results on Sheets}
\label{app:extended}
This appendix gives all runs behind Secs.~\ref{sec:program} to~\ref{sec:results}, including those that failed.

\paragraph{Free motions with locked hinges.} The first-order motions of fitted sheets are counted with rigid plates, rigid flaps and hinge lines (Table~\ref{tab:mobility}).
With all hinges free, a flat sheet whose slits are open has the 174 first-order motions of a sheet with ball joints, and the curved fits have 606 to 624. In the in-line state, the plates lose one rotation per joint (Prop.~\ref{prop:joint}) and keep 42 motions, while the two flaps of every joint can turn about the line of their flap hinges with the plates at rest, which adds 132 motions. The total of 174 is therefore the same in both states, since each joint trades one rotation of the plates for one turn of its pair of flaps (Props.~\ref{prop:joint} and~\ref{prop:conversion}). If the pivot hinges are locked, 90 to 153 motions remain, of which 21 move the plates in the in-line state.
Locking the flap hinges, however, leaves 21 motions on the flat sheet in either state, which are the in-plane motions of the auxetic mechanism, and none on the curved fits. The soft modes of the curved fits depend on the target. On three domes of increasing height, one mode lies about 7 to 1700 times below the rest, whereas on the saddle and the two-bump shape about a dozen modes lie at a similar level. The higher domes are stiffer, with a softest eigenvalue of $6\times10^{-9}$, $10^{-7}$ and $3\times10^{-6}$, but the number of soft modes stays at 36, 36 and 35.

\begin{table}[!htp]
\centering\small
\begin{tabular}{@{}lrrrr@{}}
\toprule
Sheet & Plates & All free & Flap locked & Pivot locked \\
\midrule
Flat, open & 96 & 174 & 21 & 153 \\
Flat, in-line & 96 & $42+132$ & 21 & $21+132$ \\
Dome & 372 & 624 & 0 & 90 \\
Saddle & 358 & 606 & 0 & 94 \\
Two bumps & 364 & 612 & 0 & 90 \\
\bottomrule
\end{tabular}
\caption{Free motions of the kagome sheet with one kind of hinge locked, counted from rigid plates and flaps with hinge lines (first order, after the six rigid motions). Flat: all flap angles at $90^\circ$. Open: the flat sheet with its slits open and its pivot hinges at $-23^\circ$. In-line: the flat sheet in the in-line state, where the second number counts the motions in which the flaps of one joint turn about their two collinear flap hinges while the plates stay. The eigenvalues of the elastic model give the same numbers for the flat sheet with open slits.}
\label{tab:mobility}
\end{table}

\paragraph{Energy on the elastic path.} Relative to the energy in the free pivot hinges, the energy in bars and locked hinges is at most $43\,\%$ in the closing runs of the sheets with groups of Table~\ref{tab:groups}, reached by the cap with all flaps on one side. With the local-curvature rule and flap angles of $80^\circ$ to $100^\circ$, it is $46\,\%$ to $127\,\%$ at a command of $40^\circ$. At the start of these runs, it is $2\,\%$ for the saddle, which has a zero mode, and above $45\,\%$ for the others. For the fitted dome and saddle, it is $19\,\%$ and $26\,\%$.

\paragraph{Direction of the actuation on fitted plates.} The fitted dome of Sec.~\ref{sec:drive} was also actuated in both directions. On this sheet, a positive command opens it towards a nearly flat state, and a negative command closes it into a tighter dome. When the dome closes, the plate strain rises to $2.4\times10^{-3}$ at a command of $-30^\circ$. Flaps of full length intersect from a command of about $-1^\circ$ and face plates from about $-5^\circ$, which leaves only the opening half of this motion physical as modelled.

\paragraph{Several actuators on fitted plates.} A sheet that has to hold its shape under load can be driven by several actuators on its pivot hinges instead of one, as tested on the fitted dome. Given the same angle, these actuators work against each other, and the plate strain on the dome rises to $2\times10^{-2}$ with nine actuators and to $0.15$ with 36. When each actuator is instead given the angle that its hinge takes in the motion with one actuator, the same motion is reproduced at the same strain. Under a unit load on the middle of the dome, the sheet is five times stiffer with 36 actuators holding their angle than with none, and 77 times stiffer with every pivot hinge locked.

\paragraph{Fitted flap angles and the curvature of the target.} On the saddle sheet of 206 plates, one factor between $\cot \fa$ and the curvature of the target along the face edges of a joint describes $99\,\%$ of the variance of $\cot \fa$ over the inner joints, in a least-squares fit with an offset, whereas the mean curvature describes less than $1\,\%$. A factor fitted in the same way describes $76\,\%$ on the two-bump sheet, and with this curvature divided by the pivot angle of the joint, $80\,\%$ on the two-bump sheet and $66\,\%$ on the dome.

\paragraph{Return of fitted sheets to the target.} Driven back from their nearly flat states, the dome and the saddle return to the target also with a random out-of-plane displacement of $10^{-3}\,\Ledge$ (standard deviation) or a bulge of up to $1\,\Ledge$ to either side, at a plate strain of at most $5.4\times10^{-4}$.
 In the reverse runs of Sec.~\ref{sec:drive}, free pivot hinges that rest in the nearly flat state pull the end state away from the target, by a root-mean-square distance of $1.1\times10^{-4}$ to $0.10\,\Ledge$ on the dome and $9\times10^{-4}$ to $0.51\,\Ledge$ on the saddle for a stiffness from $10^{-8}$ to $10^{-5}$.

\paragraph{One flap angle per joint on fitted plates.} On the fitted dome and saddle, the two flap angles of a joint differ by at most $0.22^\circ$ and $1.19^\circ$ (medians $0.08^\circ$ and $0.57^\circ$), and the fitted plates of these two sheets are congruent. With the mean angle on both flaps of every joint, the sheets therefore have a flat in-line state, with all plates in one plane and the joints closed to $4\times10^{-8}\,\Ledge$. The plate centres of the state that one actuated pivot hinge reaches from it lie within $0.007\,\Ledge$ (root mean square, largest $0.013\,\Ledge$) of the target on the dome and within $0.12\,\Ledge$ (root mean square, largest $0.37\,\Ledge$) on the saddle, whose height is $4.83\,\Ledge$ instead of $5.27\,\Ledge$. Holding two or four pivot hinges at their fitted angles changed this difference by at most $7\,\%$, which suggests that it is set by the flap angles.

\paragraph{Flaps moved to the other side and shorter pivot hinges.} As described in Sec.~\ref{sec:flip}, the flaps of neighbouring loops can intersect on a curved sheet. On the two-bump sheet of 206 plates of Sec.~\ref{sec:drive}, 86 pairs of flaps intersect when all flaps are on one side, which involves the 95 flaps marked in Fig.~\ref{fig:flip}. After the flaps of 17 of its 116 loops are moved to the other side, none intersect. The moved loops are those with low flap angles, with a mean of $75^\circ$ before the move, compared with $89^\circ$ for the others.
On the larger fitted sheets of Fig.~\ref{fig:fit}, the same choice clears the dome, the ripple and the dimpled dome. On the two-bump sheet of 364 plates, which is a different fit from the one above, 7 pairs remain, and on the ridge and the cylinder 10 and 8 pairs remain. The saddle and the monkey saddle are free as drawn. The cylinder intersects in almost every loop, with 815 pairs of flaps on 221 loops as drawn in Fig.~\ref{fig:fit}. A test of all triangles of the cylinder, built from the design data of the fit instead of the drawn state, finds 839 pairs, one of them a pair of plates. Since a cylinder is developable, the conformal map gives it one scale factor, and the fit places the whole sheet at one opening, which here is nearly closed, with all pivot angles between $-60.5^\circ$ and $-54.6^\circ$ and the slit closed at about $-60^\circ$. The flaps of these joints, at $82^\circ$ to $91^\circ$, then pass through each other, whereas on the dome and the saddle only $11\,\%$ to $18\,\%$ of the joints are closed beyond $-55^\circ$.
As an alternative to moving the flaps, the pivot hinges can be shortened. A shallow and a steep dome, which intersect at full length, are free of intersections at $75\,\%$ of $r_{\max}$, and the two-bump shape only at $25\,\%$. The intersection test treats the flaps as thin triangles without thickness.

\paragraph{Limits of the flap angle in the flat sheet.} To separate these intersections from those that a flat sheet already has, we consider the flat in-line sheet. Two flaps that lean into one base and share a corner of it lie on opposite sides of the mirror plane through this corner and the centre of the base, since the tip of each flap lies at the distance $\Ledge\cos(\pi/N)-r\cos\fa\sin(\pi/N)\ge0$ from this plane. Equality holds only for $r=r_{\max}$ and $\fa=0^\circ$, where the flaps lie flat and tile the base (Prop.~\ref{prop:rmax}), so that these flaps do not intersect for $r\le r_{\max}$, which a sample of $20\,000$ random settings confirms. The three flaps of a kagome plate with flap angles above $90^\circ$, in contrast, form a pinwheel under the plate, and two of them can meet near a corner. In a numerical search, they first meet at flap angles of $144.8^\circ$ to $165.5^\circ$ for $r=r_{\max}$, depending on the angle of the other flap between $30^\circ$ and $150^\circ$, and at $161.6^\circ$ to $171.8^\circ$ for $r=0.5\,r_{\max}$. The intersections of flaps that lean into their base on curved sheets arise from the curvature of the sheet.
In the flat starting states of the 39 settings of Fig.~\ref{fig:loops}, flaps intersect in only three, namely $30^\circ/150^\circ/90^\circ$, $50^\circ/150^\circ/100^\circ$ and $40^\circ/160^\circ/70^\circ$, in which a flap above about $146^\circ$, the limit for a partner at $90^\circ$, meets the flap of the next base group. After the flaps of one or two base groups are moved to the other side, the plate strain of four repeated runs changed by at most $14\,\%$. On the sheets of Sec.~\ref{sec:other} with $50^\circ/130^\circ/90^\circ$ and $70^\circ/110^\circ/75^\circ$, the flaps meet from a closing of $24^\circ$ to $25^\circ$ and of $35^\circ$ when all flaps are on one side. With the flaps of the $50^\circ$ group, or of the $70^\circ$ and $75^\circ$ groups, on the other side, these limits move to $56^\circ$ and $55^\circ$. Beyond them, face plates intersect, with 447 pairs on the first sheet closed by $80^\circ$ and 113 pairs on the second closed by $60^\circ$, the state drawn in Fig.~\ref{fig:procedures}c. With flap angles between $70^\circ$ and $110^\circ$, the sheets of the local-curvature rule for the bell, the two bumps, the bump next to a dent and the ridge are free up to commands of $35^\circ$, $27.5^\circ$, $25^\circ$ and $32.5^\circ$.

\begin{figure*}[!tp]
\centering
\includegraphics[width=\textwidth]{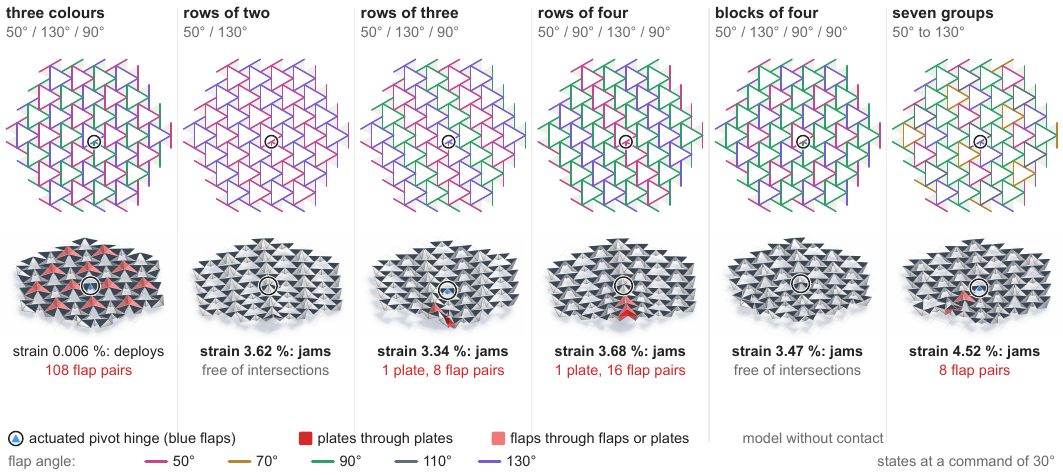}
\caption{Layouts of groups of flap hinges on the kagome pattern. Top: hinge maps, in which every face edge is one flap hinge, coloured by its angle, and the ring marks the actuated pivot hinge. The first layout, three base groups, is the reference that deploys. Bottom: the sheet after the actuated pivot hinge (ring, blue flaps) has turned by $30^\circ$, with the largest plate strain and its class. Red marks flaps or plates that pass through each other (model without contact), namely 108 flap pairs for the three base groups, one plate pair and 8 or 16 flap pairs for the rows of three and of four, and 8 flap pairs for the seven groups. The rows of two and the blocks of four are free of intersections.}
\label{fig:layouts}
\end{figure*}

\paragraph{Other layouts of groups.} To compare layouts, we tried further layouts of groups on the kagome pattern: rows with two, three and four groups, blocks of four, and seven groups, twelve designs in total (Fig.~\ref{fig:layouts}). All of these designs jam at plate strains of $10^{-2}$ to $5\times10^{-2}$, also with supplementary angles. Ten designs whose angles were built from one number per loop, which makes the cotangents add up to zero on every plate, also jam at $2\times10^{-2}$ to $6\times10^{-2}$, and this condition is therefore not sufficient for a moving sheet. A sheet with the same angle at every hinge is strained or jams as well, at $4.3\times10^{-3}$ for $80^\circ$ and at up to $4\times10^{-2}$ for angles further from $90^\circ$, although it has one zero mode at the flat state. A possible reason is that, in these layouts, the inner and the outer joints of a loop each belong to different groups, which is a setting in which the single loop is not mobile (Table~\ref{tab:families}), although loops that are not mobile do not stop other sheets (Sec.~\ref{sec:linktypes}). With the three base groups themselves, on settings that fulfil Eq.~\ref{eq:cot} with one angle of $30^\circ$ or less, the sheet is strained at $10^{-3}$ to $6\times10^{-3}$ in at least one direction of the actuation.

\paragraph{Regions set by hand.} We also set the angles of the base groups by hand in regions. In these runs, a base group acts on the sheet as a whole, whereas a direction group can be varied only along its own direction. Setting the sign of the sum of the cotangents by region, one side against the other or the middle against the rim, jammed the sheets at $1.4\times10^{-2}$ and $1.8\times10^{-2}$ without the intended shape. Tilting the sum across the sheet through the two base groups at $70^\circ$ and $110^\circ$, from $+0.48$ on one side to $-0.48$ on the other, kept the two sides level within $0.01\,\Ledge$ and raised the plate strain to $9\times10^{-3}$. Bands of base groups at $90^\circ$ between such regions did not free them. Exchanging the two base groups that tilt in opposite senses across a line gave a cylinder on 96 plates at a plate strain of $4\times10^{-4}$, but not on 216 plates. Sectors that alternate around a middle region jammed in all 19 settings that we tried. Direction groups fail in the same way when a region carries one angle on all three directions, or when its border runs along the direction that is set. A direction group locked at $0^\circ$, with its flaps in the plane of the plates, leaves seven or eight free modes in the flat sheet, but the sheet jams at a plate strain of $3\times10^{-2}$ when driven.

\paragraph{Sign of the gain.} With a positive gain for all targets of the local-curvature rule, the direction of the actuation with the lower strain gives the mirror image of the target in most cases. To control the side to which the sheet bulges, two measures were tested on sheets of 96 and 216 plates. In the first, the sign of the gain is reversed, which replaces every flap angle $\fa$ by $180^\circ-\fa$. This reverses the sign of the match for both directions of the actuation and leaves the height and the plate strain unchanged to within about a quarter. For the bell, the plate strain is $7.5\times10^{-4}$ and $7.8\times10^{-4}$ when closing with the two signs, against $1.9\times10^{-3}$ and $2.4\times10^{-3}$ when opening. With the sign chosen accordingly, the direction with the lower strain gives the target the right way up in all ten cases on 216 plates and in four of five on 96 plates, where the bump next to a dent is the exception.

\paragraph{Bias of the starting state.} In the second measure, the starting state is biased towards the target. An imperfection of the flat state in the shape of the target, between $0.5\,\%$ and $50\,\%$ of $\Ledge$ in height, changes no result, since the locked flap hinges are flat at rest and the sheet returns to the flat state before the actuation starts. A uniform offset of the cotangents, which corresponds to flap angles between $86^\circ$ and $94^\circ$ on all joints, adds a cap to the shape and lowers the match. A temporary load in the shape of the target reverses the side to which the closing run bulges only at plate strains of $1.6\times10^{-2}$ to $2.0\times10^{-2}$. For the ridge and the saddle, whose flat state has one zero mode, the side changes with an offset of the flap angles of $1^\circ$ to $2^\circ$, and the saddle on 96 plates closes the right way up with the positive gain.

\paragraph{Curvature of the cap.} With $70^\circ/110^\circ/75^\circ$, whose cotangents add up to $0.27$, the two principal curvatures of the cap agree to three digits, and at a command of $20^\circ$, Eq.~\ref{eq:kappa} gives $0.029/\Ledge$, against $0.034/\Ledge$ when closing and $0.026/\Ledge$ when opening. This value of Eq.~\ref{eq:kappa} is taken with a turn of $18.6^\circ$ in place of $\theta$, which we estimated from the in-plane rotation of the plates.
 The curvature of this sheet is $0.03/\Ledge$ and $0.08/\Ledge$ when the actuated hinge is closed by $20^\circ$ and $40^\circ$, and $0.03/\Ledge$, $0.05/\Ledge$ and $0.06/\Ledge$ to the other side when it opens by $20^\circ$, $40^\circ$ and $60^\circ$.

\paragraph{Curvature with direction groups.} The relation of Eq.~\ref{eq:kdir} was compared with the curvature tensors of flat sheets of 96 plates with twelve settings of the three direction groups, closed and opened by $10^\circ$ at one pivot hinge (Fig.~\ref{fig:kfit}). Eq.~\ref{eq:kdir} describes $99.8\,\%$ of these tensors, in the sense that the squared residuals of the components add up to $0.2\,\%$ of their squares. Fitted over all runs together, with the mean pivot turn of Sec.~\ref{sec:model} in place of $\theta$, the factor in place of $2/3$ is $0.654$, and it is $0.624$ for the closing and $0.682$ for the opening runs. This difference is beyond first order and is not derived here. At a command of $40^\circ$, the closing sheets instead bend more than first order (Sec.~\ref{sec:resgroups}), so its sign appears to change with the size of the turn.

\begin{figure*}[!tp]
\centering
\includegraphics[width=\textwidth]{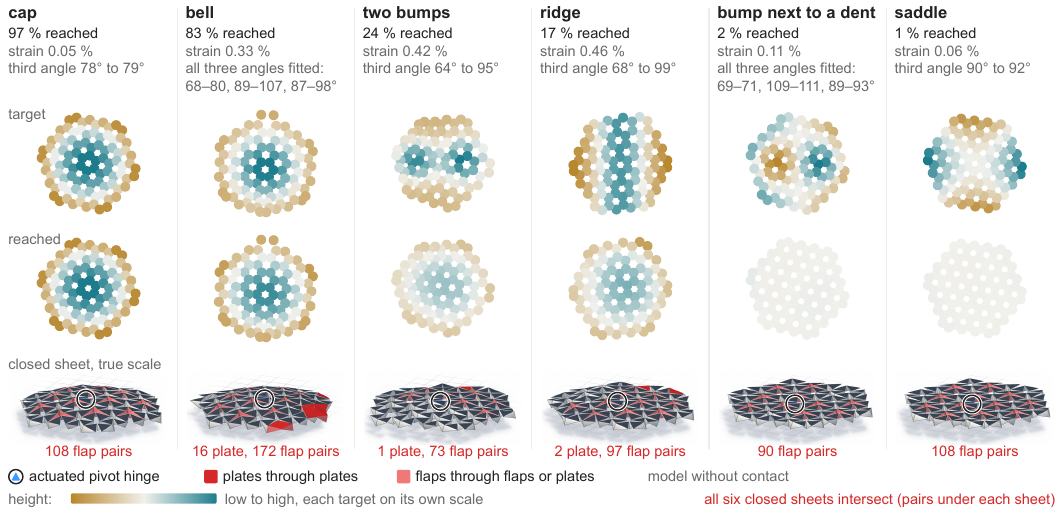}
\caption{The three base groups fitted to six targets on a flat kagome sheet of 96 plates, closed by $40^\circ$ at the actuated hinge. Above each column: the part of the target that is reached (see text), the plate strain in percent, and the range of the fitted third angle, or of all three angles (base groups 0, 1 and 2) where they are fitted. Rows: target and reached heights of the plate centres, seen from above, and the closed sheet at true scale, with the same camera for all targets and the actuated pivot hinge ringed (blue flaps). All six closed sheets are states of the model without contact in which flaps pass through flaps or plates (73 to 172 pairs), and in three of them also plates (1 to 16 pairs), marked in red with the pairs under each sheet.}
\label{fig:fitsub}
\end{figure*}

\paragraph{Limits of direction groups.} The cylinder deploys with flap angles down to $60^\circ$ on 96 plates and to $75^\circ$ on 216 plates. On 96 plates, the saddle deploys up to about $80^\circ/100^\circ/90^\circ$, and it is $1.4\,\Ledge$ high at $82^\circ/98^\circ/90^\circ$, whereas $75^\circ/105^\circ/90^\circ$ is strained at $1.3\times10^{-3}$. When the actuated hinge of the cylinder on 96 plates is closed by $40^\circ$, all 132 pivot hinges turn by $39.7^\circ$ to $41.4^\circ$, as in the zero mode in which all joints turn by the same angle $\theta$. The further zero modes of the sheets with regions are not set by the actuated hinge and are resisted to first order by the free folds alone, and their share in these runs was not measured.

\paragraph{Direction of the actuation with groups.} When the actuated hinge of the saddle with direction groups on 216 plates opens instead of closing, this sheet is strained at $2\times10^{-3}$ or more.

\begin{figure*}[!tp]
\centering
\includegraphics[width=\textwidth]{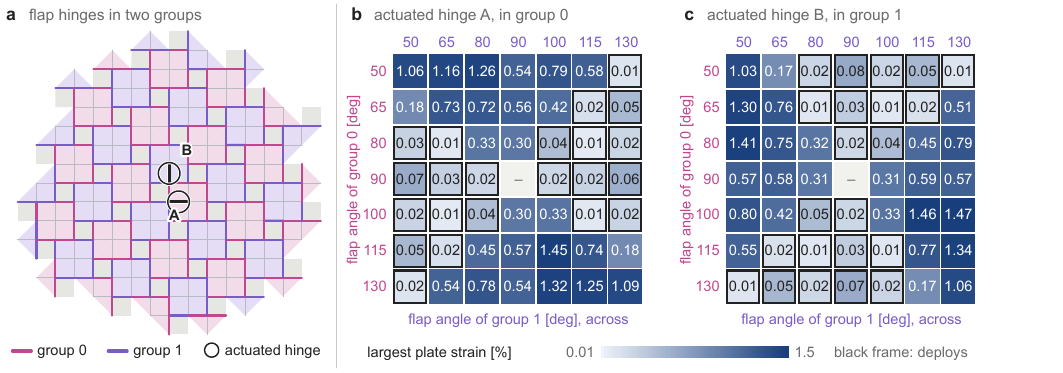}
\caption{Squares and rods with the flap hinges in two base groups. (a) Hinge map of a sheet of about 42 squares. The bases alternate between the two groups. A and B mark the two actuated pivot hinges (rings). (b, c) Largest plate strain in \% for pairs of angles when hinge A or hinge B is actuated to $\pm30^\circ$. Rows: angle of group 0. Columns: angle of group 1. Black frames: the sheet deploys (strain below $0.1\,\%$).}
\label{fig:square}
\end{figure*}

\paragraph{Contraction with base groups.} Seen from above, the open fraction of a kagome sheet with flaps at $\fa=90^\circ$, which hide no area, is $1-\Ledge^{2}/(3D^{2})$ with $D$ of Eq.~\ref{eq:scale}, that is, $2/3$ in the in-line state and $3/4$ at the widest opening. With two base groups at $90^\circ-\delta$ and $90^\circ+\delta$ and a third at $90^\circ$, the sum of the cotangents is zero for every $\delta$, and the sheet stays flat to first order. Since to first order the contraction contains no flap angle either (Sec.~\ref{sec:conversion}), the change of its rate with $\delta$ in our runs is an effect of finite angles. At a closing of $40^\circ$, the distance between the centres of neighbouring plates falls to $0.75$ of its value in the in-line state for $\delta=10^\circ$, to $0.80$ for $\delta=50^\circ$ and to $0.83$ for $\delta=60^\circ$, where the sheet is strained, compared with $0.74$ for $\fa=90^\circ$. For $\delta$ from $10^\circ$ to $60^\circ$ and in both directions of the actuation, these factors agree to within $0.006$ with the mean of Eq.~\ref{eq:scale} over the joints, in which the pivot angles of the three base groups are taken from Eq.~\ref{eq:loopclosure} for the loops of two of the three colours. Both parameters act on the whole sheet, and when they are varied over the sheet, the regions do not respond one by one and the sheet jams at strains of $10^{-2}$ to $5\times10^{-2}$.

\begin{figure*}[!tp]
\centering
\includegraphics[width=\textwidth]{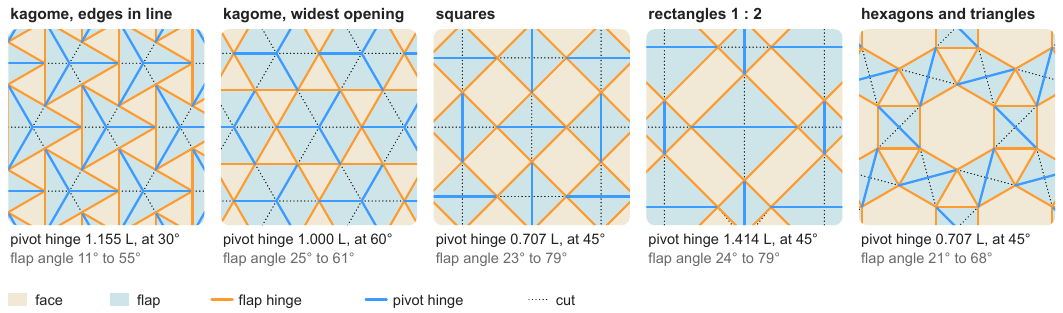}
\caption{Five examples of the second variant of the conversion rule, drawn flat, in which the pivot hinge runs from a corner of a base that closes to the centre of the base. Under each pattern: the length of the pivot hinge, the angle between the pivot hinge and the face edge, and the median flap angle after the first step and at the end of the in-plane motion of Table~\ref{tab:closing}.}
\label{fig:closing}
\end{figure*}

\paragraph{Fitting the angles of the base groups.} With base groups, a target whose curvature changes over the sheet needs a sum of cotangents that varies over the sheet. In these runs, the angle of the third base group varies smoothly, as a polynomial of second or fourth order in the position of the joint, and the other two base groups are kept at $70^\circ$ and $110^\circ$. For the bell and the bump next to a dent, the angles of all three base groups are fitted as well. The coefficients are fitted by a Gauss--Newton method, in which every evaluation is one run of the elastic model with the actuated hinge closed by $40^\circ$. The part of the target that is reached is the share of the root-mean-square height difference between the flat sheet and the target that the fit removes. As depicted in Fig.~\ref{fig:fitsub}, a cap is reached to $97\,\%$ at a plate strain of $5\times10^{-4}$. A bell is reached to $83\,\%$ at $3.3\times10^{-3}$ with all three angles fitted, as drawn in the figure, and to $80\,\%$ at $8\times10^{-4}$ to $1.3\times10^{-3}$ with the third angle only. The sheets fitted to two bumps side by side and to a ridge reach only $24\,\%$ and $17\,\%$, at strains above $4\times10^{-3}$, and those fitted to a bump next to a dent and to a saddle only $2\,\%$ and $1\,\%$. A possible explanation is that the base groups bend every part of the sheet equally in all directions (Sec.~\ref{sec:direction}), and a surface with this property is a piece of a sphere or of a plane.

\paragraph{Patterns with rods.} The base groups and the fitted plates were also applied to the three patterns with rods. On these patterns, a close fit of the plates does not ensure a motion, and only the sheet of squares and rods deploys, with its two base groups (Table~\ref{tab:patterns}) at $50^\circ/130^\circ$. In this sheet, the other pivot hinges turn by $28^\circ$ (root mean square), and four free modes remain, compared with 94 for the sheet with all angles at $90^\circ$. In their plane, the flat cut sheets of squares and rods and of triangles and rods have about one free mode per repeat of the pattern, whereas those of hexagons and rods gain free motions only at the rim, which did not predict their response with locked flap hinges. The pairs of angles for which the sheet deploys were mapped on 48 pairs (Fig.~\ref{fig:square}). Unlike on the kagome pattern, these pairs form a region, which depends on the position of the actuator. The sheet deploys in most cells in which the group of the actuated hinge is closer to $90^\circ$ than the other group, and in the cells in which the two angles are supplementary. If the actuator is moved to the other group, the map is the same with the two groups exchanged, to within a factor of 1.15 in all cells, and only the supplementary pairs deploy for both positions of the actuator. For example, the pair $50^\circ/130^\circ$ reaches a plate strain of $1.5\times10^{-4}$ in both cases, whereas $50^\circ/80^\circ$ reaches $2.3\times10^{-4}$ in one case and $1.3\times10^{-2}$ in the other. Between four and eight free modes remain in these sheets, which means that they are not yet reduced to one motion. In all three patterns with rods, every rod carries exactly two flaps, which lie in the two bases on either side of it and have their right angles at its two ends. Since a rod has no area, the two flap angles on it are measured against a plane through the rod that serves as a reference only, and only their sum is fixed by the angle between the two flaps. For the supplementary pairs, this angle is zero, and the two flaps of every rod lie on each other.

With fitted plates, the corners of the plates of all four patterns can be placed on a dome to within $0.01\,\Ledge$. However, only the kagome sheet deploys from this fit, as summarized for all four patterns in Table~\ref{tab:patterns}. The sheet of squares and rods is strained at $3\times10^{-3}$ to $5.4\times10^{-3}$ and keeps its curvature when actuated, the sheet of hexagons and rods jams at $4\times10^{-2}$, and the sheet of triangles and rods stays underconstrained, with 36 free modes. If some of the flap hinges are left free, namely those on the rods or those on every second face plate, most sheets become underconstrained, with tens to hundreds of free modes. Only the hexagons and rods with the flap hinges of every second face plate free keep no or one free mode, and they jam at $10^{-2}$ to $3\times10^{-2}$.

\paragraph{A cap with two procedures.} Fitted plates and groups both reach a cap and are compared on this shape in Fig.~\ref{fig:procedures}a and c.
 Fitted plates place every face plate on a given target, whereas base groups set only the curvature of a cap. The kagome sheet with plates fitted to a dome has the curvature $0.17/\Ledge$ in its fitted state and opens to a nearly flat sheet at a command of $40^\circ$. The sheet with the base groups at $70^\circ/110^\circ/75^\circ$ reaches $0.08/\Ledge$ at a closing of $40^\circ$, free of intersections with the flaps of two groups on the other side (Sec.~\ref{sec:resgroups}). Its closing is limited to about $55^\circ$, beyond which plates intersect (Sec.~\ref{sec:other}), and it does not reach the curvature of the fitted dome in a physical state. The sheet of squares and rods with fitted plates (Fig.~\ref{fig:procedures}b) keeps its curvature when actuated and does not open to a flat sheet.

\section{A Second Variant of the Conversion Rule}
\label{app:closing}
\begin{table}[!htb]
\centering\small
\begin{tabular}{@{}lccc@{}}
\toprule
Pattern & In-plane & Flap & Free modes, \\
 & motions & angle & flap locked \\
\midrule
Kagome, edges in line & 21 & $11^\circ$ to $55^\circ$ & 4 \\
Kagome, widest opening & 21 & $25^\circ$ to $61^\circ$ & 4 \\
Squares & 1 & $23^\circ$ to $79^\circ$ & 0 \\
Rectangles $1:2$ & 1 & $24^\circ$ to $79^\circ$ & 1 \\
Hexagons and triangles & 5 & $21^\circ$ to $68^\circ$ & 12 \\
\bottomrule
\end{tabular}
\caption{The five examples of Fig.~\ref{fig:closing}. In-plane motions: free motions of the mechanism with ball joints in its plane. Flap angle: median over the joints after the first step and at the end of the in-plane motion of the text, which follows equal and opposite turns of neighbouring plates as far as the in-plane motions of the patch allow, in steps of $2.5^\circ$ of the plate that turns most up to $35^\circ$ (the other plates turn less). This motion differs from the uniform motion of Fig.~\ref{fig:variants}b, in which all plates turn by the same angle and the slits close at $30^\circ$. Free modes (Appendix~\ref{app:loopspace}): in the half-closed sheet with the flap hinges locked.}
\label{tab:closing}
\end{table}

The conversion of Sec.~\ref{sec:conversion} has a second variant, in which the creases from the centre of a base to the middles of its sides are cut and the creases to its corners are kept as pivot hinges. For layouts without star bases, the creases to the corners of a base that close during contraction are kept as pivot hinges, and those to the corners that open are cut. Table~\ref{tab:closing} and Fig.~\ref{fig:closing} give five examples, the first of which is the triangular pattern of Resch, the kagome pattern in the in-line state, with a pivot hinge of length $2\Ledge/\sqrt{3}=1.155\,\Ledge$ at $30^\circ$ to the face edge. In all five, every joint has one pivot hinge and two flaps, and the face elements keep their sizes and turn as in the mechanism. The pivot hinge, however, meets the face edge at $30^\circ$ to $60^\circ$ instead of $90^\circ$. This means that the two flap hinges of a joint are not in one line. When all plates of the kagome pattern turn by the same angle, the flap angle rises from $0^\circ$ as cut to $51^\circ$, $72^\circ$ and $90^\circ$ at plate turns of $10^\circ$, $20^\circ$ and $30^\circ$, where the slits are closed (Fig.~\ref{fig:variants}b). In a flat sheet, the plates can therefore only turn in the plane if the two flap hinges and the pivot hinge of every joint turn together, as in the hinges of \citet{tang2019programmable} and \citet{li2021geometric}. The programming of Sec.~\ref{sec:program} and the relations of Sec.~\ref{sec:curvature} need flap hinges that can be locked independently of the opening and do not apply to the variant. With the main rule, in contrast, the flap angle of the flat sheet stayed at $90^\circ$ along the in-plane motion of Table~\ref{tab:closing} on patches of all four patterns with star bases (Sec.~\ref{sec:star}), which is the angle that Prop.~\ref{prop:flat} gives for every opening apart from the in-line state.

\end{document}